\documentclass[12pt]{article}
\usepackage{iftex}
\ifPDFTeX\usepackage[T1]{fontenc}\fi
\usepackage{kpfonts}
\usepackage{amsmath,amsthm,mathtools}
\usepackage{enumitem}
\usepackage[margin=1.15in]{geometry}
\usepackage{setspace,microtype,xurl}
\usepackage{graphicx,booktabs,tabularx,array}
\usepackage{float}
\usepackage{tikz}
\usetikzlibrary{arrows.meta,patterns.meta}
\definecolor{rsblue}{HTML}{235C7D}
\definecolor{rsgray}{HTML}{616F78}
\definecolor{rsorange}{HTML}{B65318}
\definecolor{rsfill}{HTML}{E9F0F4}
\tikzset{
  rsaxis/.style={draw=rsgray,line width=.45pt},
  rsupper/.style={draw=rsblue,line width=.9pt},
  rslower/.style={draw=rsgray,line width=.9pt},
  rslimit/.style={dash pattern=on 3pt off 2pt},
  rsguide/.style={draw=rsgray!65,densely dotted,line width=.4pt},
  rsinterval/.style={draw=rsorange,line width=1.6pt},
  rsarrow/.style={draw=rsorange,line width=.65pt,-{Latex[length=1.7mm,width=1.1mm]}}
}
\tikzset{
  rs welfare plot/.style={x=13.5cm,y=8.6cm,font=\footnotesize,
    line join=round,every node/.style={inner sep=1.3pt,outer sep=0pt}},
  rs welfare axis/.style={draw=black!65,line width=.5pt},
  rs finite arc/.style={draw=black,line width=.95pt},
  rs limiting edge/.style={draw=black,line width=.95pt,dash pattern=on 4pt off 2.5pt},
  rs floor one/.style={draw=black,line width=.8pt},
  rs floor two/.style={draw=black,line width=1.2pt},
  rs lost band/.style={pattern={Lines[angle=45,distance=4pt,line width=.28pt]},
    pattern color=black!52}
}
\newcommand{\rsWelfareGeometry}{%
  \def\rsUA{0.15}\def\rsUD{0.80}%
  \pgfmathsetmacro{\rsCurvature}{(1-\rsUA-.45)/pow(.5-\rsUA,2)}}
\newcommand{\rsQualityArc}[2]{%
  plot[domain=#1:#2,samples=65] (\x,{1-\x-\rsCurvature*pow(.5-\x,2)})}
\newcommand{\rsPriceArc}[3]{%
  #1plot[domain=#2:#3,samples=65] (\x,{.45*pow(max((\rsUD-\x)/(\rsUD-\rsUA),0),1.4)})}
\newcommand{\rsUnrestrictedRegion}{%
  \rsQualityArc{\rsUA}{.5} -- (1,0) -- (\rsUD,0) \rsPriceArc{--}{\rsUD}{\rsUA} -- cycle}
\newcommand{\rsWelfareAxes}{%
  \draw[rs welfare axis] (.064,.66) -- (.064,-.049) -- (1.045,-.049);
  \draw[rs welfare axis] (.054,0) -- (.064,0);
  \node[anchor=east] at (.044,0) {$0$};
  \node[rotate=90] at (-.042,.31) {Industry profit, $\Pi$};
  \node[anchor=north] at (.55,-.080) {Consumer surplus, $u$};}
\newcommand{\rsWelfareBenchmarks}{%
  \foreach \rsX/\rsY in {\rsUA/.45,.5/.5,\rsUD/0,1/0}
    \draw[draw=black,fill=white,line width=.8pt] (\rsX,\rsY) circle[radius=2.25pt];
  \node[above left=2pt] at (\rsUA,.45) {$A$};
  \node[above right=2pt] at (.5,.5) {$B$};
  \node[above right=2pt] at (\rsUD,0) {$D$};
  \node[above right=2pt] at (1,0) {$C$};}
\newcommand{\rsWelfareSwatch}[1]{%
  \tikz[baseline=-.55ex]{\path[fill=black!5] (0,0) rectangle (.42,.19);
    \path[#1] (0,0) rectangle (.42,.19);
    \draw[black!60,line width=.4pt] (0,0) rectangle (.42,.19);}}
\usepackage[round,authoryear]{natbib}
\usepackage[section]{placeins}
\usepackage{soul}
\usepackage[colorlinks=true,linkcolor=blue,citecolor=blue,urlcolor=blue]{hyperref}
\graphicspath{{figure/}}
\allowdisplaybreaks
\newtheorem{theorem}{Theorem}
\newtheorem{proposition}{Proposition}
\newtheorem{lemma}{Lemma}
\newtheorem{corollary}{Corollary}
\newtheorem{assumption}{Assumption}
\theoremstyle{definition}
\newtheorem{definition}{Definition}
\theoremstyle{remark}

\theoremstyle{plain}
\newcommand{\E}{\mathbb{E}}
\newcommand{\CS}{\mathrm{CS}}
\newcommand{\dif}{\,\mathrm{d}}
\newcommand{\barF}{\overline F}
\newcommand{\one}{\mathbf{1}}
\newcommand{\logit}{\operatorname{logit}}
\DeclareMathOperator*{\argmax}{arg\,max}
\title{The Limits of Recommender Systems}
\author{Mingsheng Zhang \thanks{School of Economics, Renmin University of China. Email: \href{mailto:mingsheng_zhang@yeah.net}{mingsheng\_zhang@yeah.net}.}}
\date{November 2026}
\hypersetup{pdftitle={The Limits of Recommender Systems},pdfauthor={Mingsheng Zhang},pdfsubject={Welfare and optimal recommendation with costly search}}
\begin{document}
\maketitle

\begin{abstract}
Recommender systems affect welfare through product discovery and sellers' pricing incentives. 
In a market with costly sequential search, an increasing match-value hazard, and a concave inverse hazard, we characterize the full set of consumer-surplus and industry-profit pairs generated by quality--price softmax recommendations. 
Pure-quality and pure-price rules generate its finite boundary arcs; efficient high-quality search and zero-price search generate its limiting segments. 
Every payoff attained by a finite rule has a unique finite implementation. 
Consumer surplus is maximized at the efficient zero-profit endpoint, social welfare along the entire efficient segment, and industry profit on the pure-quality boundary. 
A positive temperature floor caps total responsiveness and replaces the limiting segments with a boundary curve of finite rules. Raising the floor contracts the welfare set. Maximal consumer surplus and maximal social welfare decrease continuously and strictly, while maximal industry profit decreases continuously and weakly. Consumer and social optima exhaust the response cap; an industry optimum can remain feasible with a slack cap, leaving maximal profit unchanged. Among consumer-optimal rules at a given floor, the largest quality weight yields the highest industry profit and social welfare.
\end{abstract}


\clearpage
\section{Introduction}\label{sec:introduction}

Recommender systems are an important part of platform design.
In 2011, eBay redesigned its product pages and gave a prominent spot to the cheapest offer from a top-rated seller \citep{dinerstein2018consumer}.
Amazon says its search rankings take account of price, delivery speed, and return rates. During its 2024 midyear sale, Pinduoduo reportedly gave products extra weight in search and recommendations when sellers cut their prices.
\footnote{See \url{https://www.aboutamazon.com/news/how-amazon-works/how-customers-get-to-pick-the-winners-in-amazons-store} and \url{https://m.ebrun.com/549531.html}}
Some recent policy initiatives also address how platforms design their recommender systems.
Chinese guidance issued in 2025 and 2026 urged platforms to give product quality and sellers' service records more weight when ranking offers.
\footnote{\emph{Guiding Opinions on Enhancing the Quality of Products and Services on Online Transaction Platforms}, \url{https://www.samr.gov.cn/zlfzj/sjdt/gzdt/art/2025/art_dc64e327fe404aac82416f802d238919.html}.
\emph{Guiding Opinions on Better Serving the Real Economy and Promoting the High-quality Development of E-commerce}, \url{https://www.mofcom.gov.cn/zcfb/zhzc/art/2026/art_7e1dc12697b744fd89e6110673ac117c.html}.}
Separate pricing rules issued in 2025 bar platforms from using lower search rankings to force sellers to cut prices.
\footnote{\emph{Rules on Regulating Pricing Practices of Internet Platforms}, \url{https://zfxxgk.ndrc.gov.cn/web/iteminfo.jsp?id=20575}.}
Ranking rules change what buyers expect to find if they keep looking. 
They also change what sellers gain from cutting prices. 
To assess the welfare effects of these design choices, we characterize the combinations of consumer surplus and industry profit that different recommendation rules can deliver after sellers adjust their prices.

We study a platform that commits to a quality--price softmax rule before sellers set prices. 
Sellers differ in a common quality attribute, and consumers learn their idiosyncratic matches through costly sequential inspection. 
The platform observes qualities and posted prices but not these matches. 
Its rule has two nonnegative coefficients: one rewards quality, the other rewards lower prices. 
Quality guidance improves the composition of inspections and makes continued search more attractive; sellers respond by weakly lowering prices. 
Price discipline directly rewards a price reduction, although at given prices it also penalizes high-quality sellers because their prices are weakly higher. 
The equilibrium therefore links exposure, consumers' search opportunities, and sellers' pricing incentives.

Our recommendation rule draws directly on work in both economics and computer science.
We score products using a weighted sum of quality and price. 
This draws on the quality--price index in \citet{dinerstein2018consumer} and on the use of weighted inputs to a recommendation score in \citet{milli2023choosing}. 
We then use softmax to turn scores into exposure probabilities. 
\citet{hron2023modeling} use this rule in a model of creator incentives, and \citet{chen2019topk} use it in a YouTube candidate generator. 
Our model fixes the eligible seller pool and the platform's information, and uses these building blocks to study discovery and equilibrium pricing. 

Our first contribution is an exact characterization of the consumer-surplus and industry-profit pairs generated by this family of recommender systems. 
Under an increasing match-value hazard and a concave inverse hazard, pure quality and pure price generate the boundary payoffs attainable by finite active rules. The other boundary pieces are limiting outcomes: efficient search among high-quality products supports different divisions of surplus, and vanishing prices coexist with different quality compositions. 
For fixed market primitives, each payoff generated by a finite rule has a unique finite implementation. 
This characterization distinguishes the family's welfare possibilities from the payoff selected by a particular objective, and a feasible rule from a sequence approaching a limiting payoff.

\begin{figure}[h]
\centering
\setstretch{1}
\caption{The Unrestricted Welfare Region}
\label{fig:full-payoff-set}
\smallskip
\begin{tikzpicture}[rs welfare plot]
  \rsWelfareGeometry
  \path[fill=black!10] \rsUnrestrictedRegion;
  \draw[rs finite arc] \rsQualityArc{\rsUA}{.5};
  \draw[rs finite arc] \rsPriceArc{}{\rsUA}{\rsUD};
  \draw[rs limiting edge,line width=1.15pt] (.5,.5) -- (1,0)
    node[pos=.54,sloped,above=4pt] {$u+\Pi=U$};
  \draw[rs limiting edge] (\rsUD,0) -- (1,0);
  \rsWelfareAxes
  \rsWelfareBenchmarks
  \node[above] at (.32,.578) {Pure quality};
  \node[below] at (.36,.187) {Pure price};
  \node at (.49,.32) {Welfare region $\overline{\mathcal S}$};
\end{tikzpicture}
\par\smallskip
\begin{minipage}{.98\textwidth}
\footnotesize
\textit{Notes.} The shaded set is the payoff closure. Finite active rules attain its interior and the solid arcs $AB$ and $AD$ except at their endpoints. $A$ denotes passive discovery. The dashed segments $BC$ and $DC$ consist of limiting payoffs. All of $BC$ is Pareto efficient. The efficient portion of $AB$ depends on the match distribution.
\end{minipage}
\end{figure}
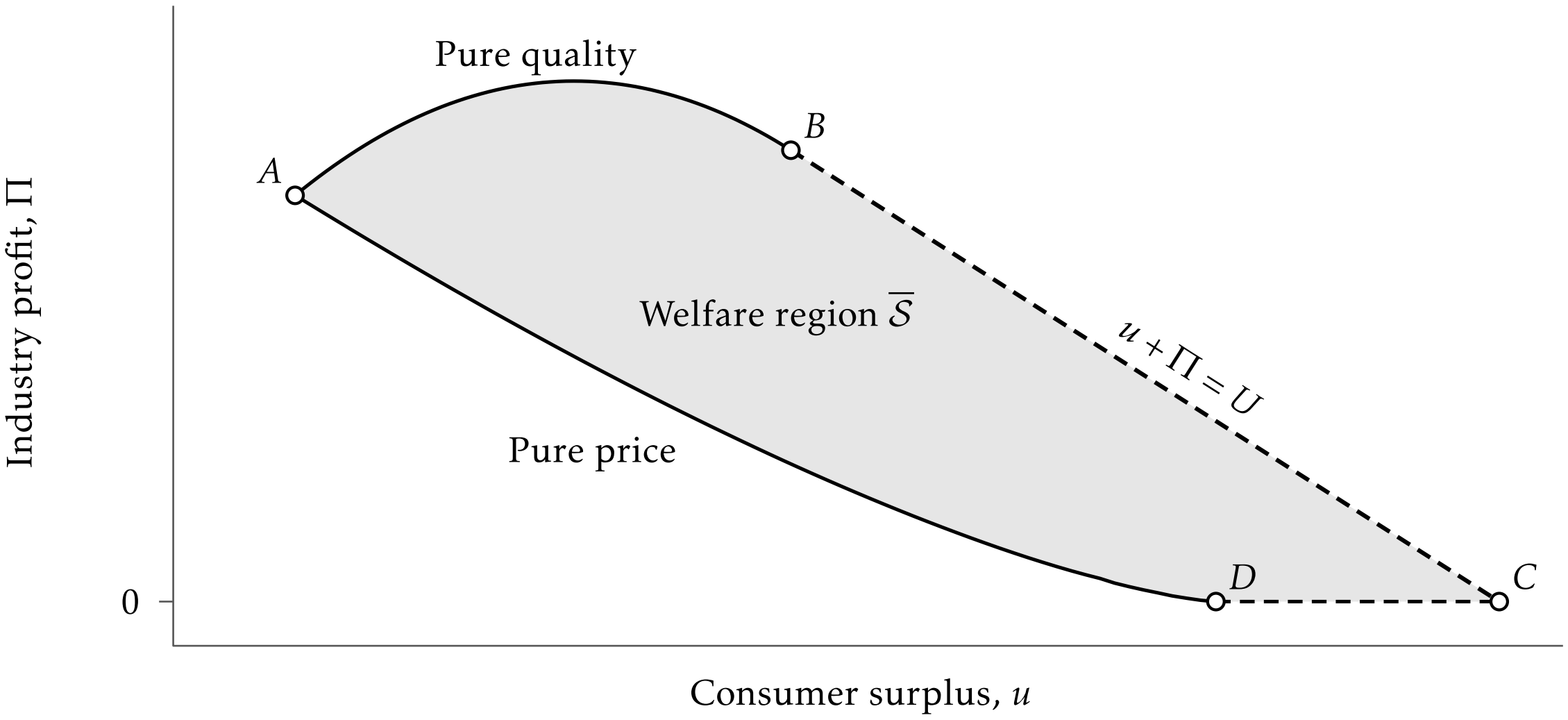

Figure~\ref{fig:full-payoff-set} depicts the unrestricted welfare region schematically. Point $A$ is passive discovery: consumers draw sellers in population proportions and pay the same inspection cost as under an active rule. Introducing quality guidance alone traces $AB$; introducing price discipline alone traces $AD$. Combining the instruments fills the region between these curves and their limiting continuations. At $B$, search concentrates on high quality while sellers retain positive rents. At $C$, search still concentrates on high quality and prices vanish. Every point on $BC$ maximizes total surplus; moving from $B$ to $C$ changes its division. At $D$, pure price drives rents to zero but leaves high quality with only its population share of inspections. Eliminating markups is therefore insufficient to maximize consumer surplus.

The welfare objectives select points from this set according to different criteria.
Consumers approach their highest surplus only when quality guidance concentrates discovery on high quality and price discipline removes seller rents.
Maximizing social welfare requires the former but permits positive profit, so efficiency alone does not select a division of gains.
Industry profit is maximized on the pure-quality boundary. Depending on the match distribution, the maximizing payoffs may occur at $A$, between $A$ and $B$ on $AB$, or at the limiting endpoint $B$. The match distribution also determines which points on $AB$ are Pareto efficient. Appendices~\ref{sec:uniform-specialization} and~\ref{sec:distribution-shape} illustrate these differences, while the four boundary-generating paths have the same general characterization.

The welfare-set approach connects our question to \citet{bergemann2015limits}, who characterize the consumer and producer surplus attainable through market segmentation under monopoly price discrimination. 
We study the welfare possibilities of quality--price recommendations, which shape both the products consumers inspect and the prices sellers choose. 
Under uniform matches, for a given allocation of inspections across quality types, our pure-quality rule yields the same consumer search behavior and seller prices as in \citet{zhang2026consumer}. Zhang's complete-information benchmark also shows that industry profit is maximized when high- and low-quality sellers each receive half of all inspections. Our rule additionally rewards lower prices with greater exposure, and we characterize the welfare outcomes generated by varying both quality guidance and price discipline. 
\citet{ichihashi2026algorithmic} allow recommendations to condition on the buyer's product-specific values and posted prices. Our platform instead applies a common quality--price softmax rule across consumers, without requiring knowledge of their individual match values. 
These differences in instruments and information determine the welfare set we characterize.

Our second contribution characterizes how a cap on recommendation responsiveness, implemented as a lower bound on the softmax temperature, changes the entire welfare boundary.
Exploration provides one motivation for such a restriction: stochastic recommendations can generate feedback on products that would receive little attention under a nearly deterministic rule \citep{chen2019topk}. Keeping softmax temperature bounded away from zero limits exposure concentration for a given score profile. We take this design requirement as given and evaluate its effects on search and pricing with information held fixed. 
The quality coefficient governs the exposure reward for higher quality, while the price coefficient governs the reward for lower prices. Under our normalization, their sum equals the inverse of temperature. 
A positive temperature floor therefore caps their sum. 
The constrained boundary has three pieces: a retained pure-quality arc, a retained pure-price arc, and a curve of payoffs generated by systems at the floor, connecting the two arcs. 
The connecting curve uses mixed quality--price rules except at its endpoints. 
The upper and lower boundaries of the constrained welfare set trace the highest and lowest attainable industry profit, respectively, at each feasible level of consumer surplus. Attaining these profit bounds can require a rule that responds to both quality and price. 
This construction identifies the systems behind the constrained boundary, as well as the welfare outcomes that the restriction removes.

Raising the floor shortens the pure-quality and pure-price arcs and moves the interior of the connecting curve strictly inside the former welfare set. 
Surviving payoffs on the pure-quality and pure-price arcs remain unchanged, while the endpoints at the floor retreat along the original boundaries. 
The pure-quality and pure-price endpoints at the floor move toward lower consumer surplus. Their profit coordinates depend on the distribution and the induced transaction mix; the general boundary comparison does not require a common direction for these profits. 
For the full set, the comparison is sharp at a common consumer-surplus level: provided that level remains feasible, the highest attainable profit weakly decreases and the lowest weakly increases. 
Figure~\ref{fig:sigma-floor-regions} displays these changes. 

The constrained boundary also identifies how the three welfare objectives respond to the restriction. Consumer optima are its rightmost points, industry optima its highest-profit points, and social optima the points maximizing the sum of the two coordinates. Consumer and social optima exhaust the response cap: increasing quality guidance at fixed price intensity strictly improves both consumer surplus and social welfare. Their maximal values therefore decrease continuously and strictly as the floor rises. Industry profit can instead be maximized on the retained pure-quality boundary with a slack cap. Its maximal value decreases continuously and weakly, remaining unchanged exactly while an earlier optimal rule remains feasible. A responsiveness restriction can therefore reduce maximal consumer surplus and social welfare before it changes the industry's preferred payoff.

These value comparisons distinguish the contraction of welfare opportunities from the movement of individual optimal payoffs. As the floor vanishes, consumer-optimal payoffs converge to $C$, accumulation points of socially optimal payoffs lie on $BC$, and accumulation points of industry-optimal payoffs belong to the unrestricted industry-optimal set. All feasible payoffs converge to passive discovery as the floor becomes arbitrarily large. At an intermediate floor, several rules may maximize the same objective, and the other payoff coordinate need not move monotonically. When consumers are indifferent, however, a larger quality weight gives strictly higher profit and welfare. The appendix develops the composition of consumer-optimal rules, including its low-temperature behavior and possible discontinuity when high-quality sellers are rare.

Section~\ref{sec:literature} reviews the related literature. Section~\ref{sec:model} presents the market and recommendation rule. Section~\ref{sec:equilibrium} derives search and pricing equilibrium for a general match distribution, and Section~\ref{sec:forces} isolates the two marginal design forces. Maintaining the same distributional assumptions, Section~\ref{sec:welfare-set} characterizes the unrestricted welfare boundary, implementation, and the consumer, industry, and social optima. Section~\ref{sec:limited} shows how a temperature floor changes the boundary and all three optimal payoff sets. Section~\ref{sec:conclusion} concludes. 
The appendices provide proofs and consumer-optimal implementation details.

\section{Related Literature}\label{sec:literature}

A recommendation can change what a buyer inspects and what a seller gains from cutting its price. 
Linking these two effects brings together the literature on platform steering, ranking design, and consumer search.

\textbf{Platform steering and recommendation.}
Steering matters because a buyer typically inspects only a few offers. On Expedia, rank affects which hotels travelers inspect, with little effect on purchase conditional on inspection \citep{ursu2018power}. 
This influence can benefit buyers by helping them discover cheaper or better-matched products \citep{wan2023recommendations}. 
It also allows an intermediary to divert search for its own gain \citep{hagiu2011divert,hagiu2014search}. 
Amazon's Frequently Bought Together recommendations, for example, favor products sold by Amazon \citep{chen2024steering}. 
Who benefits from steering thus depends partly on whether the favored seller's interests align with those of buyers \citep{de2019model}.

Steering also affects sellers' incentives. 
Greater discoverability can help a seller reach new buyers, but it also makes it easier for its existing customers to find rivals \citep{hagiu2024discoverability}. 
Among sellers that participate, the rule for allocating visits shapes how they compete. 
Bidding for prominence can direct buyers to sellers that offer a better chance of a match \citep{chen2018intermediaries}. 
When exposure depends on both commissions and prices, sellers compete on both margins \citep{teh2022intermediation}. 
For a fixed pool of sellers, \citet{dinerstein2018consumer} identify the trade-off from making price itself a ranking criterion. 
Giving cheaper offers more exposure encourages price cuts but can steer buyers away from products they value more.

How far a platform can steer buyers depends on its instruments and information. 
\citet{zhang2026consumer} studies a platform that uses contracts to allocate visits across sellers with different type of quality. 
\citet{ichihashi2026algorithmic} allow an algorithm to observe buyer-specific values and posted prices before recommending at most one product, which the buyer can accept or decline. 
Our platform chooses the next offer for inspection using only common quality and posted prices, and buyers learn their match via sequential searching.

\textbf{Recommendation algorithms and ranking design.}
One way to evaluate steering is to ask which ranking a platform would choose for a given objective. 
\citet{compiani2024online} compare rankings that maximize consumer surplus or platform revenue. 
Those objectives can overlap. 
In the setting studied by \citet{donnelly2024welfare}, personalization increased consumer surplus relative to a bestseller ranking even though the retailer placed weight on profitability. 
How much of this kind of gain buyers keep depends on how sellers respond. 
Better matches can make buyers less sensitive to price, allowing sellers to charge more \citep{kaye2024personalization}. 
These pricing responses can also be studied by comparing algorithms in a simulated market \citep{calvano2025artificial}. 

A seller's incentive to improve its score depends on what enters the score and on how much exposure a higher score earns. 
\citet{zhong2023platform} examines the weight on price together with the precision of product--buyer matches. 
With strategic content producers, the weights on predicted user behaviors also shape producers' incentives to supply content \citep{milli2023choosing}. 
Even with scores fixed, a platform can choose how heavily to favor high-scoring offers. 
\citet{hron2023modeling} study how this choice affects creators who compete for exposure, and \citet{chen2019topk} vary softmax temperature when sampling videos in a production candidate generator at YouTube. 
Our temperature parameter captures this choice at the point of selection. 

Competition for exposure can in turn change what users find on the platform. 
\citet{benporat2018game} design a recommendation rule that allocates exposure fairly and admits a stable equilibrium in producers' content choices. 
When users differ in their tastes, producers competing for exposure can specialize in different kinds of content \citep{jagadeesan2023supply}. 
Exploration matters for the resulting variety. 
\citet{yao2024unveiling} show that favoring the most relevant content with little exploration can increase current user satisfaction while reducing the variety available to future users. 

Spreading exposure can also help a platform learn about offers it seldom shows \citep{radlinski2007active,li2020bubblerank}. 
Over time, the learning rule can also change producers' incentives to invest in quality \citep{hu2026incentivizing}. 
Exploration motivates the minimum temperature in our model. 
It limits both the exposure advantage of higher quality and the traffic gained from a price cut. 
Holding information and product quality fixed lets us determine which equilibrium payoffs remain attainable under that restriction.

\textbf{Consumer search and endogenous pricing.}
A buyer's willingness to accept a price depends on what she expects to find by searching again. 
When inspection is costly, players might not check all available alternatives before making a decision \citep{stigler1961economics,weitzman1979optimal}. 
This gives sellers market power \citep{diamond1971model}, and differences in how buyers search can sustain price dispersion \citep{burdett1983equilibrium,stahl1989oligopolistic}. 
When products are differentiated, inspection reveals how well each offer fits the buyer. 
Equilibrium prices then reflect the value of the alternatives she can discover \citep{wolinsky1986true,anderson1999pricing}. 

The order of search affects which alternatives buyers reach. 
A prominent position changes a seller's demand and pricing incentives \citep{arbatskaya2007ordered,armstrong2009prominence,zhou2011ordered,armstrong2017ordered}. 
\citet{anderson2026searchdirection} ask which orders maximize joint profit or consumer surplus and which a position auction implements. 
In a finite product line, the outcome of one inspection can also change buyers' beliefs about the remaining offers \citep{nocke2024consumer}. 
In our continuum market, the distribution of future draws stays the same after each inspection. 
A seller can nevertheless change its own chances of being visited through its posted price, as in models of price-directed search \citep{choi2018consumer,ding2018price}. 
A change in the platform's rule can therefore alter both the prices sellers post and the value to buyers of one more inspection. 

\citet{li2026platform} develop a framework for studying how recommendation rules affect buyers' decisions to continue searching and sellers' choices of prices and advertising. 
We build on their framework to characterize the welfare boundary of a family of quality--price softmax rules. 
For each level of consumer surplus, we identify the highest and lowest industry profit and the rules that attain or approach these bounds. 
We also show how the boundary changes when the platform faces a cap on recommendation responsiveness.

\section{Model and Recommendation Design}
\label{sec:model}

\subsection{Market Environment}

There is a continuum of firms with total mass one and a continuum of consumers whose total mass is normalized to one.
\footnote{As in \citet{li2026platform}, the continuum can be viewed as the $n\to\infty$ limit of a finite market with $n$ firms and $n$ consumers.}
Firms have qualities $v\in\{v_H,v_L\}$, with
$$
  \Delta v\equiv v_H-v_L>0.
$$
The share of high-quality firms is $\mu\in(0,1)$, so the two masses of high quality and low quality products are respectively $\mu$ and $1-\mu$. 
Marginal production cost is normalized to zero. 

A consumer purchasing the product with quality $v_j$ at price $p_j$ receives
$$
  v_j+\varepsilon-p_j.
$$
Consumers have unit demand and perfect recall. 
There is no outside option and no blind buying. 
Each draw costs $s>0$. 
Match values are independent across consumer--seller pairs. The platform observes qualities and posted prices but not consumer-specific matches.
Before drawing, a consumer knows the equilibrium price profile and the platform-induced distribution of future types, but she learns the product-specific match value $\varepsilon$ only after inspection.

Let $u\in\mathbb R$ denote the stationary reservation utility: the value of
continuing search. A consumer
accepts the drawn product exactly when its realized utility
$v_j+\varepsilon-p_j$ is at least $u$. Define the type-specific acceptance
threshold
\begin{equation}
  x_j=u+p_j-v_j,
  \qquad j\in\{H,L\}.
  \label{eq:threshold}
\end{equation}
so that a type-$j$ product is accepted if and only if $\varepsilon\ge x_j$.

\begin{assumption}[Regularity] \label{ass:regularity}
The match shock $\varepsilon$ has support $[0,1]$, distribution function $F$, density $f$, and survival function $\barF=1-F$, with $f(x)>0$ on $(0,1)$. 
The hazard rate
$$
  \lambda(x)=\frac{f(x)}{\barF(x)}
$$
is continuously differentiable and weakly increasing on $(0,1)$. Define
$$
  M(x)\equiv\E[(\varepsilon-x)_+]
  =\int_x^\infty \barF(t)\dif t.
$$
The primitives satisfy
\begin{equation}
  0<\Delta v<\frac12,
  \qquad
  M(1-\Delta v)<s<M(\Delta v).
  \label{eq:primitive-interiority}
\end{equation}
\end{assumption}

The function $M$ is finite and continuously differentiable, with
\begin{equation}
  M'(x)=-\barF(x).
  \label{eq:M-derivative}
\end{equation}
Bounded support and the increasing-hazard restriction also imply
\begin{equation}
  \lim_{x\uparrow1}\lambda(x)=\infty.
  \label{eq:hazard-upper-boundary}
\end{equation}
The tail-integral identity, derivative in \eqref{eq:M-derivative}, and boundary property in \eqref{eq:hazard-upper-boundary} are derived in Appendix~\ref{app:distribution-identities}.
Let $x^s$ be the unique solution to $M(x^s)=s$. 
Condition \eqref{eq:primitive-interiority} is equivalent to
\begin{equation}
  \Delta v<x^s<1-\Delta v.
  \label{eq:xs-interiority}
\end{equation}
It leaves enough support on both sides of the homogeneous-product cutoff to
accommodate vertical differentiation while keeping equilibrium thresholds
interior.

\subsection{Recommender System}

We study how a platform allocates inspection opportunities across a fixed set of sellers within a product category.
\footnote{The sellers' products can be viewed as a pool of candidates identified before ranking. For an example of candidate retrieval followed by ranking, see Yingji Pan, Bing Zhou, and Yuri M. Brovman, ``Evolving Recommendations: A Personalized User-Based Ranking Model,'' \url{https://innovation.ebayinc.com/stories/evolving-recommendations-a-personalized-user-based-ranking-model/} (accessed October 27, 2026).}
The platform chooses how strongly higher quality and lower posted prices increase a seller's exposure. These inputs reflect marketplace ranking practices: eBay's Best Match, for example, includes item prices, return policies, handling times, and sellers' track records among its ranking criteria.\footnote{See eBay, ``Optimizing your listings for Best Match,'' \url{https://www.ebay.com/help/selling/listings/creating-managing-listings/optimizing-listings-best-match?id=4166} (accessed October 27, 2026).}
In the model, $v$ summarizes attributes valued in common, such as seller reliability and service quality, while $\varepsilon$ captures individual product fit learned through inspection.

\paragraph{Scores and response coefficients.}
The platform assigns a type-$j$ product the score
\[
  S_j=\alpha v_j-(1-\alpha)p_j,
  \qquad \alpha\in[0,1].
\]
The parameter $\alpha$ is the normalized quality weight and $1-\alpha$ is the normalized price weight. At $\alpha=1$ the score rewards quality alone; at $\alpha=0$ it rewards lower prices alone.
The choice of score weights is itself a design problem; \citet{milli2023choosing} study normalized weights on predicted user behaviors in a model with strategic content producers. Here $\alpha=1/2$ ranks offers by $v-p$, the common component of net utility. This weight need not maximize consumer surplus, because changing the weights also changes sellers' equilibrium prices.

A direct economic antecedent is the quality--price softmax rule in the stylized model of \citet[Section~I.B, equation~(8)]{dinerstein2018consumer}. Their specification illustrates the trade-off between directing consumers toward attractive offers and inducing price competition. It is an analytical design benchmark rather than a description of eBay's complete deployed algorithm. We use this exposure family to characterize its welfare possibilities in a search market.
As in \citet{hron2023modeling}, the platform maps scores into exposure through a softmax rule with recommendation temperature $\sigma>0$. Each seller's exposure is proportional to
\begin{equation}
  \exp\left\{\frac{\alpha v-(1-\alpha)p}{\sigma}\right\}
  =\exp\{\theta_q v-\theta_p p\},
  \label{eq:softmax-response}
\end{equation}
where the effective quality and price intensities and inverse temperature are
\begin{equation}
  \theta_q\equiv\frac{\alpha}{\sigma},
  \qquad
  \theta_p\equiv\frac{1-\alpha}{\sigma},
  \qquad
  \tau\equiv\frac1\sigma=\theta_q+\theta_p.
  \label{eq:intensities}
\end{equation}
The normalized weight controls the composition of the response, while inverse temperature controls its overall strength. A large reported quality weight therefore need not imply strong quality guidance if temperature is also large.

\paragraph{Random selection and continuum exposure.}
For a finite candidate set, softmax has an auxiliary random-index representation. Write $S_i=\alpha v_i-(1-\alpha)p_i$ for seller $i$'s score and let
\[
  Y_i=S_i+\sigma\xi_i,
\]
where the $\xi_i$ are independent draws from a standard type-I extreme-value distribution. Selecting the seller with the largest index gives
\begin{equation}
  \Pr\{i\text{ is selected}\}
  =\frac{\exp\{S_i/\sigma\}}{\sum_k \exp\{S_k/\sigma\}}.
  \label{eq:finite-softmax}
\end{equation}
The auxiliary shocks implement exposure randomization and are redrawn for each inspection. The rule can thus select one candidate on each recommendation request; its probabilities describe the allocation of opportunities across repeated requests. These shocks are separate from the match values $\varepsilon$, which remain fixed for each consumer--seller pair and are learned only upon inspection. Our analysis studies the static allocation effects of randomization and abstracts from the learning value discussed in Section~\ref{sec:literature}. In \citet[Section~1.1]{hron2023modeling}, positive temperature similarly represents dispersed exposure, including attention beyond the highest-ranked item. We adopt the softmax link as a maintained exposure technology.

Stochastic selection and temperature control also appear in production recommendation components. \citet[Sections~4.1, 5, and~6.2.1]{chen2019topk} describe a YouTube candidate generator that samples from softmax probabilities over retrieved candidates and varies temperature at serving time. Its candidate nominations are subsequently processed by a separate ranking model. This provides a concrete example of score-based random selection and serving-temperature choice. Our quality--price index and stationary commerce search environment remain distinct economic assumptions; the example supports these operational building blocks rather than identifying the complete system with our model.

In the continuum market, index sellers by $i\in[0,1]$ and write $\mathbf p$ for the posted price profile. The normalized exposure density and its normalizer are
\begin{equation}
  \omega(i;\mathbf p)=\frac{\exp\{\theta_q v(i)-\theta_p p(i)\}}{\mathcal Z(\mathbf p)},
  \qquad
  \mathcal Z(\mathbf p)=\int_0^1 \exp\{\theta_q v(k)-\theta_p p(k)\}\dif k.
  \label{eq:exposure-density}
\end{equation}
The probability of inspecting a group of sellers is the integral of this density over that group. At type-symmetric prices $(p_H,p_L)$, the high-quality draw probability is
\begin{equation}
  \rho=
  \frac{\mu\exp\{S_H/\sigma\}}
  {\mu\exp\{S_H/\sigma\}+(1-\mu)\exp\{S_L/\sigma\}}.
  \label{eq:recommendation}
\end{equation}
For a finite candidate set with type-symmetric prices, summing \eqref{eq:finite-softmax} by quality and letting candidate shares converge to $\mu$ and $1-\mu$ gives \eqref{eq:recommendation}. This calculation motivates the continuum rule; the model takes the density in \eqref{eq:exposure-density} as primitive. It does not require drawing an independent random index for every point of a continuum or establishing convergence of the entire finite-market pricing equilibrium.

Conditional on the quality drawn, inspection is uniform within that type. Population shares enter \eqref{eq:recommendation} because exposure is allocated across individual sellers. Equal scores give every seller the same exposure density, so high quality receives its population share $\mu$, rather than one half of inspections. Recommendation shares also differ from purchase shares because consumers may reject a product after learning their match.

\paragraph{The role of each recommendation input.}
Writing $\Delta p\equiv p_H-p_L$, the logarithm of the ratio of high-quality to low-quality inspection shares is
\begin{equation}
  \log\frac{\rho}{1-\rho}
  =\log\frac{\mu}{1-\mu}
  +\frac{\alpha\Delta v}{\sigma}
  -\frac{(1-\alpha)\Delta p}{\sigma}.
  \label{eq:logodds}
\end{equation}
The first term is the logarithm of the ratio of high-quality to low-quality seller shares; the remaining terms give the quality premium and price penalty. Holding prices and other inputs fixed, high-quality exposure is strictly increasing in $\mu$ and $\theta_q$; it increases with $\Delta v$ whenever $\theta_q>0$ and decreases with $\Delta p$ whenever $\theta_p>0$.
Hence, when $\Delta p\ge0$, raising $\alpha$ at a fixed $\sigma$ shifts exposure toward high quality through both a larger quality premium and a smaller price penalty. This is a comparison at given prices. Once sellers reprice, the price gap and the search environment also change, so equilibrium welfare cannot be inferred from this mechanical comparison alone.

The coefficients also have a direct interpretation in relative exposure. For any two sellers $i$ and $k$,
\begin{equation}
  \frac{\omega(i;\mathbf p)}{\omega(k;\mathbf p)}
  =\exp\{\theta_q[v(i)-v(k)]-\theta_p[p(i)-p(k)]\}.
  \label{eq:relative-exposure}
\end{equation}
At equal prices, a high-quality seller receives $e^{\theta_q\Delta v}$ times the exposure density of a low-quality seller. Holding other offers fixed, a price cut of $\Delta>0$ multiplies the seller's relative exposure by $e^{\theta_p\Delta}$. Quality guidance determines the first premium; price discipline determines the second reward. These comparisons describe exposure incentives before the consumer evaluates a match.

\paragraph{Temperature and the hardmax boundary.}
Temperature governs exposure dispersion conditional on a score profile. A higher $\sigma$ spreads exposure more evenly across sellers and moves $\rho$ toward $\mu$; a lower $\sigma$ magnifies the advantage of whichever type currently has the higher score. Holding $S_H$ and $S_L$ fixed,
\[
  \lim_{\sigma\to\infty}\rho=\mu,
  \qquad
  \lim_{\sigma\downarrow0}\rho=
  \begin{cases}
    1,&S_H>S_L,\\
    0,&S_H<S_L,\\
    \mu,&S_H=S_L.
  \end{cases}
\]
For fixed unequal scores, the zero-temperature limit therefore selects the highest-scoring type. Softmax nests the hardmax ranking of \citet{hron2023modeling} as a boundary case.\footnote{\citet{hron2023modeling} call $\sigma=0$ ``hardmax exposure.'' Because \eqref{eq:recommendation} is undefined at $\sigma=0$, we treat hardmax as the fixed-score limit $\sigma\downarrow0$.}
We restrict feasible active rules to $\sigma>0$, retaining positive exposure for both types at finite scores and smooth pricing incentives.

These fixed-score limits do not determine an equilibrium limit when prices change with temperature. The score difference is $S_H-S_L=\alpha\Delta v-(1-\alpha)\Delta p$, and both the weight and the equilibrium price gap may change along a parameter path. Temperature also does not measure score accuracy, match precision, or information quality. Match values and their distribution remain fixed as it changes; the present static model has no learning or endogenous-content motive.

\paragraph{Normalization and the scope of the rule.}
With unrestricted temperature, normalizing the score weights to sum to one loses no nonzero pair of nonnegative linear coefficients. Choosing $(\alpha,\sigma)$ is equivalent to choosing $(\theta_q,\theta_p)$ with positive sum:
\[
  \alpha=\frac{\theta_q}{\theta_q+\theta_p},
  \qquad
  \sigma=\frac1{\theta_q+\theta_p}.
\]
A temperature floor, introduced in Section~\ref{sec:limited}, limits their sum on the fixed quality--price scale of the model.

For comparison, the softmax index $(v-\beta p)/\sigma_D$ in the illustration of \citet{dinerstein2018consumer}, with finite $\beta\geq0$, corresponds to
\[
  \theta_q=\frac1{\sigma_D},\quad
  \theta_p=\frac{\beta}{\sigma_D}
  \quad\Longleftrightarrow\quad
  \alpha=\frac1{1+\beta},\quad
  \sigma=\frac{\sigma_D}{1+\beta}.
\]
Varying $\beta$ at fixed $\sigma_D$ changes both composition and total responsiveness in our coordinates. Our fixed-temperature problem instead holds $\theta_q+\theta_p$ fixed and divides that response between the two attributes. This mapping is a correspondence between exposure formulas. In their illustration $\sigma_D$ measures noise in quality assessment; our platform observes common quality and chooses exposure responsiveness through $\sigma$.

The exponential link imposes substantive restrictions. Relative exposure depends only on sellers' quality and price differences, even when other offers change. Quality and price enter linearly, and an atomistic seller faces the constant own-price exposure semielasticity $-\theta_p$ because its price does not affect the aggregate normalizer. A richer rule could make this response depend on seller identity, price levels, or competing offers. Positive exposure under finite rules also prevents exact elimination of a quality type, helping explain why some welfare boundary payoffs can only be approached through sequences of systems. The platform here cannot separately exclude a quality type, use arbitrary price-contingent promotion, or personalize on unobserved matches. Randomizing exposure within a fixed rule is distinct from publicly choosing a lottery over recommendation regimes; we study the former. Our welfare characterization is exact for this family and information structure; extending its global boundaries to another exposure mapping requires a separate analysis.

Pure price, $\alpha=0$ at finite $\sigma$, remains an active rule because a seller can gain exposure by cutting its price. It differs from passive discovery, $\theta_q=\theta_p=0$, introduced below as a separate benchmark.

\subsection{Timing and Design Objectives}

The game proceeds as follows. First, the platform publicly commits to a recommender system $(\alpha,\sigma)\in[0,1]\times(0,\infty)$. Second, firms observe their quality types and simultaneously choose posted prices. Third, consumers observe the equilibrium environment, search sequentially, and decide when to purchase. The platform applies the committed quality--price rule at every inspection, so sellers anticipate the exposure consequences of their prices.

Each rule generates an equilibrium allocation, price profile, and search process. Let $\CS(\alpha,\sigma)$ denote aggregate consumer surplus, net of payments and inspection costs, and let $\Pi(\alpha,\sigma)$ denote aggregate industry profit. Social welfare is $W(\alpha,\sigma)=\CS(\alpha,\sigma)+\Pi(\alpha,\sigma)$; prices transfer surplus between consumers and sellers, while the products purchased and the costs of search determine the total gains. Section~\ref{sec:equilibrium} derives these payoffs from the continuation equilibrium.

Our central design object is the set of consumer-surplus and industry-profit pairs generated by the feasible recommendation rules. Within this family of recommender systems, we compare three objectives:
\begin{equation}
\begin{aligned}
  \text{Consumer objective:}\quad
  &\sup_{\alpha\in[0,1],\,\sigma>0}\CS(\alpha,\sigma),\\
  \text{Industry objective:}\quad
  &\sup_{\alpha\in[0,1],\,\sigma>0}\Pi(\alpha,\sigma),\\
  \text{Social objective:}\quad
  &\sup_{\alpha\in[0,1],\,\sigma>0}W(\alpha,\sigma).
\end{aligned}
  \label{eq:design-objectives}
\end{equation}
All three criteria incorporate sellers' pricing responses and consumers' optimal search. The consumer criterion evaluates the gains retained by buyers, the industry criterion aggregates profits across both quality types, and the social criterion evaluates total surplus. Characterizing the full payoff set identifies the rules favored by each criterion, the possibilities for mutual gains, and the trade-offs between efficiency and the division of surplus.

Finite active rules have $\sigma>0$, or equivalently nonnegative intensities with a positive sum. We also study passive discovery, $\theta_q=\theta_p=0$, as a separate benchmark and a limit of active rules. Passive discovery draws sellers in population proportions while preserving the same inspection cost and product pool. Zero temperature is considered only through limits of feasible rules. We use suprema in \eqref{eq:design-objectives} because a welfare bound may be approached without being attained by any finite rule. Section~\ref{sec:welfare-set} characterizes the full payoff set and its limiting boundary under the same assumptions, and Section~\ref{sec:objectives} locates the consumer, industry, and social optima within it. Section~\ref{sec:limited} then imposes a positive temperature floor and examines how the restriction changes the attainable welfare set and the trade-offs among these objectives.

\section{Search and Pricing Equilibrium}
\label{sec:equilibrium}

Fix a feasible system $(\alpha,\sigma)$ and a symmetric type-contingent price profile $(p_H,p_L)$. 
At every search position, the platform draws a high-quality type with probability $\rho$ and a low-quality type with probability $1-\rho$, then samples uniformly from the continuum of firms of that type. 
Because a countable search history removes only a measure-zero set of firms, the distribution of the next draw is unchanged by past inspections.
Consequently, except for the realized utility of the product currently in hand, every consumer faces the same decision problem at each search position, and search follows a stationary rule. 
Because the continuation value of search is therefore $u$ at every position, the reservation utility $u$ defined in Section~\ref{sec:model} also equals the \emph{ex ante} expected utility of the entire search process.

\subsection{Stationary Search and Market Demand}

Following the stationary-search logic of \citet{lippman1976economics}, the reservation utility $u$ expands over one draw as
$$
\begin{aligned}
  u={}&-s+\rho\E[\max\{v_H+\varepsilon-p_H,u\}] \\
      &+(1-\rho)\E[\max\{v_L+\varepsilon-p_L,u\}],
\end{aligned}
$$
where the right-hand side is the expected value of one draw: 
the consumer pays the search cost $s$ and then either purchases the drawn product or continues, in which case the continuation value is again $u$.

Using the thresholds in \eqref{eq:threshold}, this Bellman equation reduces to the reservation equation
\begin{equation}
  \rho M(x_H)+(1-\rho)M(x_L)=s.
  \label{eq:reservation}
\end{equation}

Upon drawing a type-$j$ product, the consumer purchases it and exits search if and only if $\varepsilon\ge x_j$. 
The probability that a draw ends search is therefore
$$
  \varphi=\rho\barF(x_H)+(1-\rho)\barF(x_L).
$$
Because search is stationary, each draw ends the process with probability $\varphi$. 
The probability that search lasts at least $n+1$ draws is $(1-\varphi)^n$, so summing these tail probabilities gives the expected number of draws:
$$
  \sum_{n=0}^{\infty}(1-\varphi)^n=\frac1\varphi.
$$
Hence each consumer makes $1/\varphi$ draws in expectation. 
With a unit mass of consumers, aggregate search volume, defined as the total number of draws, is also $1/\varphi$.

\subsection{Seller Pricing}

Consider a type-$j$ seller deviating to price $p$. The mass of an individual
seller is zero, so the deviation does not change the score normalizer, the
distribution of future draws, the reservation utility, or the stopping
probability. Its limiting profit density from choosing $p$ is
$$
  \pi_j(p)
  =\frac{1}{\varphi}\,
   p\,
   \frac{\exp\left\{[\alpha v_j-(1-\alpha)p]/\sigma\right\}}
        {\mu\exp\{S_H/\sigma\}+(1-\mu)\exp\{S_L/\sigma\}}
   \barF(u+p-v_j).
$$
The seller solves
$$
  \max_{p\in\mathbb R}\;\pi_j(p).
$$

Lemma~\ref{lem:pricing} gives the seller's pricing response in detail.

\begin{lemma}[Seller Pricing]
\label{lem:pricing}
Fix a type $j$ and any reservation utility $u\in\mathbb R$. Under
Assumption~\ref{ass:regularity}, the seller's price problem has the following
solution, where
$\lambda(0+)\equiv\lim_{x\downarrow0}\lambda(x)$.
\begin{enumerate}[label=(\roman*),leftmargin=*,itemsep=0.3em]
  \item If $1+v_j-u\le0$, maximum profit is zero and the best-response set is
  $[1+v_j-u,\infty)$.
  \item If $v_j-u\le0<1+v_j-u$, there is a unique global maximizer with an
  interior acceptance threshold.
  \item If $v_j-u>0$, the unique global maximizer is determined as follows:
  \begin{enumerate}[label=(\alph*),leftmargin=2em,itemsep=0.2em]
    \item if $[\theta_p+\lambda(0+)](v_j-u)<1$, the maximizer has an
    interior acceptance threshold;
    \item if
    $\theta_p(v_j-u)\le1\le[\theta_p+\lambda(0+)](v_j-u)$, the maximizer is
    $p_j=v_j-u$, and its acceptance threshold is zero;
    \item if $\theta_p(v_j-u)>1$, the maximizer is $p_j=1/\theta_p$, and its
    acceptance threshold is strictly negative.
  \end{enumerate}
\end{enumerate}
For an interior acceptance threshold, the seller's unique best response is
characterized by
\begin{equation}
  \frac1{p_j}=\lambda(u+p_j-v_j)+\theta_p.
  \label{eq:pricing}
\end{equation}
\end{lemma}
\begin{proof}
See Appendix~\ref{app:proof-pricing}.
\end{proof}

Equation~\eqref{eq:pricing} highlights two forces disciplining seller prices.
A higher price reduces demand both by making consumers less likely to purchase the product after inspection and by lowering its visibility in the recommender system. 
The optimal markup balances the resulting demand losses against the higher revenue per sale. 
The boundary cases in the lemma describe when the relevant acceptance threshold leaves the interior of the match-value support.

\begin{definition}[Fixed Recommender System Continuation Equilibrium]
\label{def:equilibrium}
\leavevmode\par
Given $(\mu,s,\alpha,\sigma)$, a continuation equilibrium is a tuple
$(p_H,p_L,\rho,u)$ such that each $p_j$ solves the seller problem,
$\rho$ satisfies \eqref{eq:recommendation}, and the induced thresholds satisfy
the reservation equation \eqref{eq:reservation}.
\end{definition}

\begin{proposition}[Equilibrium Ordering and Interiority]
\label{prop:ordering}
Under Assumption~\ref{ass:regularity}, every continuation equilibrium
satisfies
$$
  0<x_H<x^s<x_L<1,
$$
and
\begin{equation}
  0\le p_H-p_L<\Delta v,
  \qquad
  0<x_L-x_H\le\Delta v.
  \label{eq:equilibrium-gaps}
\end{equation}
Moreover,
\[
  v_H-p_H>v_L-p_L,
  \qquad
  \barF(x_H)>\barF(x_L),
  \qquad
  M(x_H)>M(x_L).
\]
If $\lambda$ is strictly increasing on $[x_H,x_L]$, then $p_H>p_L$.
\end{proposition}
\begin{proof}
See Appendix~\ref{app:proof-ordering}.
\end{proof}

The proposition first rules out all boundary threshold cases. 
Even a high-quality product is rejected after a sufficiently poor match, while a low-quality product is accepted after a sufficiently good match.
Therefore, equilibrium pricing remains in the smooth interior region characterized by \eqref{eq:pricing}. 
The result then separates vertical differentiation into a price premium and a remaining net-value advantage. 
The high-quality seller charges a weakly higher price, and the comparison is strict when the hazard rate is strictly increasing on the equilibrium threshold interval. 
Because the low-quality offer is evaluated at a higher acceptance threshold, the increasing hazard rate makes its conditional demand weakly more sensitive to a marginal price increase. 
Since the visibility penalty from a higher price is common across types, the low-quality seller cannot sustain a larger markup.
Because both types have the same zero marginal production cost, this ordering is entirely demand driven.
Yet the high-quality price premium is smaller than the quality gap, $p_H-p_L<\Delta v$. 
Therefore, high quality retains a strict net-value advantage, $v_H-p_H>v_L-p_L$. 
Conditional on inspection, it is accepted with strictly higher probability, $\barF(x_H)>\barF(x_L)$, and contributes more expected surplus above the reservation utility, $M(x_H)>M(x_L)$.

\begin{corollary}[Fixed Recommender System Equilibrium Characterization]
\label{cor:equilibrium-characterization}
Under Assumption~\ref{ass:regularity}, a tuple $(p_H,p_L,\rho,u)$ is a fixed-recommendation continuation equilibrium if and only if it satisfies the recommendation rule \eqref{eq:recommendation}, the reservation equation \eqref{eq:reservation}, and the two seller pricing equations \eqref{eq:pricing}.
\end{corollary}
\begin{proof}
See Appendix~\ref{app:proof-equilibrium-characterization}.
\end{proof}

The corollary condenses the remaining equilibrium conditions into a smooth system. 
Its if-and-only-if form is important: solving the recommendation rule, the reservation equation, and the two pricing equations is not merely necessary but sufficient for equilibrium. 
This equivalence supports the scalar reduction below.

\subsection{Equilibrium and Payoff Accounting}

For $x\in(0,1)$, define
$$
  h(x;\theta_p)
  \equiv x-\frac1{\lambda(x)+\theta_p}.
$$
The pricing and threshold equations imply
\begin{equation}
  h(x_j;\theta_p)=u-v_j,
  \qquad
  p_j=\frac1{\lambda(x_j)+\theta_p}.
  \label{eq:h-system}
\end{equation}
For a fixed design, define the reservation-utility interval
\begin{equation}
  \mathcal U(\theta_p)\equiv[\underline u,\overline u],
  \qquad
  \underline u\equiv h(x^s;\theta_p)+v_L,
  \qquad
  \overline u\equiv h(x^s;\theta_p)+v_H.
  \label{eq:scalar-domain}
\end{equation}
Appendix~\ref{app:proof-existence} shows that, for both types and every $u\in\mathcal U(\theta_p)$,
\[
u-v_j\in\left(h(0;\theta_p),h(1;\theta_p)\right).
\]
Strict monotonicity of $h(\cdot;\theta_p)$ then gives a unique interior threshold $x_j(u)$ and hence a unique price $p_j(u)$. 
Substituting these schedules into \eqref{eq:recommendation} gives the resulting exposure share $\rho(u)$.
On $\mathcal U(\theta_p)$, define
$$
  \Psi(u;\mu,\alpha,\sigma)
  \equiv \rho(u)M\left(x_H(u)\right)+[1-\rho(u)]M\left(x_L(u)\right).
$$
By Corollary~\ref{cor:equilibrium-characterization}, continuation equilibria are exactly the solutions in $\mathcal U(\theta_p)$ to the scalar equation
\begin{equation}
  \Psi(u;\mu,\alpha,\sigma)=s.
  \label{eq:scalar-equilibrium}
\end{equation}

\begin{lemma}[Equilibrium Existence]
\label{lem:existence}
Under Assumption~\ref{ass:regularity}, a fixed-quality continuation
equilibrium exists for every $(\mu,\alpha,\sigma)\in(0,1)\times[0,1]
\times(0,\infty)$.
\end{lemma}
\begin{proof}
See Appendix~\ref{app:proof-existence}.
\end{proof}

Economically, the reservation utility adjusts until the expected option value of another draw equals the search cost. 
At the lower endpoint of the reservation-utility interval $\mathcal U(\theta_p)$, the expected option value lies above the search cost, while at the upper endpoint it lies below.
Under Assumption~\ref{ass:regularity}, continuity therefore yields an interior solution, which establishes existence. 
To establish uniqueness, we impose the following curvature condition, which
disciplines how sellers' prices respond to the reservation utility.

\begin{assumption}[Concave Mills Ratio]
\label{ass:mills}
The hazard rate is twice continuously differentiable on $(0,1)$, and its
Mills ratio $1/\lambda(x)$ is weakly concave. Equivalently,
$$
  2[\lambda'(x)]^2\le\lambda''(x)\lambda(x)
  \qquad\text{for all }x\in(0,1).
$$
\end{assumption}

The Mills ratio has been widely studied in the mathematical literature \citep{merkle2004reciprocally,baricz2008mills,baricz2010geometrically}.
Assumption~\ref{ass:mills} imposes ordinary concavity on the inverse hazard.
The distributional shape requirements in Assumptions~\ref{ass:regularity} and~\ref{ass:mills} are satisfied by at least two familiar families: the $\operatorname{Beta}(1,b)$ family, $b>0$, which includes the uniform distribution as the case $b=1$, and a decreasing exponential distribution truncated to $[0,1]$.
\footnote{
For $\operatorname{Beta}(1,b)$, $\barF(x)=(1-x)^b$ and $1/\lambda(x)=(1-x)/b$, so the Mills ratio is weakly concave.  
For a decreasing exponential distribution with rate $\kappa>0$ truncated to $[0,1]$, $f_\kappa(x)=\kappa e^{-\kappa x}/(1-e^{-\kappa})$ and $1/\lambda_\kappa(x)=[1-e^{-\kappa(1-x)}]/\kappa$, whose second derivative is $-\kappa e^{-\kappa(1-x)}<0$.}

For distributions whose hazard is inconvenient to manipulate directly, \citet[Theorem~2(d)]{baricz2010geometrically} provides a useful sufficient condition stated in terms of the density.
\footnote{Let $\zeta=f'/f$.  
If $\zeta$ is differentiable and nonzero, $\lim_{x\uparrow1}f(x)/\zeta(x)=0$, and $x\mapsto\zeta'(x)/\zeta(x)^2$ is decreasing, then the Mills ratio is concave.}

To state these price responses compactly, define
\begin{equation}
  A_{\theta_p}(x)
  \equiv[\lambda(x)+\theta_p]^2+\lambda'(x),
  \qquad
  A_j\equiv A_{\theta_p}(x_j)>0.
  \label{eq:A}
\end{equation}

\begin{lemma}[Price Responses to the Reservation Utility]
\label{lem:price-u}
Under Assumptions~\ref{ass:regularity} and~\ref{ass:mills}, each best-response
price is locally continuously differentiable in $u$ along the seller's
best-response schedule, and
\begin{equation}
  \frac{\partial p_j}{\partial u}
  =-\frac{\lambda'(x_j)}{A_j}\le0,
  \qquad
  1+\frac{\partial p_j}{\partial u}
  =\frac{[\lambda(x_j)+\theta_p]^2}{A_j}>0.
  \label{eq:price-u}
\end{equation}
Moreover,
$$
  \frac{\partial p_H}{\partial u}
  \ge
  \frac{\partial p_L}{\partial u}.
$$
\end{lemma}
\begin{proof}
See Appendix~\ref{app:proof-price-u}.
\end{proof}

A higher reservation utility makes consumers more selective. 
Sellers partially accommodate this shift by weakly reducing prices, but the adjustment is less than one-for-one, so $x_j=u+p_j-v_j$ still rises. 
Concavity of the Mills ratio further implies that the high-quality seller's price falls weakly less than the low-quality seller's price. 
These price responses are the key input into the uniqueness result.

\begin{proposition}[Equilibrium Uniqueness]
\label{prop:uniqueness}
Under Assumptions~\ref{ass:regularity} and~\ref{ass:mills}, the continuation equilibrium is unique. 
Moreover, at the equilibrium,
$$
  \Psi_u<0.
$$
\end{proposition}
\begin{proof}
See Appendix~\ref{app:proof-uniqueness}.
\end{proof}

Lemma~\ref{lem:existence} and Proposition~\ref{prop:uniqueness} therefore establish a unique continuation equilibrium for every recommender system $(\alpha,\sigma)$. 
The strict inequality $\Psi_u<0$ has a direct economic interpretation. 
Raising $u$ increases both acceptance thresholds, so each type contributes less to the value of a draw. 
It also weakly widens the price gap. 
Because the high-quality price falls weakly less than the low-quality price, the recommendation rule shifts exposure weakly away from high quality. 
Both the within-type and the exposure-composition effects therefore reduce $\Psi$. 
This strict slope condition permits the implicit-function comparative statics stated next.

\begin{lemma}[Reservation-Utility Pass-Through]
\label{lem:ift}
Under Assumptions~\ref{ass:regularity} and~\ref{ass:mills}, for design parameter $a\in\{\alpha,\sigma\}$,
\begin{equation}
  \frac{\dif u}{\dif a}
  =-\frac{\Psi_a}{\Psi_u},
  \qquad
  \operatorname{sign}\!\left(\frac{\dif u}{\dif a}\right)
  =\operatorname{sign}(\Psi_a).
  \label{eq:ift}
\end{equation}
\end{lemma}
\begin{proof}
See Appendix~\ref{app:proof-ift}.
\end{proof}

Because $\Psi_u<0$, a design parameter that raises the value of a search draw at fixed $u$ also raises the equilibrium reservation utility. 
Equation~\eqref{eq:ift} therefore converts each direct effect $\Psi_a$ into the sign of the reservation utility response, scaled by the positive equilibrium multiplier $1/(-\Psi_u)$. 
This device underlies the discussion of recommender system design below.

In the continuation equilibrium, the profit densities of high- and low-quality sellers are
$$
  \pi_H=\frac{1}{\varphi}\frac{\rho}{\mu}\barF(x_H)p_H,
  \qquad
  \pi_L=\frac{1}{\varphi}\frac{1-\rho}{1-\mu}\barF(x_L)p_L.
$$
Let
\[
  \eta=\frac{\rho\barF(x_H)}{\varphi}
\]
denote high quality's share of purchases. This differs from its inspection share $\rho$ because high-quality products are more likely to be accepted after inspection.
Industry profit, obtained by integrating the profit densities over the masses of the two types, is therefore the average transaction price:\footnote{If the platform collects a fixed common ad valorem commission strictly between zero and one, maximizing its revenue or sellers' net industry profit is equivalent to maximizing $\Pi$; the common commission leaves pricing incentives unchanged.}
\begin{equation}
\begin{aligned}
  \Pi&=\mu\pi_H+(1-\mu)\pi_L\\
  &=\frac{\rho\barF(x_H)p_H+(1-\rho)\barF(x_L)p_L}{\varphi}
  =\eta p_H+(1-\eta)p_L.
\end{aligned}
\label{eq:revenue}
\end{equation}
Because $u$ is the \emph{ex ante} utility from entering search net of all search costs, consumer surplus is
\begin{equation}
  \CS=u.
  \label{eq:consumer-surplus}
\end{equation}
Welfare is therefore
$$
  W=\CS+\Pi=u+\Pi.
$$

\section{The Two Marginal Design Forces}
\label{sec:forces}

Recommender systems affect the division of surplus through the products consumers inspect and sellers' incentives to reprice. 
To identify these mechanisms, we vary the two effective intensities $\theta_q$ and $\theta_p$ separately. 
These comparisons describe how movement along each dimension of the parameter space changes exposure, search, and prices. 
They provide the foundation for characterizing the welfare set of the family indexed by $(\alpha,\sigma)$.

\subsection{Quality Guidance}

Hold $\theta_p$ fixed and increase $\theta_q$. 
At a fixed reservation utility, the pricing equations do not change. 
Equation~\eqref{eq:logodds} implies that exposure shifts toward high quality. 
The resulting increase in the value of a search draw is
\begin{equation}
  C_q
  \equiv
  \left.\frac{\partial\Psi}{\partial\theta_q}\right|_u
  =\left.\frac{\partial\rho}{\partial\theta_q}\right|_u
  [M(x_H)-M(x_L)]
  =\rho(1-\rho)\Delta v[M(x_H)-M(x_L)]>0.
  \label{eq:Cq}
\end{equation}
This gain raises the equilibrium reservation utility. 
Acceptance thresholds rise, and both types of sellers weakly lower their prices.

\begin{proposition}[Pure Quality Guidance]
\label{prop:quality-guidance}
Under Assumptions \ref{ass:regularity} and~\ref{ass:mills}, holding $\theta_p$ fixed, a marginal increase in $\theta_q$ has the following equilibrium effects:
\begin{enumerate}[label=(\roman*),leftmargin=*,itemsep=0.25em]
  \item consumer surplus strictly increases;
  \item both prices weakly decrease, with $\frac{\dif p_L}{\dif\theta_q}\le\frac{\dif p_H}{\dif\theta_q}\le0$;
  \item both acceptance thresholds strictly increase, with $\frac{\dif x_H}{\dif\theta_q}\ge\frac{\dif x_L}{\dif\theta_q}>0$;
  \item high-quality exposure strictly increases.
\end{enumerate}
\end{proposition}
\begin{proof}
See Appendix~\ref{app:proof-quality-guidance}.
\end{proof}

Quality guidance directly improves the composition of search opportunities at the initial reservation utility. 
This improvement raises the equilibrium reservation utility, making consumers more selective and causing both acceptance thresholds to increase strictly. 
Although $\theta_q$ does not enter the sellers' pricing equations directly, greater consumer selectivity makes demand weakly more sensitive to price and induces both types of sellers to weakly reduce their prices. 
Concavity of the Mills ratio implies that the low quality price falls weakly more than the high quality price, so the equilibrium price gap weakly widens. 
When $\theta_p>0$, however, the wider price gap shifts exposure weakly back toward low quality, partially offsetting the direct quality guidance effect. 
Proposition~\ref{prop:quality-guidance} shows that this equilibrium feedback cannot overturn the direct effect. 
Consequently, equilibrium exposure to high quality increases strictly. 
This improvement in the composition of search opportunities, together with weakly lower equilibrium prices, strictly raises consumer surplus.

\citet{dinerstein2018consumer} show how a ranking rule can strengthen price competition by giving sellers more exposure when they cut prices.
Proposition~\ref{prop:quality-guidance} identifies a complementary channel. 
Giving higher-quality products more exposure raises the value of continued search. 
Each seller must then compete with the better offer a buyer expects to find by searching again. 
Quality guidance can therefore strengthen price competition among sellers.

China's \emph{Guiding Opinions on Better Serving the Real Economy and Promoting the High-quality Development of E-commerce} call on platforms to give product quality and sellers' service reputations more weight in search rankings.
Suppose a platform responds by giving reliable sellers more exposure while keeping the visibility reward for a price cut fixed.
Buyers benefit directly because they see high-quality offers more often. These better alternatives can also strengthen price competition among sellers.

\subsection{Price Discipline}

Now hold $\theta_q$ fixed and increase $\theta_p$. At a fixed reservation
utility, differentiating \eqref{eq:pricing} gives
\begin{equation}
  \left.\frac{\partial p_j}{\partial\theta_p}\right|_u
  =-\frac1{A_j}<0,
  \qquad
  \left.\frac{\partial M(x_j)}{\partial\theta_p}\right|_u
  =\frac{\barF(x_j)}{A_j}>0.
  \label{eq:price-discipline-direct}
\end{equation}
Stronger price discipline directly lowers both prices and increases the search
value produced by each type. It also changes exposure. At fixed $u$,
\begin{equation}
  \left.\frac{\partial\rho}{\partial\theta_p}\right|_u
  =\rho(1-\rho)
  \left[-(p_H-p_L)
  +\theta_p\left(\frac1{A_H}-\frac1{A_L}\right)\right].
  \label{eq:rho-price-intensity}
\end{equation}
The direct score effect shifts attention away from the weakly more expensive
high-quality type, while the induced narrowing of the price gap restores some
of that exposure. The net exposure response is generally ambiguous.

Define the fixed-$u$ value of stronger price discipline by
\begin{equation}
  C_p\equiv
  \left.\frac{\partial\rho}{\partial\theta_p}\right|_u
  [M(x_H)-M(x_L)]
  +\rho\frac{\barF(x_H)}{A_H}
  +(1-\rho)\frac{\barF(x_L)}{A_L}.
  \label{eq:Cp}
\end{equation}

Applying Lemma~\ref{lem:ift} to this auxiliary experiment shows that
the equilibrium responses of reservation utility and consumer surplus have
the same sign as $C_p$.
The corresponding total price response is
\begin{equation}
  \frac{\dif p_j}{\dif\theta_p}
  =-\frac{1+\lambda'(x_j)\dif u/\dif\theta_p}{A_j}.
  \label{eq:pure_price_total_price}
\end{equation}

\begin{proposition}[Pure Price Discipline]
\label{prop:price-discipline}
Under Assumptions \ref{ass:regularity} and~\ref{ass:mills}, holding $\theta_q$ fixed, a marginal increase in $\theta_p$ has the following equilibrium effects:
\begin{enumerate}[label=(\roman*),leftmargin=*,itemsep=0.25em]
  \item consumer surplus strictly increases;
  \item both prices strictly decrease, with $ \frac{\dif p_H}{\dif\theta_p}\le\frac{\dif p_L}{\dif\theta_p}<0.$
  The first inequality is strict whenever $p_H>p_L$.
\end{enumerate}
\end{proposition}
\begin{proof}
See Appendix~\ref{app:proof-price-discipline}.
\end{proof}

Stronger price discipline operates through a direct price channel and an exposure composition channel. 
At the initial reservation utility, the greater visibility penalty induces both seller types to reduce prices, thereby raising the search value generated by each type. 
It also affects exposure in opposing directions. 
Because the high quality seller is weakly more expensive, the direct score effect shifts exposure toward low quality, while the induced narrowing of the price gap restores some exposure to high quality. 
If the second force is sufficiently strong, the composition effect is nonnegative and reinforces the strictly positive gains from both price reductions. 
Otherwise, the net exposure shift toward low quality reduces the expected value of a search opportunity. 
Assumption~\ref{ass:mills} implies that the seller's interior best response price $P(x)\equiv1/[\lambda(x)+\theta_p]$ is a concave function of the acceptance threshold $x$. 
This curvature limits the search value loss generated by the adverse exposure shift. 
After accounting for exposure weights, the search value gain from the high quality price reduction alone strictly exceeds the remaining composition loss. 
The low quality price reduction then adds another strictly positive gain.
Hence, whenever the two channels conflict, the direct price channel strictly dominates the adverse exposure composition channel. 
This dominance implies $C_p>0$ and a strict increase in consumer surplus.
Equilibrium prices also fall through two reinforcing channels: a higher $\theta_p$ directly strengthens the visibility penalty associated with a higher price and strictly lowers each seller's price at a fixed reservation utility, while the resulting increase in the reservation utility makes consumers more selective and weakly reinforces the price reduction. 
The high-quality price falls at least as much as the low-quality price, so stronger price discipline weakly narrows the equilibrium price gap $p_H-p_L$ and strictly narrows it whenever it is positive.

Proposition~\ref{prop:price-discipline} formalizes and extends the price-ranking mechanism in the toy example of \citet{dinerstein2018consumer}. 
Their exercise varies a single price-weight parameter: a larger weight rewards price cuts with greater visibility, makes seller demand more price sensitive, and lowers equilibrium prices, but may also redirect exposure toward the cheaper, lower-quality product. 
In that toy example, consumers are shown one product and do not search sequentially, so seller price responses do not operate through an endogenous reservation utility. 
Our $\theta_p$ isolates the same price-directed visibility margin but embeds it in sequential search. 
The exposure reward for a price cut enters \eqref{eq:pricing} through the additive term $\theta_p$, so a higher $\theta_p$ lowers each seller's optimal price at a fixed reservation utility.
The resulting price cuts make the draw in the future more valuable and raise consumers' reservation utility, so their greater willingness to reject an offer can reinforce the initial price decline.

China's Rules on Regulating Pricing Practices of Internet Platforms bars platforms from lowering a seller's search ranking to force a price cut. 
Suppose a platform responds by reducing the extra exposure gained from a lower price while keeping quality responsiveness fixed. 
The proposition then predicts higher posted prices and lower consumer surplus. 
This is a consumer cost of implementing the restriction through weaker price incentives.

\begin{table}[htbp]
\centering
\caption{Equilibrium Responses to the Two Recommendation Intensities}
\label{tab:forces}
\renewcommand{\arraystretch}{1.15}
\setlength{\tabcolsep}{5pt}
\small
\begin{tabularx}{\textwidth}{@{}>{\raggedright\arraybackslash}p{0.23\textwidth}
>{\raggedright\arraybackslash}X
>{\raggedright\arraybackslash}X@{}}
\toprule
\multicolumn{1}{c}{\textbf{Effect}}
& \multicolumn{1}{c}{\textbf{Quality guidance} $\theta_q\uparrow$}
& \multicolumn{1}{c}{\textbf{Price discipline} $\theta_p\uparrow$} \\
\midrule
\textit{Fixed $u$}
& $\rho\uparrow$ strictly.
& $p_j\downarrow$ and $M(x_j)\uparrow$ strictly. \\
\textit{Feedback via $u$}
& $u\uparrow$ raises $x_j$ strictly and lowers $p_j$ weakly. 
& $u\uparrow$ weakly reinforces both price cuts. \\
\textit{Dominant force}
& Composition gains dominate adverse price-gap feedback.
& Price-cut gains dominate any adverse composition effect. \\
\addlinespace[0.25em]
\mbox{\textit{High-quality exposure}}
& $\dif\rho/\dif\theta_q>0$.
& No general sign for $\dif\rho/\dif\theta_p$. \\
\textit{Equilibrium prices}
& $\dif p_L/\dif\theta_q\le\dif p_H/\dif\theta_q\le0$.
& $\dif p_H/\dif\theta_p\le\dif p_L/\dif\theta_p<0$. \\
\textit{Consumer surplus}
& $\dif\CS/\dif\theta_q>0$.
& $\dif\CS/\dif\theta_p>0$. \\
\bottomrule
\end{tabularx}
\end{table}

Table~\ref{tab:forces} summarizes the local equilibrium responses along the two dimensions of the recommendation family. 
Both intensities raise consumer surplus when increased separately, but they operate differently through exposure and prices. 
Therefore, even rules that leave consumers equally well off can yield different profits for sellers because both prices and the mix of purchases can differ. 
The next section traces the range of industry profits attainable at each level of consumer surplus.

\section{Welfare Set}\label{sec:welfare-set}

Each choice of the two recommendation intensities determines consumer surplus and industry profit in equilibrium. 
We characterize the closure of the welfare set generated by varying $(\alpha,\sigma)$, including payoff pairs attainable only in the limit.
We then identify the points on its boundary that maximize consumer surplus, industry profit, or total welfare.

\subsection{Welfare Bound}
Let
$$
U\equiv v_H+x^s, \qquad M(x^s)=s.
$$
Intuitively, $U$ equals welfare in a market containing only high-quality products, with the same match distribution and inspection cost, at a common price $\tilde p$ that supports active search. 
In this market, the reservation equation $M(u+\tilde p-v_H)=s$ gives $u=v_H+x^s-\tilde p$, while industry profit is $\Pi=\tilde p$. 
Thus $W=u+\Pi=U$, and the common price determines only how this surplus is divided between consumers and firms.

We first establish that $U$ bounds welfare under every finite recommendation rule, then show that pure-quality recommendations approach this bound.
Therefore, $U$ is exactly the upper bound of welfare.

By Proposition~\ref{prop:ordering}, $p_H\geq p_L$ and $x_H<x^s$. 
Since industry profit is the average transaction price, \eqref{eq:revenue} gives $\Pi=\eta p_H+(1-\eta)p_L\leq p_H$. 
Using the threshold identity $u+p_H=v_H+x_H$, we obtain
\begin{equation}
W=u+\Pi\leq u+p_H=v_H+x_H<U.
\label{eq:total-surplus-bound}
\end{equation}
Thus $U$ is an upper bound on welfare, and no finite rule attains it.

To show that the bound is sharp, set $\theta_p=0$ and let $\theta_q\to\infty$. 
Equation~\eqref{eq:logodds} becomes
$$
\frac{1-\rho}{\rho}=\frac{1-\mu}{\mu}\exp\{-\theta_q\Delta v\}\longrightarrow0,
$$
so $\rho\to1$. 
Proposition~\ref{prop:ordering} gives $x_H<x^s<x_L$, hence $0\leq M(x_L)<s$. 
Rearranging the reservation equation \eqref{eq:reservation} yields
$$
0\leq M(x_H)-s
=\frac{1-\rho}{\rho}[s-M(x_L)]
\leq s\frac{1-\rho}{\rho}\longrightarrow0.
$$
Because $M(\cdot)$ is continuous and strictly decreasing, $M(x_H)\to M(x^s)$ implies $x_H\to x^s$.

The purchase share also converges to one. 
Since $x_H<x_L$, high-quality products have a strictly higher acceptance probability. 
For every finite rule, $0<\rho<1$ and $\barF(x_L)>0$, so
$$
\rho<\eta =\frac{\rho\barF(x_H)}{\rho\barF(x_H)+(1-\rho)\barF(x_L)} <1.
$$
Thus $\eta\to1$. 
The price-gap bound $0\leq p_H-p_L<\Delta v$ then gives $0\leq(1-\eta)(p_H-p_L)\leq\Delta v(1-\eta)\to0$. 
Consequently,
$$
\begin{aligned}
W&=u+\eta p_H+(1-\eta)p_L\\
 &=v_H+x_H-(1-\eta)(p_H-p_L)\\
 &\longrightarrow v_H+x^s=U.
\end{aligned}
$$
Hence $U$ is the supremum of welfare over the recommendation family. 

\subsection{Four Benchmark Payoffs}

For finite recommendation intensities $\theta_q,\theta_p\geq0$, let $\mathcal F(\theta_q,\theta_p)=(u(\theta_q,\theta_p),\Pi(\theta_q,\theta_p))$ be the equilibrium payoff map, with consumer surplus as the first coordinate and industry profit as the second. The domain includes the passive-discovery benchmark $(0,0)$. Define four benchmark points:
\begin{align*}
A&=\mathcal F(0,0)=(u_A,\Pi_A),\\
B&=\left(u_B,\frac1{\lambda(x^s)}\right),\\
C&=(U,0),\qquad D=(u_D,0),
\end{align*}
where $u_A\equiv u(0,0)$ and $\Pi_A\equiv\Pi(0,0)$ are consumer surplus and industry profit under passive discovery, and $u_B\equiv U-1/\lambda(x^s)$ is consumer surplus at the pure-quality limit. The quantity $u_D$ is consumer surplus when prices are zero and inspections follow population shares; it is the unique solution to
\begin{equation}
\mu M(u_D-v_H)+(1-\mu)M(u_D-v_L)=s.
\label{eq:zero-price-population}
\end{equation}

Point $A$ is the passive-discovery equilibrium. Setting $\theta_q=\theta_p=0$ in \eqref{eq:logodds} gives $\rho=\mu$, so inspections follow population shares. Prices remain positive and satisfy $p_j=1/\lambda(x_j)$ for $j\in\{H,L\}$. Together with $\mu M(x_H)+(1-\mu)M(x_L)=s$ and $x_j=u+p_j-v_j$, these equations determine $u_A$ and the equilibrium prices; \eqref{eq:revenue} then determines $\Pi_A$. Thus $A$ retains both quality heterogeneity in search and positive seller markups.

Point $B$ is the pure-quality limit. With $\theta_p=0$ and $\theta_q\to\infty$, the pricing equation \eqref{eq:pricing} gives $p_H=1/\lambda(x_H)\to1/\lambda(x^s)>0$. Since $\Pi-p_H=-(1-\eta)(p_H-p_L)\to0$ and $W\to U$, as established above, the limiting payoff is $B$. Thus pure-quality recommendations approach the welfare bound with positive industry profit.

Point $C$ is approached when both $\theta_q$ and $\theta_p$ diverge. The pricing equation gives $0<p_j<1/\theta_p$ for $\theta_p>0$, so both prices and industry profit vanish. Moreover, $0\leq\theta_p(p_H-p_L)<1$, so \eqref{eq:logodds} implies $\rho\to1$ as $\theta_q\to\infty$. The reservation-equation argument above then gives $x_H\to x^s$, and hence $u=v_H+x_H-p_H\to U$. This limit combines efficient high-quality search with zero markups, assigning all welfare to consumers.

Point $D$ is the pure-price limit, obtained by setting $\theta_q=0$ and letting $\theta_p\to\infty$. Both prices again vanish. The hazards remain bounded on the common threshold interval established in Appendix~\ref{app:general-welfare-accounting}, so the pricing equation gives
\[
\theta_p(p_H-p_L)
=\frac{\theta_p[\lambda(x_L)-\lambda(x_H)]}
{[\lambda(x_H)+\theta_p][\lambda(x_L)+\theta_p]}
\longrightarrow0.
\]
Equation~\eqref{eq:logodds} therefore implies $\rho\to\mu$. With prices tending to zero, the reservation equation converges to \eqref{eq:zero-price-population}, yielding $u\to u_D$ and $\Pi\to0$. Thus $D$ combines zero markups with inspections in population proportions.

Propositions~\ref{prop:quality-guidance} and~\ref{prop:price-discipline} show that consumer surplus strictly increases with either recommendation intensity, holding the other fixed. Together with the benchmark characterizations above, this gives
\[
u_A<u_B<U,\qquad u_A<u_D<U.
\]

\subsection{The Full Welfare Set and Unique Implementation}

Let $\mathcal S$ be the payoff set of finite active rules, equivalently of $\theta_q,\theta_p\ge0$ with $\theta_q+\theta_p>0$, and let $\overline{\mathcal S}$ be its closure.
The coefficient pair $(0,0)$ represents passive discovery; its payoff $A$ is excluded from $\mathcal S$ but belongs to $\overline{\mathcal S}$.

\begin{theorem}[The attainable welfare set]\label{thm:payoff-set}
Under Assumptions~\ref{ass:regularity} and~\ref{ass:mills}, the closure $\overline{\mathcal S}$ is exactly the closed region bounded by:
\begin{enumerate}[label=(\roman*),leftmargin=*]
\item $AB$: the pure-quality path $\mathcal F(\theta_q,0)$, $0\le \theta_q<\infty$, together with its limit $B$;
\item $BC$: the efficient segment $(u,\Pi)=(U-p,p)$, $0\le p\le1/\lambda(x^s)$;
\item $DC$: the zero-profit segment $(u,0)$, $u_D\le u\le U$;
\item $AD$: the pure-price path $\mathcal F(0,\theta_p)$, $0\le \theta_p<\infty$, together with its limit $D$.
\end{enumerate}
Finite active rules implement every point in the interior of $\overline{\mathcal S}$, as well as every point on the boundary arcs $AB$ and $AD$ other than their endpoints.
These are all their payoffs, and each is implemented by a unique finite rule. 
Point $A$ is implemented only if passive discovery is admitted.
\end{theorem}
\begin{proof}
See Appendix~\ref{app:proof-payoff-set}.
\end{proof}

The theorem is an exact characterization even when the equilibrium has no closed-form solution. 
The pure-quality and pure-price paths, together with two straight limiting segments, determine the entire set; mixed systems fill its interior. 
To trace $AB$, set $\theta_p=0$ and increase $\theta_q$; to trace $AD$, set $\theta_q=0$ and increase $\theta_p$. For each rule, the equilibrium construction in Section~\ref{sec:equilibrium} determines prices, search behavior, and payoffs.
The straight segments are obtained from families of limiting payoffs. For $BC$, first let $\theta_q\to\infty$ at each fixed finite $\theta_p$. The resulting payoffs satisfy $u+\Pi=U$. Comparing these limits as $\theta_p$ increases from zero traces $BC$ from $B$ toward $C$: industry profit decreases toward zero and consumer surplus increases toward $U$.
For $DC$, first let $\theta_p\to\infty$ at each fixed finite $\theta_q$, so prices and industry profit vanish. Comparing these limits as $\theta_q$ increases from zero traces $DC$ from $D$ toward $C$, with consumer surplus increasing from $u_D$ toward $U$ along $\Pi=0$. The common endpoint $C$ is approached when $\theta_q,\theta_p\to\infty$. 

Consumers can obtain the same surplus from different combinations of quality guidance and price discipline. 
First, for each fixed $u\in(u_A,U)$, the compatible values of $\theta_p$ form an interval, with a unique $\theta_q$ accompanying each value.
Second, within this interval, increasing $\theta_p$ requires reducing $\theta_q$ to keep consumers equally well off: both prices fall, and purchases shift toward the weakly lower-priced, low-quality type.
Industry profit therefore falls strictly, as established in Lemma~\ref{lem:fixed-c-profit}. 
The lower end of the compatible interval for $\theta_p$ determines the upper profit bound, while the upper end determines the lower bound, with limits taken when necessary. 
Third, continuity of profit makes every profit strictly between the bounds attainable.
Varying $u$ and including the limiting payoffs fills the region enclosed by the four boundary paths; continuity of the profit bounds ensures that no further limiting payoffs lie outside that region. 
Finally, strict profit monotonicity identifies a unique $\theta_p$ for each payoff attained by a finite active rule.
The corresponding unique $\theta_q$ then gives a unique implementing rule.

Motivated by China's restriction on using lower search rankings to force sellers to cut prices, consider a hypothetical policy that reduces price responsiveness $\theta_p$.
Starting from a finite mixed rule with no cap on responsiveness, a small reduction in $\theta_p$ requires a corresponding increase in quality responsiveness $\theta_q$ to keep buyers equally well off. 
Better discovery offsets the higher prices charged by both types of sellers. 
Purchases shift toward high-quality products, and industry profit rises. 
With consumer surplus held fixed, total welfare rises by the same amount.

Relative to passive discovery, recommender adoption has three implications.
First, within our recommendation family, every finite active system raises consumer surplus above $u_A$.
Second, social welfare can also improve, depending on the system's design. 
For example, along the pure-quality path $AB$, welfare approaches $U>u_A+\Pi_A$, so sufficiently strong finite pure-quality systems deliver a welfare gain.
Finally, industry profit need not increase; whether firms also benefit depends on the profit profile of the pure-quality boundary. 

\paragraph{Pareto frontier.}
At each level of consumer surplus, the upper boundary $AB\cup BC$ gives the highest industry profit in $\overline{\mathcal S}$. 
Any point below this boundary is dominated by the point directly above it, which gives consumers the same surplus and the industry a higher profit. 
The entire segment $BC$ is Pareto efficient. 
At every point on it, total welfare equals its upper bound $U$, so a gain for one side must come at the expense of the other.
Depending on the match distribution, the frontier may also include points on $AB$ other than $B$.

\subsection{Consumer, Industry, and Social Optima}\label{sec:objectives}

The welfare set shows both how much welfare recommendation rules can generate and how that welfare is divided between consumers and firms. Let $\mathcal D=[0,1]\times(0,\infty)$ be the domain of finite active systems. Throughout the remaining analysis, we write $\mathcal F(\infty,0)=B$ and $\Pi(\infty,0)=1/\lambda(x^s)$ to include the limiting endpoint of the pure-quality path.

\begin{proposition}[Optimal payoffs and finite implementation]\label{prop:objectives}
The consumer and social objectives have no maximizer in $\mathcal D$, and
$$
\sup_{\mathcal D}u=\sup_{\mathcal D}W=U.
$$
Their optimal payoff sets in $\overline{\mathcal S}$ are respectively
$$
\{(U,0)\},\qquad
\{(U-p,p):0\le p\le1/\lambda(x^s)\}.
$$
The complete industry-optimal payoff set in the closure is
\begin{equation}
\left\{\mathcal F(\theta_q,0):
\theta_q\in\argmax_{t\in[0,\infty]}\Pi(t,0)\right\}.
\label{eq:general-industry-optimum}
\end{equation}
Every finite active industry optimum is a pure-quality rule. Such a rule exists exactly when the maximization in \eqref{eq:general-industry-optimum} has a solution $\theta_q\in(0,\infty)$, in which case it is implemented by $(\alpha,\sigma)=(1,1/\theta_q)$.
\end{proposition}
\begin{proof}
See Appendix~\ref{app:proof-objectives}.
\end{proof}

Geometrically, the consumer objective selects the rightmost point $C$, the industry objective selects the highest profit coordinate on $AB$, and the social objective selects the entire segment $BC$ on the line $u+\Pi=U$. 
Maximizing industry profit over the payoff closure therefore reduces to a one-dimensional optimization along the pure-quality boundary $AB$, including $A$ and $B$.
An interior maximizer balances prices against the composition of purchases. 
Along the pure-quality path, stronger quality guidance shifts purchases toward sellers with higher prices. 
It also improves buyers' search opportunities and induces both types to weakly lower their prices.
The consumer optimum requires both efficient discovery and vanishing rents. 
Social optimality requires efficient discovery but permits different divisions of its gains. 

In the complete-information benchmark of \citet{zhang2026consumer}, the platform observes seller types and allocates visits directly. 
Because it collects all seller operating profit through fixed fees, it chooses the allocation that maximizes industry profit. 
With uniform match values, this allocation gives each type half of all visits. 
For a given inspection mix, our pure-quality rule yields the same search threshold and seller prices as Zhang's benchmark. 
Proposition~\ref{prop:objectives} shows that industry profit remains highest on the pure-quality path even when the platform can also reward price cuts.

Appendix~\ref{sec:uniform-specialization} shows when our platform can reproduce Zhang's equal split. 
Under uniform matches, industry profit along the pure-quality path rises with $\rho(1-\rho)$, where $\rho$ is the share of inspections going to high-quality sellers. 
This term is largest at $\rho=1/2$. 
At that share, the gain from shifting purchases toward higher-priced sellers just offsets the loss from stronger price competition at the margin. 
Passive discovery gives high-quality sellers their population share of inspections, and positive quality guidance raises that share. 
If these sellers are a minority, the optimal rule promotes them until they receive half of all inspections. 
If high-quality sellers make up exactly half of the pool, passive discovery already gives each type half of all inspections. 
If high-quality sellers are a majority, their inspection share already exceeds one half under passive discovery. 
Promoting them would raise that share further and lower industry profit, so passive discovery is optimal in this case as well.

The next result describes all sequences of systems that approach the welfare or consumer-surplus bound.

\begin{proposition}[Systems approaching the welfare bound]\label{prop:sequences}
Consider any sequence of finite active systems $(\alpha_n,\sigma_n)\in\mathcal D$, with
$\theta_{q,n}=\alpha_n/\sigma_n$ and $\theta_{p,n}=(1-\alpha_n)/\sigma_n$.
Denote the induced consumer surplus and industry profit by $u_n$ and $\Pi_n$, with welfare $W_n=u_n+\Pi_n$. The welfare and consumer-surplus bounds are approached under the following necessary and sufficient conditions:
\begin{align}
W_n\longrightarrow U
&\quad\Longleftrightarrow\quad
\theta_{q,n}\longrightarrow\infty,
\label{eq:social-sequences}\\
u_n\longrightarrow U
&\quad\Longleftrightarrow\quad
\theta_{q,n}\longrightarrow\infty
\quad\text{and}\quad
\theta_{p,n}\longrightarrow\infty.
\label{eq:consumer-sequences}
\end{align}
Convergence of $W_n$ to $U$ does not require $\theta_{p,n}$ to converge.
For any target industry profit $0<p\leq1/\lambda(x^s)$,
\[
(u_n,\Pi_n)\longrightarrow(U-p,p)
\quad\Longleftrightarrow\quad
\theta_{q,n}\longrightarrow\infty
\quad\text{and}\quad
\theta_{p,n}\longrightarrow\frac1p-\lambda(x^s).
\]
The zero-profit endpoint $C=(U,0)$ is covered by \eqref{eq:consumer-sequences}.
\end{proposition}
\begin{proof}
See Appendix~\ref{app:proof-sequences}.
\end{proof}

For any fixed $\alpha\in(0,1)$, letting $\sigma\downarrow0$ sends both $\theta_q$ and $\theta_p$ to infinity. 
The divergence of $\theta_q$ concentrates purchases on high-quality products and brings welfare toward $U$; the divergence of $\theta_p$ drives both prices and industry profit to zero. 
Thus every fixed interior weight yields the limiting payoff $C$, assigning all limiting welfare to consumers. 
With $\alpha=1$, $\theta_p$ remains zero and the payoff approaches $B$, where firms retain profit $1/\lambda(x^s)$. 
With $\alpha=0$, the payoff approaches $D$, where profit vanishes but welfare remains below $U$. 
Thus, as temperature vanishes, even an arbitrarily small fixed price weight eliminates the rents sustained under pure quality. 
An arbitrarily small fixed quality weight likewise eliminates the welfare loss under pure price. 
Both effects arise because lowering temperature amplifies the response to every attribute with a positive fixed weight.

To approach an efficient payoff with a fixed target industry profit $0<p\leq1/\lambda(x^s)$, let $\sigma\downarrow0$ and choose
$$
\alpha=1-\left[\frac1p-\lambda(x^s)\right]\sigma
$$
for sufficiently small $\sigma$. 
This choice keeps $\alpha\in(0,1)$ and holds $\theta_p=1/p-\lambda(x^s)$ fixed. 
Because $p$ is fixed, the term $[1/p-\lambda(x^s)]\sigma$ vanishes as $\sigma\downarrow0$. Hence $\alpha\to1$ and $\theta_q=\alpha/\sigma\to\infty$.
Proposition~\ref{prop:sequences} therefore gives $(u,\Pi)\to(U-p,p)$. 
Choosing a lower $p$ maintains stronger price competition and transfers more of the limiting welfare $U$ to consumers.

To leave sellers a positive share of the limiting surplus, the platform must keep the exposure reward for a price cut bounded as it lowers temperature. If the platform sets $\alpha=1-\sqrt{\sigma}$, the price weight vanishes more slowly than temperature. Almost all score weight then goes to quality, yet $\theta_p=(1-\alpha)/\sigma=1/\sqrt{\sigma}\to\infty$ and buyers receive all of $U$ at $C$.
\footnote{Appendix~\ref{app:distribution-examples} illustrates these results under uniform matches and shows how other admissible distributions change the relative positions of the boundary endpoints, the industry optimum, and the Pareto frontier.}
Reaching the efficient segment $BC$ in the limit requires temperatures arbitrarily close to zero. We next study which payoffs remain attainable under a positive temperature floor.

\section{Temperature Floors}\label{sec:limited}

Exploration provides a practical motivation for a temperature floor. 
First, platforms may want to give new products an opportunity to be seen before they have accumulated substantial user feedback. 
Second, exploration generates feedback on products that current recommendations would rarely display, helping the algorithm improve future recommendations. 
For example, \citet{chen2019topk} show that exploratory feedback can improve a production recommender system. 
Within the softmax family, keeping $\sigma$ bounded away from zero limits how strongly given score differences concentrate exposure, preserving exploration among eligible products. 
We take this requirement as given and study its consequences for the welfare set.

Let $\underline{\sigma}>0$ denote the temperature floor. Feasible active rules satisfy
\begin{equation}
\sigma\geq \underline{\sigma},
\qquad\text{equivalently}\qquad
0<\theta_q+\theta_p\leq\frac1{\underline{\sigma}}.
\label{eq:responsiveness-cap}
\end{equation}
The temperature floor limits the combined response of exposure to quality and price. 

\subsection{The Three Parts of the Constrained Boundary}

Finite active systems satisfying the floor correspond to all points in the following triangle except the point $(\theta_q,\theta_p)=(0,0)$, which represents passive discovery:
$$
T_{\underline{\sigma}}=\{(\theta_q,\theta_p):\theta_q,\theta_p\geq0,\ \theta_q+\theta_p\leq1/\underline{\sigma}\}.
$$
By continuity of $\mathcal F$, finite active payoffs approach $A=\mathcal F(0,0)$ as $(\theta_q,\theta_p)\to(0,0)$. Adding the origin therefore adds only the limiting payoff $A$. Moreover, compactness of $T_{\underline{\sigma}}$ and continuity of $\mathcal F$ make $\mathcal F(T_{\underline{\sigma}})$ closed, so it contains all limits of feasible active payoffs. The constrained payoff closure is therefore
\begin{equation}
\overline{\mathcal S}_{\underline{\sigma}}=\mathcal F(T_{\underline{\sigma}}).
\label{eq:constrained-payoff-closure}
\end{equation}

Define
\begin{align}
B_{\underline{\sigma}}&=\mathcal F(1/\underline{\sigma},0),\qquad D_{\underline{\sigma}}=\mathcal F(0,1/\underline{\sigma}),\label{eq:floor-endpoints}\\
\Gamma_{\underline{\sigma}}(\alpha)&=\mathcal F\!\left(\frac{\alpha}{\underline{\sigma}},\frac{1-\alpha}{\underline{\sigma}}\right)
\equiv\bigl(u_{\underline{\sigma}}(\alpha),\Pi_{\underline{\sigma}}(\alpha)\bigr),\qquad 0\leq\alpha\leq1.
\label{eq:binding-payoff-curve}
\end{align}
The constrained boundary consists of the retained pure-quality arc $AB_{\underline{\sigma}}$, the retained pure-price arc $AD_{\underline{\sigma}}$, and the connecting curve $\Gamma_{\underline{\sigma}}$.
At $\sigma=\underline{\sigma}$, increasing $\alpha$ from zero to one traces $\Gamma_{\underline{\sigma}}$ from $D_{\underline{\sigma}}$ to $B_{\underline{\sigma}}$.
The nonendpoints of $\Gamma_{\underline{\sigma}}$ are generated by mixed systems and lie inside the unrestricted welfare region.

\begin{proposition}[The constrained welfare boundary]\label{prop:floor-boundary}
The closure $\overline{\mathcal S}_{\underline{\sigma}}$ is bounded by the pure-quality arc from $A$ to $B_{\underline{\sigma}}$, the pure-price arc from $A$ to $D_{\underline{\sigma}}$, and $\Gamma_{\underline{\sigma}}$. 
Except for $A$, each point on the first arc is uniquely implemented by $\alpha=1$, and each point on the second by $\alpha=0$. 
Every nonendpoint of $\Gamma_{\underline{\sigma}}$ is uniquely implemented by a rule with $0<\alpha<1$ and $\sigma=\underline{\sigma}$.

If $\underline{\sigma}_2>\underline{\sigma}_1>0$, then
$$
\overline{\mathcal S}_{\underline{\sigma}_2}\subsetneq\overline{\mathcal S}_{\underline{\sigma}_1}.
$$
The curves $\Gamma_{\underline{\sigma}_1}$ and $\Gamma_{\underline{\sigma}_2}$ do not intersect. 
Every nonendpoint of $\Gamma_{\underline{\sigma}_2}$ lies strictly inside $\overline{\mathcal S}_{\underline{\sigma}_1}$; its two endpoints lie on the retained pure-quality and pure-price arcs of the larger set.
\end{proposition}
\begin{proof}
See Appendix~\ref{app:proof-floor-boundary}.
\end{proof}

A positive temperature floor bounds $\theta_q+\theta_p$, excluding the limiting segments $BC$ and $DC$ from the constrained payoff closure. 
Every constrained boundary payoff except $A$ has a unique finite implementation. 
Point $A$ remains a limit of active systems and is attained only if passive discovery is admitted.

Raising $\underline{\sigma}$ lowers the maximum feasible values of $\theta_q$ and $\theta_p$, shortening both retained arcs. 
The endpoint $B_{\underline{\sigma}}$ moves toward $A$ along $AB$, while $D_{\underline{\sigma}}$ moves toward $A$ along $AD$. 
Consumer surplus at both endpoints decreases: the chain rule and $u_{\theta_q},u_{\theta_p}>0$ give
$$
\begin{aligned}
\frac{\dif}{\dif \underline{\sigma}}u(1/\underline{\sigma},0)&=-\frac{u_{\theta_q}(1/\underline{\sigma},0)}{\underline{\sigma}^2}<0,\\
\frac{\dif}{\dif \underline{\sigma}}u(0,1/\underline{\sigma})&=-\frac{u_{\theta_p}(0,1/\underline{\sigma})}{\underline{\sigma}^2}<0.
\end{aligned}
$$
As $\underline{\sigma}\downarrow0$, the boundary limits in Theorem~\ref{thm:payoff-set} give $B_{\underline{\sigma}}\to B$ and $D_{\underline{\sigma}}\to D$. 
As $\underline{\sigma}\to\infty$, the parameter pairs $(1/\underline{\sigma},0)$ and $(0,1/\underline{\sigma})$ converge to $(0,0)$, so continuity of $\mathcal F$ gives $B_{\underline{\sigma}},D_{\underline{\sigma}}\to A$.

\begin{figure}[h]
\centering
\setstretch{1}
\caption{How a Higher Temperature Floor Changes the Welfare Boundary}
\label{fig:sigma-floor-regions}
\smallskip
\begin{tikzpicture}[rs welfare plot]
  \rsWelfareGeometry
  \def\rsUBone{.44}\def\rsUBtwo{.28}
  \def\rsUDone{.67}\def\rsUDtwo{.46}
  \pgfmathsetmacro{\rsPBone}{1-\rsUBone-\rsCurvature*pow(.5-\rsUBone,2)}
  \pgfmathsetmacro{\rsPBtwo}{1-\rsUBtwo-\rsCurvature*pow(.5-\rsUBtwo,2)}
  \pgfmathsetmacro{\rsPDone}{.45*pow((\rsUD-\rsUDone)/(\rsUD-\rsUA),1.4)}
  \pgfmathsetmacro{\rsPDtwo}{.45*pow((\rsUD-\rsUDtwo)/(\rsUD-\rsUA),1.4)}
  \def\rsFirstConnector{%
    .. controls (.57,.42) and (.84,.145) .. (.84,.105)
    .. controls (.84,.05) and (.75,.065) .. (\rsUDone,\rsPDone)}
  \def\rsSecondConnector{%
    .. controls (.39,.51) and (.62,.30) .. (.62,.245)
    .. controls (.62,.18) and (.54,.196) .. (\rsUDtwo,\rsPDtwo)}
  \path[fill=black!5] \rsUnrestrictedRegion;
  \path[rs lost band] \rsQualityArc{\rsUA}{\rsUBone}
    \rsFirstConnector \rsPriceArc{--}{\rsUDone}{\rsUA} -- cycle;
  \path[fill=black!17] \rsQualityArc{\rsUA}{\rsUBtwo}
    \rsSecondConnector \rsPriceArc{--}{\rsUDtwo}{\rsUA} -- cycle;
  \draw[rs finite arc] \rsQualityArc{\rsUA}{.5};
  \draw[rs finite arc] \rsPriceArc{}{\rsUA}{\rsUD};
  \draw[rs limiting edge] (.5,.5) -- (1,0);
  \draw[rs limiting edge] (\rsUD,0) -- (1,0);
  \draw[rs floor one] (\rsUBone,\rsPBone) \rsFirstConnector;
  \draw[rs floor two] (\rsUBtwo,\rsPBtwo) \rsSecondConnector;
  \rsWelfareAxes
  \rsWelfareBenchmarks
  \foreach \rsX/\rsY in {\rsUBone/\rsPBone,\rsUDone/\rsPDone,
                           \rsUBtwo/\rsPBtwo,\rsUDtwo/\rsPDtwo}
    \fill[black] (\rsX,\rsY) circle[radius=2pt];
  \node[above=5pt] at (\rsUBtwo,\rsPBtwo) {$B_{\underline{\sigma}_2}$};
  \node[above=5pt] at (\rsUBone,\rsPBone) {$B_{\underline{\sigma}_1}$};
  \node[below left=3pt] at (\rsUDtwo,\rsPDtwo) {$D_{\underline{\sigma}_2}$};
  \node[below left=3pt] at (\rsUDone,\rsPDone) {$D_{\underline{\sigma}_1}$};
  \node[anchor=east] at (.605,.255) {$\Gamma_{\underline{\sigma}_2}$};
  \node[anchor=east,fill=white] at (.817,.117) {$\Gamma_{\underline{\sigma}_1}$};
  \node at (.325,.405) {$\overline{\mathcal S}_{\underline{\sigma}_2}$};
  \node at (.84,.587) {$0<\underline{\sigma}_1<\underline{\sigma}_2$};
\end{tikzpicture}
\par\smallskip
{\footnotesize
  \rsWelfareSwatch{fill=black!17}\, Feasible at both floors\qquad
  \rsWelfareSwatch{rs lost band}\, Lost at the higher floor\qquad
  \rsWelfareSwatch{fill=black!5}\, Excluded at both floors\par}
\smallskip
\begin{minipage}{.98\textwidth}
\footnotesize
\textit{Notes.} The outer boundary is the unrestricted payoff boundary in Figure~\ref*{fig:full-payoff-set}. The lower-floor region includes both the darker gray area and the hatched band. Raising the floor moves the filled endpoints toward $A$ along the pure-quality and pure-price arcs. Except for its endpoints, $\Gamma_{\underline{\sigma}_2}$ lies strictly inside the lower-floor region. Every constrained payoff except $A$ has a finite active implementation. The curves are schematic.
\end{minipage}
\end{figure}
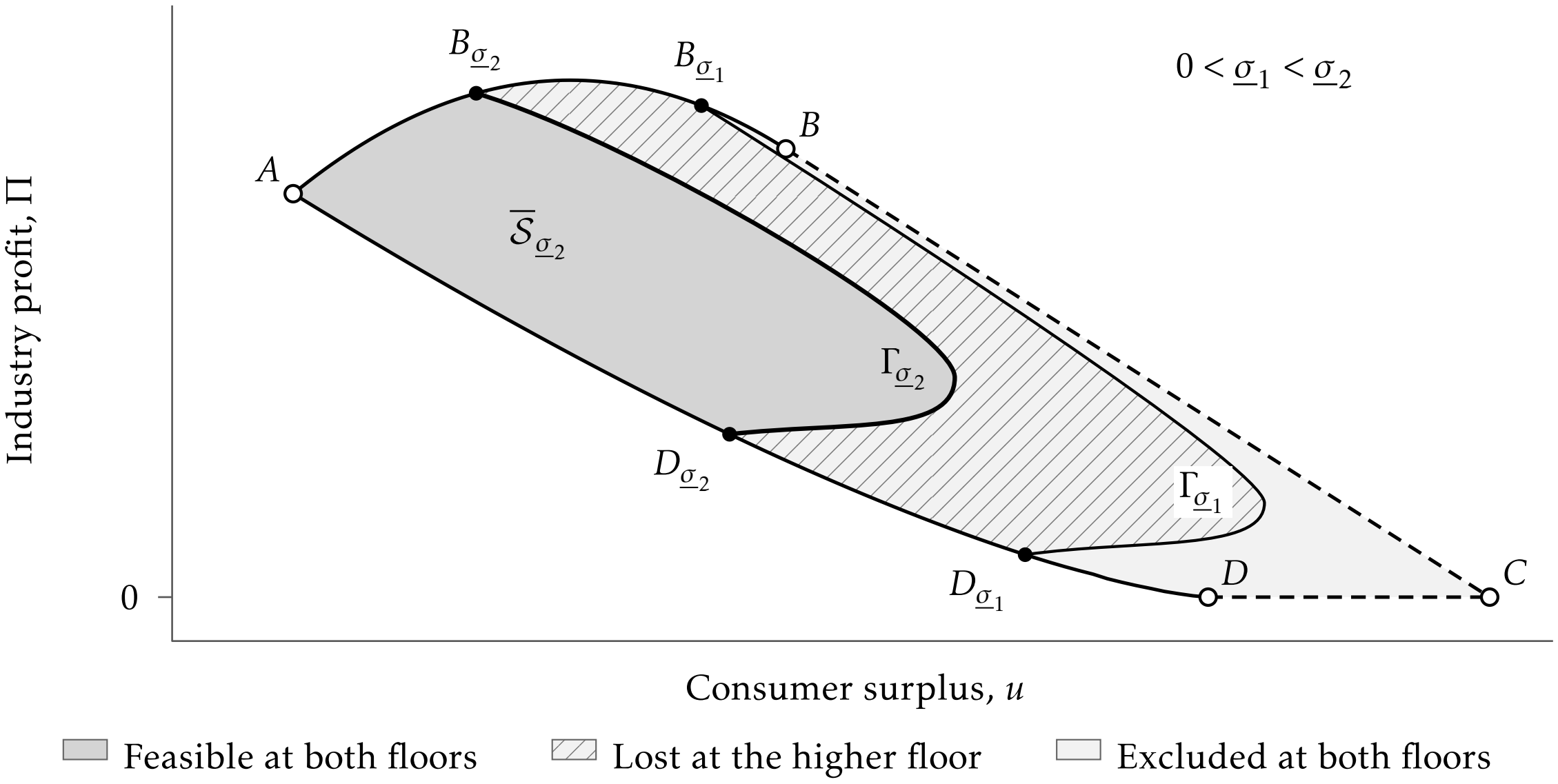

Figure~\ref{fig:sigma-floor-regions} illustrates the nesting for two floors $0<\underline{\sigma}_1<\underline{\sigma}_2$, using the unrestricted region in Figure~\ref{fig:full-payoff-set} as a reference.

\subsection{How the Upper and Lower Payoff Bounds Change}

Let $u^*(\underline{\sigma})$ be the largest consumer-surplus coordinate in $\overline{\mathcal S}_{\underline{\sigma}}$. For each $u\in[u_A,u^*(\underline{\sigma})]$, define
\begin{equation}
\begin{aligned}
\overline \Pi_{\underline{\sigma}}(u)&=\max\{\Pi:(u,\Pi)\in\overline{\mathcal S}_{\underline{\sigma}}\},\\
\underline \Pi_{\underline{\sigma}}(u)&=\min\{\Pi:(u,\Pi)\in\overline{\mathcal S}_{\underline{\sigma}}\}.
\end{aligned}
\label{eq:constrained-profit-envelopes}
\end{equation}
These envelopes describe the best and worst industry payoffs compatible with a given consumer surplus. 

\begin{corollary}[Contraction of the upper and lower payoff bounds]\label{cor:floor-profit-envelopes}
If $\underline{\sigma}_2>\underline{\sigma}_1>0$, then for every $u\in[u_A,u^*(\underline{\sigma}_2)]$,
\begin{equation}
\overline \Pi_{\underline{\sigma}_2}(u)\leq\overline \Pi_{\underline{\sigma}_1}(u),
\qquad
\underline \Pi_{\underline{\sigma}_2}(u)\geq\underline \Pi_{\underline{\sigma}_1}(u).
\label{eq:profit-envelope-nesting}
\end{equation}
The upper envelope follows the unchanged pure-quality boundary from $A$ through $B_{\underline{\sigma}}$, and the lower envelope follows the unchanged pure-price boundary from $A$ through $D_{\underline{\sigma}}$. Their remaining portions are generated on $\Gamma_{\underline{\sigma}}$.
\end{corollary}
\begin{proof}
See Appendix~\ref{app:proof-floor-profit-envelopes}.
\end{proof}

Raising the floor removes systems from the feasible set; the payoffs of systems that remain feasible do not change.
At each consumer-surplus level $u$ that remains feasible, the maximum industry profit weakly decreases and the minimum weakly increases.
The retained pure-quality arc preserves the unrestricted upper profit bound, while the retained pure-price arc preserves the unrestricted lower profit bound.
For feasible $u>u(1/\underline{\sigma},0)$, the upper profit bound is attained on $\Gamma_{\underline{\sigma}}$; for feasible $u>u(0,1/\underline{\sigma})$, the lower profit bound is attained on $\Gamma_{\underline{\sigma}}$.
The nonendpoints of $\Gamma_{\underline{\sigma}}$ are generated by mixed systems operating at $\sigma=\underline{\sigma}$.

\subsection{Consumer-Optimal Payoffs}

Since consumer surplus strictly increases with either $\theta_q$ or $\theta_p$, every consumer-optimal system has $\sigma=\underline{\sigma}$.
Let $u^*(\underline{\sigma})$ denote the highest attainable consumer surplus under the floor, and let $\mathcal P^*(\underline{\sigma})$ denote the set of consumer-surplus and industry-profit pairs $(u,\Pi)$ generated by consumer-optimal systems. Then
\begin{align}
u^*(\underline{\sigma})&=\max_{\alpha\in[0,1]}u_{\underline{\sigma}}(\alpha),\label{eq:floor-consumer-value}\\
\mathcal P^*(\underline{\sigma})&=\bigl\{(u^*(\underline{\sigma}),\Pi_{\underline{\sigma}}(\alpha)):
\alpha\in[0,1],\ u_{\underline{\sigma}}(\alpha)=u^*(\underline{\sigma})\bigr\}.
\label{eq:floor-consumer-payoffs}
\end{align}
The set notation allows different consumer-optimal systems to deliver the same maximal consumer surplus with different industry profits.

\begin{proposition}[Movement of consumer-optimal payoffs]\label{prop:floor-consumer-motion}
For every $\underline{\sigma}>0$, a consumer optimum exists, and every maximizing active rule has $\sigma=\underline{\sigma}$. The value $u^*(\underline{\sigma})$ is continuous and strictly decreasing in $\underline{\sigma}$. Every selection of payoffs from $\mathcal P^*(\underline{\sigma})$ converges to $C=(U,0)$ as $\underline{\sigma}\downarrow0$ and to $A$ as $\underline{\sigma}\to\infty$.

For all sufficiently small positive $\underline{\sigma}$, the optimum is unique.
\end{proposition}
\begin{proof}
See Appendix~\ref{app:proof-floor-consumer-motion}.
\end{proof}

Continuity of consumer surplus on the compact triangle $T_{\underline{\sigma}}$ ensures that a maximizing parameter pair exists.
Since increasing either $\theta_q$ or $\theta_p$ strictly raises consumer surplus, the maximizing pair must satisfy $\theta_q+\theta_p=1/\underline{\sigma}$ and therefore corresponds to a finite system with $\sigma=\underline{\sigma}$.
Maximal consumer surplus $u^*(\underline{\sigma})$ decreases strictly with the floor because relaxing the constraint allows a further increase in $\theta_q$ from the consumer optimum under the higher floor.
Consumer-optimal payoffs converge to $C=(U,0)$ as $\underline{\sigma}\downarrow0$ and to the passive benchmark $A$ as $\underline{\sigma}\to\infty$.

Although maximal consumer surplus $u^*(\underline{\sigma})$ varies continuously with the floor, the maximizing quality weight can change discontinuously.
At some floors, different quality weights attain the same maximal consumer surplus but generate different industry profits.
At sufficiently high floors, pure price or pure quality can be uniquely optimal, depending on the market primitives.
\footnote{Appendix~\ref{app:buyer} derives the low-temperature expansions, gives conditions for pure price or pure quality to be optimal at high temperatures, and proves coexistence of distinct consumer-optimal weights.}

\subsection{Industry-Optimal Payoffs}

The industry chooses the highest profit coordinate of the constrained welfare set. Unlike the consumer objective, this choice need not exhaust the response cap. Define
\begin{equation}
\begin{aligned}
\Pi^*(\underline{\sigma})
&=\max_{(\theta_q,\theta_p)\in T_{\underline{\sigma}}}\Pi(\theta_q,\theta_p)\\
&=\max\left\{
\max_{0\leq\theta_q\leq1/\underline{\sigma}}\Pi(\theta_q,0),\quad
\max_{0\leq\alpha\leq1}\Pi_{\underline{\sigma}}(\alpha)
\right\}.
\end{aligned}
\label{eq:floor-industry-value}
\end{equation}
Thus only the retained pure-quality arc and the binding curve need to be compared. 
At every point strictly between $A$ and $D_{\underline{\sigma}}$ on the pure-price arc, the implementing parameters satisfy $\theta_q+\theta_p<1/\underline{\sigma}$.
A small decrease in $\theta_p$, with $\theta_q$ increased to keep $u$ fixed, therefore remains feasible and strictly raises profit by Lemma~\ref{lem:fixed-c-profit}, so no such point can maximize industry profit.
The endpoint $D_{\underline{\sigma}}$ remains included in the binding curve.

\begin{proposition}[Movement of industry-optimal payoffs]
\label{prop:floor-industry-motion}
For every $\underline{\sigma}>0$, maximal industry profit $\Pi^*(\underline{\sigma})$ is attained in $\overline{\mathcal S}_{\underline{\sigma}}$ and is given by \eqref{eq:floor-industry-value}. 
Every maximizing payoff lies on $AB_{\underline{\sigma}}\cup\Gamma_{\underline{\sigma}}$. 
Any finite industry-optimal system with $\sigma> \underline{\sigma}$ is pure quality, with $\alpha=1$.

Maximal industry profit $\Pi^*(\underline{\sigma})$ is continuous and weakly decreasing in the floor. If a finite $\theta_q>0$ maximizes profit on the completed pure-quality path $AB$, the system $(\alpha,\sigma)=(1,1/\theta_q)$ remains optimal whenever $\underline{\sigma}\leq1/\theta_q$.

The limits of maximal industry profit are
\[
\begin{aligned}
\lim_{\underline{\sigma}\downarrow0}\Pi^*(\underline{\sigma})
&=\max_{\theta_q\in[0,\infty]}\Pi(\theta_q,0),\\
\lim_{\underline{\sigma}\to\infty}\Pi^*(\underline{\sigma})&=\Pi_A.
\end{aligned}
\]
As $\underline{\sigma}\downarrow0$, any limit of a convergent sequence of industry-optimal payoff pairs belongs to the unrestricted industry-optimal set in \eqref{eq:general-industry-optimum}. As $\underline{\sigma}\to\infty$, industry-optimal payoff pairs converge to $A$.
\end{proposition}
\begin{proof}
See Appendix~\ref{app:proof-floor-industry-motion}.
\end{proof}

At a given temperature floor, the industry can earn its unrestricted maximum profit if at least one unrestricted optimum remains feasible. 
Otherwise, compare the highest profit on the retained pure-quality arc $AB_{\underline{\sigma}}$ with the highest profit on $\Gamma_{\underline{\sigma}}$, the curve generated by rules operating at the floor. 
The larger value is the constrained maximum.

Now consider an increase in the floor. 
The feasible set shrinks, but each rule that remains feasible yields the same profit as before. 
Maximal profit therefore stays the same if at least one previous maximizer remains feasible and falls strictly if all are excluded. 
In particular, if all maximizing payoffs lie on $\Gamma_{\underline{\sigma}}$, each requires a rule with $\sigma=\underline{\sigma}$. 
Any increase in the floor then lowers maximal profit. In all cases, maximal profit varies continuously with the floor.

\subsection{Socially Optimal Payoffs}

The social objective is to maximize welfare $W=u+\Pi$ subject to the temperature floor. 
Socially optimal payoffs lie on the line with the highest vertical intercept that intersects $\overline{\mathcal S}_{\underline{\sigma}}$.

To locate these optima, first consider increasing $\theta_q$ while holding $\theta_p$ fixed. 
The profit identity \eqref{eq:revenue} and the threshold identity $v_j+x_j=u+p_j$ from \eqref{eq:threshold} give
$$
W=\eta(v_H+x_H)+(1-\eta)(v_L+x_L).
$$
Proposition~\ref{prop:quality-guidance} shows that increasing $\theta_q$ at fixed $\theta_p$ strictly raises both acceptance thresholds $x_H$ and $x_L$. 
Appendix~\ref{app:proof-floor-social-motion} also shows that the high-quality purchase share $\eta$ strictly increases. 
Differentiating welfare and using $(v_H+x_H)-(v_L+x_L)=p_H-p_L$ therefore yields
\begin{equation}
W_{\theta_q}
=\eta x_{H,\theta_q}+(1-\eta)x_{L,\theta_q}
+(p_H-p_L)\eta_{\theta_q}>0.
\label{eq:quality-total-welfare}
\end{equation}
The first two terms are strictly positive, and the last is nonnegative because $p_H\geq p_L$ by Proposition~\ref{prop:ordering}.

If a feasible parameter pair satisfies $\theta_q+\theta_p<1/\underline{\sigma}$, a sufficiently small increase in $\theta_q$, holding $\theta_p$ fixed, remains feasible and strictly raises welfare. 
Every socially optimal system must therefore satisfy $\theta_q+\theta_p=1/\underline{\sigma}$, or equivalently $\sigma=\underline{\sigma}$. 
The highest attainable welfare, denoted $W^*(\underline{\sigma})$, can thus be found by choosing the quality weight $\alpha$ at this temperature:
\begin{equation}
W^*(\underline{\sigma})=\max_{\alpha\in[0,1]}
\{u_{\underline{\sigma}}(\alpha)+\Pi_{\underline{\sigma}}(\alpha)\}.
\label{eq:floor-social-value}
\end{equation}

\begin{proposition}[Movement of socially optimal payoffs]
\label{prop:floor-social-motion}
For every $\underline{\sigma}>0$, a social optimum exists, and every maximizing rule has $\sigma=\underline{\sigma}$. Its payoff lies on the Pareto-efficient part of $\Gamma_{\underline{\sigma}}$. The value $W^*(\underline{\sigma})$ is continuous and strictly decreasing in $\underline{\sigma}$, with
\[
\lim_{\underline{\sigma}\downarrow0}W^*(\underline{\sigma})=U,
\qquad
\lim_{\underline{\sigma}\to\infty}W^*(\underline{\sigma})=u_A+\Pi_A.
\]
As $\underline{\sigma}\downarrow0$, every accumulation point of socially optimal payoff pairs belongs to the efficient segment $BC$. As $\underline{\sigma}\to\infty$, every selection of socially optimal payoffs converges to $A$.
\end{proposition}
\begin{proof}
See Appendix~\ref{app:proof-floor-social-motion}.
\end{proof}

A tighter floor therefore lowers the largest attainable social welfare, as well as the largest attainable consumer surplus. 
The limiting payoff implications differ: consumer optimization selects $C$ as the floor vanishes, whereas social optimization approaches the efficient segment. 

\subsection{Comparing the Three Objectives}

The three objectives select points on the same constrained boundary according to different criteria. Table~\ref{tab:floor-objectives} summarizes their locations and value comparisons. Consumer and social objectives always use the full response budget, whereas an industry optimum can remain on a retained pure-quality arc with a slack response cap. A floor can therefore reduce both maximal consumer surplus and maximal social welfare while leaving maximal industry profit unchanged.

\begin{table}[tbp]
\centering
\caption{Optimal welfare outcomes under a temperature floor}
\label{tab:floor-objectives}
\small
\renewcommand{\arraystretch}{1.2}
\begin{tabularx}{\textwidth}{@{}lXX@{}}
\toprule
Objective & Location of optimal payoffs & Effect of a higher floor \\
\midrule
Consumer & Rightmost points on $\Gamma_{\underline{\sigma}}$; $\sigma=\underline{\sigma}$. & Maximal consumer surplus decreases continuously and strictly. \\
Industry & Profit-maximizing points on $AB_{\underline{\sigma}}\cup\Gamma_{\underline{\sigma}}$; the cap can be slack. & Maximal profit decreases continuously and weakly, with equality while an earlier optimum remains feasible. \\
Social & Points on $\Gamma_{\underline{\sigma}}$ maximizing $u+\Pi$; $\sigma=\underline{\sigma}$. & Maximal welfare decreases continuously and strictly. \\
\bottomrule
\end{tabularx}
\end{table}

If two rules operate at the same temperature floor and deliver the same consumer surplus, the rule with the larger quality weight yields higher industry profit and total welfare. Since every consumer-optimal rule operates at the floor, this comparison also applies when several rules maximize consumer surplus.

\begin{corollary}[Welfare ranking among consumer-optimal rules]
\label{cor:consumer-ties}
Fix $\underline{\sigma}>0$. If $\alpha_2>\alpha_1$ and $u_{\underline{\sigma}}(\alpha_2)=u_{\underline{\sigma}}(\alpha_1)$, then $\Pi_{\underline{\sigma}}(\alpha_2)>\Pi_{\underline{\sigma}}(\alpha_1)$, and the rule with the larger quality weight also yields strictly higher welfare. Among all consumer-optimal rules under the floor, the one with the largest quality weight uniquely maximizes industry profit and welfare.
\end{corollary}
\begin{proof}
See Appendix~\ref{app:proof-consumer-ties}.
\end{proof}

At a fixed temperature, putting more weight on quality reduces the exposure a seller gains from a price cut. 
When two rules give buyers the same surplus, both seller types charge more under the rule with the larger quality weight, and a larger share of purchases goes to high-quality sellers. 
Industry profit therefore rises (Lemma~\ref{lem:fixed-c-profit}, Appendix~\ref{app:proof-fixed-c-profit}). 
Since consumer surplus is the same, total welfare rises by the same amount.
\footnote{Appendix~\ref{app:proof-rare-quality-discontinuity} shows that when high-quality sellers are sufficiently rare, a price-only rule and a rule with a positive quality weight can both maximize consumer surplus at the same floor. }

\section{Conclusion}\label{sec:conclusion}

Quality and price responsiveness jointly determine discovery, pricing, and the division of surplus. Under increasing hazard rates and a concave inverse hazard, the quality--price softmax family generates an exactly characterized welfare region. Pure quality and pure price generate its finite boundary arcs. Efficient high-quality search and zero-price search generate its two limiting segments. Every payoff attained by a finite rule uniquely identifies that rule.

The three welfare objectives select points from this set according to different criteria. 
Consumers prefer the efficient zero-profit endpoint, while social welfare is maximized along the entire efficient segment. 
Industry profit is maximized on the pure-quality upper boundary, whose shape depends on the match distribution. 
A positive temperature floor bounds total responsiveness and replaces the two limiting segments with a curve of finite rules. 
Raising the floor contracts the welfare set.
The restriction can reduce the best consumer and social outcomes while preserving the industry's preferred payoff. 
When consumers are indifferent at a given floor, the largest optimal quality weight yields strictly higher profit and welfare than the other consumer-optimal rules.

The model can be extended in four directions.
First, products could have more than two quality levels.
Second, the platform's need to learn about demand could generate positive exploration without an exogenous temperature floor.
Third, the analysis could allow for more general recommendation rules beyond the quality--price softmax family.
Finally, sellers could choose product quality as well as price. More generally, sellers could design products along several dimensions, represented by a product embedding. Demand would depend on how well these attributes fit buyers' tastes, with buyers learning that fit through costly sequential search.

\bibliographystyle{chicagoa}
\bibliography{ref}
\clearpage
\appendix

\setcounter{equation}{0}
\setcounter{figure}{0}
\setcounter{table}{0}
\setcounter{theorem}{0}
\setcounter{proposition}{0}
\setcounter{lemma}{0}
\setcounter{corollary}{0}
\setcounter{assumption}{0}
\setcounter{definition}{0}
\setcounter{remark}{0}
\renewcommand{\theequation}{A.\arabic{equation}}
\renewcommand{\thefigure}{A.\arabic{figure}}
\renewcommand{\thetable}{A.\arabic{table}}
\renewcommand{\thetheorem}{A.\arabic{theorem}}
\renewcommand{\theproposition}{A.\arabic{proposition}}
\renewcommand{\thelemma}{A.\arabic{lemma}}
\renewcommand{\thecorollary}{A.\arabic{corollary}}
\renewcommand{\theassumption}{A.\arabic{assumption}}
\renewcommand{\thedefinition}{A.\arabic{definition}}
\renewcommand{\theremark}{A.\arabic{remark}}
\def\theHequation{appendix.\arabic{equation}}
\def\theHfigure{appendix.\arabic{figure}}
\def\theHtable{appendix.\arabic{table}}
\def\theHtheorem{appendix.\arabic{theorem}}
\def\theHproposition{appendix.\arabic{proposition}}
\def\theHlemma{appendix.\arabic{lemma}}
\def\theHcorollary{appendix.\arabic{corollary}}
\def\theHassumption{appendix.\arabic{assumption}}
\def\theHdefinition{appendix.\arabic{definition}}
\def\theHremark{appendix.\arabic{remark}}

\section{Equilibrium Foundations}
\label{app:equilibrium}

\subsection{Auxiliary Distribution Identities}
\label{app:distribution-identities}

For the nonnegative random variable $Y=(\varepsilon-x)_+$, Tonelli's theorem
implies
\[
\begin{aligned}
  \E[Y]
  &=\E\left[\int_0^\infty \one\{Y>z\}\dif z\right] \\
  &=\int_0^\infty \E[\one\{Y>z\}]\dif z \\
  &=\int_0^\infty \Pr(Y>z)\dif z \\
  &=\int_0^\infty \Pr(\varepsilon>x+z)\dif z \\
  &=\int_0^\infty \barF(x+z)\dif z
   =\int_x^\infty \barF(t)\dif t.
\end{aligned}
\]
Because $\barF(t)=1$ for $t\le0$ and $\barF(t)=0$ for $t\ge1$, this identity
becomes
\[
  M(x)=
  \begin{cases}
    \E[\varepsilon]-x, & x\le0,\\[0.3em]
    \displaystyle\int_x^1\barF(t)\dif t, & 0<x<1,\\[0.8em]
    0, & x\ge1.
  \end{cases}
\]
Thus $M$ is finite for every $x\in\mathbb R$. Differentiating with respect to
the cutoff gives \eqref{eq:M-derivative}, with a strict negative derivative
for every $x<1$.

Bounded support and the increasing-hazard restriction also imply
\eqref{eq:hazard-upper-boundary}. Indeed, if the increasing hazard rate had a
finite upper bound, then
\[
  \barF(x)
  =\barF(0)\exp\left\{-\int_0^x\lambda(t)\dif t\right\}
\]
would remain bounded away from zero as $x\uparrow1$, contradicting
$\barF(1)=0$.

\subsection{Proof of Lemma~\ref{lem:pricing}}
\label{app:proof-pricing}

\begin{proof}
Because $\lambda$ is nonnegative, finite, and weakly increasing on $(0,1)$,
\[
  0\le \inf_{x\in(0,1)}\lambda(x)
  \le \lambda(1/2)<\infty.
\]
Monotonicity therefore implies that the finite right limit exists and satisfies
\[
  \lambda(0+)
  \equiv\lim_{x\downarrow0}\lambda(x)
  =\inf_{x\in(0,1)}\lambda(x)<\infty.
\]
Since all omitted factors are positive and independent of the deviating price,
the seller solves
\[
  \max_{p\in\mathbb R}\quad
  p\exp\{-\theta_p p\}\barF(u+p-v_j).
\]
The factor $\exp\{\theta_qv_j\}$ is also positive and independent of $p$.
Bounded support divides the price space into four regions:
{\small
\[
\begin{array}{ccl}
  p\le0
  &\Longrightarrow&
  \pi(p;v_j)\le0,\\[0.4em]
  p\ge1+v_j-u
  &\Longrightarrow&
  \pi(p;v_j)=0,\\[0.4em]
  0<p\le v_j-u
  &\Longrightarrow&
  u+p-v_j\le0,\\[-0.2em]
  &&\displaystyle
  \pi(p;v_j)\ \text{is proportional to }p\exp\{-\theta_p p\},\\[0.4em]
  \max\{0,v_j-u\}<p<1+v_j-u
  &\Longrightarrow&
  0<u+p-v_j<1,\\[-0.2em]
  &&\displaystyle
  \pi(p;v_j)\ \text{is proportional to }
  p\exp\{-\theta_p p\}\barF(u+p-v_j).
\end{array}
\]
}
The third region is nonempty only when $v_j-u>0$.

\textbf{Case 1.}
Suppose $1+v_j-u\le0$. Every price below $1+v_j-u$ is negative and yields
negative profit, whereas every price at or above this cutoff yields zero
demand and zero profit. This proves part~(i).

\textbf{Case 2.}
Suppose $v_j-u\le0<1+v_j-u$. The all-acceptance region is empty, so every
positive-profit price lies in $0<p<1+v_j-u$. On this interval,
\[
  \log\pi(p;v_j)
  =\text{constant}+\log p-\theta_p p+\log\barF(u+p-v_j),
\]
and hence
\[
\begin{aligned}
  \frac{\dif}{\dif p}\log\pi(p;v_j)
  &=\frac1p-\theta_p-\lambda(u+p-v_j),\\
  \frac{\dif^2}{\dif p^2}\log\pi(p;v_j)
  &=-\frac1{p^2}-\lambda'(u+p-v_j)<0.
\end{aligned}
\]
Moreover, the first derivative converges to $+\infty$ as $p\downarrow0$ and,
by \eqref{eq:hazard-upper-boundary}, to $-\infty$ as
$p\uparrow1+v_j-u$. Thus there is a unique maximizer in this interval, and it
satisfies \eqref{eq:pricing}. This proves part~(ii).

\textbf{Case 3.}
Suppose $v_j-u>0$. First consider the all-acceptance region
$0<p<v_j-u$. The price-dependent part of profit is
$p\exp\{-\theta_p p\}$, so
\[
\begin{aligned}
  \frac{\dif}{\dif p}\log\left(p\exp\{-\theta_p p\}\right)
  &=\frac1p-\theta_p,\\
  \frac{\dif^2}{\dif p^2}\log\left(p\exp\{-\theta_p p\}\right)
  &=-\frac1{p^2}<0.
\end{aligned}
\]
If $\theta_p>0$ and $\theta_p(v_j-u)\le1$, profit is strictly increasing in
this region, and its supremum is approached as $p\uparrow v_j-u$. If
$\theta_p(v_j-u)>1$, the unique maximizer within this region is
$p=1/\theta_p$. If $\theta_p=0$, profit is proportional to $p$ and again
approaches its supremum as $p\uparrow v_j-u$.

Next consider the interior-demand region
$v_j-u\le p<1+v_j-u$. For $p>v_j-u$, the log-profit derivatives are
\[
\begin{aligned}
  \frac{\dif}{\dif p}\log\pi(p;v_j)
  &=\frac1p-\theta_p-\lambda(u+p-v_j),\\
  \frac{\dif^2}{\dif p^2}\log\pi(p;v_j)
  &=-\frac1{p^2}-\lambda'(u+p-v_j)<0.
\end{aligned}
\]
At the boundary price, the right-hand derivative is
\[
  \frac1{v_j-u}-\theta_p-\lambda(0+).
\]
It is positive exactly when
$[\theta_p+\lambda(0+)](v_j-u)<1$. In that case, strict log concavity and the
upper-boundary limit imply a unique maximizer with an interior acceptance
threshold, satisfying \eqref{eq:pricing}. If instead
$[\theta_p+\lambda(0+)](v_j-u)\ge1$, profit is maximized within this region at
$p=v_j-u$.

It remains to compare the two regions. For $\theta_p>0$, there are three
possibilities:
\begin{enumerate}[label=(\arabic*),leftmargin=2em,itemsep=0.25em]
  \item If $[\theta_p+\lambda(0+)](v_j-u)<1$, then necessarily
  $\theta_p(v_j-u)<1$. The all-acceptance profit approaches its supremum at
  $p=v_j-u$, while profit initially rises to the right of this boundary.
  Hence the global maximizer is the interior solution to
  \eqref{eq:pricing}.
  \item If
  \[
    \theta_p(v_j-u)\le1
    \le[\theta_p+\lambda(0+)](v_j-u),
  \]
  the all-acceptance profit rises up to the boundary, while profit weakly falls
  upon entering the interior-demand region. Hence the global maximizer is
  $p=v_j-u$.
  \item If $\theta_p(v_j-u)>1$, the all-acceptance profit is uniquely
  maximized at $p=1/\theta_p<v_j-u$. Its value is strictly greater than the
  boundary profit, while the interior-demand region is maximized at the
  boundary. Hence the global maximizer is $p=1/\theta_p$.
\end{enumerate}
When $\theta_p=0$, the third possibility cannot occur. If
$\lambda(0+)(v_j-u)<1$, the global maximizer is the interior solution to
\eqref{eq:pricing}; if $\lambda(0+)(v_j-u)\ge1$, it is the boundary price
$p=v_j-u$. These comparisons establish part~(iii).
\end{proof}

\subsection{Proof of Proposition~\ref{prop:ordering}}
\label{app:proof-ordering}

\begin{proof}
\emph{Step 1: Positive-demand best responses.}
We first show that $u-v_L<1$. Suppose instead that $u-v_L\ge1$.
Lemma~\ref{lem:pricing} then gives $x_L\ge1>x^s$. Moreover,
\[
  u-v_H=u-v_L-\Delta v
  \ge1-\Delta v>x^s.
\]
According to Lemma~\ref{lem:pricing}, if $u-v_H\ge1$, then
$x_H\ge1>x^s$; if $u-v_H<1$, its unique best response is positive and
therefore $x_H>u-v_H>x^s$. Thus $x_j>x^s$ for both types. Since $x^s<1$, it
follows that $M(x_j)<M(x^s)$ for each $j\in\{H,L\}$. The reservation equation
would therefore give
\[
  \rho M(x_H)+(1-\rho)M(x_L)<M(x^s)=s,
\]
a contradiction. Hence $u-v_L<1$, which also implies $u-v_H<1$.
Lemma~\ref{lem:pricing} therefore gives a unique positive best response for
each type, and the associated thresholds satisfy $x_j<1$.

\emph{Step 2: Weak price ordering.}
To prove $p_H\ge p_L$, define
\[
  w_j\equiv u-v_j,\qquad j\in\{H,L\}.
\]
Because $v_H>v_L$, one has $w_H<w_L<1$. After removing the positive factors
that are independent of the deviating price, consider first the price
representation of the two reduced-profit objectives. On their common
positive-demand interval $0<p<1-w_L$, their ratio is
\[
  \frac{
    p\exp\{-\theta_p p\}\barF(w_L+p)
  }{
    p\exp\{-\theta_p p\}\barF(w_H+p)
  }
  =
  \frac{\barF(w_L+p)}{\barF(w_H+p)}.
\]
The ratio is weakly decreasing in $p$. To see this, consider the three possible
threshold regions. If $w_L+p\le0$, then both survival probabilities equal one,
so the ratio is constant at one. If
$w_H+p\le0<w_L+p<1$, the denominator equals one and
\[
  \frac{\dif}{\dif p}\barF(w_L+p)=-f(w_L+p)<0.
\]
Finally, if $0<w_H+p<w_L+p<1$, the log derivative of the ratio is
\[
  \frac{\dif}{\dif p}
  \log\frac{\barF(w_L+p)}{\barF(w_H+p)}
  =-\lambda(w_L+p)+\lambda(w_H+p)\le0,
\]
where the inequality follows from the increasing hazard rate. Continuity at
the boundaries between these regions establishes weak monotonicity over the
entire common interval.

We now apply this monotone-ratio property to the two optimal prices. Because
$p_L+w_L=x_L<1$, we have $p_L<1-w_L$. If $p_H\ge1-w_L$, then
$p_H>p_L$ immediately. It remains to consider $p_H<1-w_L$, where
$p_H+w_H<p_H+w_L<1$ and $p_L+w_H<p_L+w_L<1$. Suppose, to the contrary, that
$p_L>p_H$. Uniqueness of the two best responses gives the strict
revealed-preference inequalities
\[
\begin{aligned}
  p_L\exp\{-\theta_p p_L\}\barF(w_L+p_L)
  &>
  p_H\exp\{-\theta_p p_H\}\barF(w_L+p_H),\\
  p_H\exp\{-\theta_p p_H\}\barF(w_H+p_H)
  &>
  p_L\exp\{-\theta_p p_L\}\barF(w_H+p_L).
\end{aligned}
\]
Multiplying these inequalities and canceling the common positive terms yields
\[
  \frac{\barF(w_L+p_L)}{\barF(w_H+p_L)}
  >
  \frac{\barF(w_L+p_H)}{\barF(w_H+p_H)}.
\]
This contradicts the weak decrease of the ratio because $p_L>p_H$.
Therefore, $p_H\ge p_L$.

\emph{Step 3: Strict threshold ordering and gap bounds.}
We next prove $x_H<x_L$. For each type $j$, the best-response price and its
associated threshold satisfy
\[
  x_j=w_j+p_j,\qquad p_j=x_j-w_j.
\]
More generally, the change of variables $x=w_j+p$ is one-to-one between the
positive-profit prices $0<p<1-w_j$ and the thresholds $w_j<x<1$. Expressed as
a function of a candidate threshold $x$, the type-$j$ reduced-profit objective
is
\[
  (x-w_j)\exp\{-\theta_p(x-w_j)\}\barF(x),
  \qquad w_j<x<1.
\]
On the common domain $w_L<x<1$, the corresponding objective ratio is
\[
  \frac{
    (x-w_L)\exp\{-\theta_p(x-w_L)\}\barF(x)
  }{
    (x-w_H)\exp\{-\theta_p(x-w_H)\}\barF(x)
  }
  =
  \exp\{\theta_p(w_L-w_H)\}\frac{x-w_L}{x-w_H},
\]
which is strictly increasing in $x$ because its log derivative is
\[
  \frac1{x-w_L}-\frac1{x-w_H}>0.
\]
If $x_H\le w_L$, then $x_L>w_L\ge x_H$. Otherwise, both thresholds lie in the
common domain $w_L<x<1$. Suppose, to the contrary, that $x_L<x_H$. Because the
two thresholds are distinct and feasible for both types, uniqueness of the two
best responses gives the strict revealed-preference inequalities
\[
\begin{aligned}
 &(x_L-w_L)\exp\{-\theta_p(x_L-w_L)\}\barF(x_L)\\
 &\qquad>
 (x_H-w_L)\exp\{-\theta_p(x_H-w_L)\}\barF(x_H),\\
 &(x_H-w_H)\exp\{-\theta_p(x_H-w_H)\}\barF(x_H)\\
 &\qquad>
 (x_L-w_H)\exp\{-\theta_p(x_L-w_H)\}\barF(x_L).
\end{aligned}
\]
The first inequality follows because $x_L$ is the low-quality type's unique
optimal threshold, while the second follows because $x_H$ is the high-quality
type's unique optimal threshold. Multiplying the two inequalities and
canceling the common positive survival terms gives
\[
  \exp\{\theta_p(w_L-w_H)\}\frac{x_L-w_L}{x_L-w_H}
  >
  \exp\{\theta_p(w_L-w_H)\}\frac{x_H-w_L}{x_H-w_H}.
\]
Thus the displayed objective ratio would be larger at $x_L$ than at $x_H$.
But the ratio is strictly increasing, so $x_L<x_H$ requires the opposite
inequality. This contradiction proves $x_H\le x_L$.

It remains to rule out equality. If $x_H=x_L\equiv x$, the reservation equation
gives
\[
  M(x)=s=M(x^s).
\]
Step~1 gives $x<1$, and $M$ is strictly decreasing on $(-\infty,1)$. Hence the
equality implies $x=x^s$. The common threshold is therefore interior, so the
pricing equation gives
\[
  \frac1{p_H}=\lambda(x^s)+\theta_p=\frac1{p_L},
\]
and hence $p_H=p_L$. On the other hand, the threshold identity
\[
  x_L-x_H=\Delta v-(p_H-p_L)
\]
would require $p_H-p_L=\Delta v>0$, a contradiction. Therefore $x_H<x_L$.

The threshold identity gives
\[
  x_L-x_H=\Delta v-(p_H-p_L),
\]
so the price ordering and the strict threshold ordering jointly imply
\[
  0\le p_H-p_L<\Delta v,
  \qquad
  0<x_L-x_H\le\Delta v.
\]

\emph{Step 4: Interior threshold location.}
Because $x_H<x_L$, the reservation equation, $M(x^s)=s$, and
$\rho\in(0,1)$ imply $x_H<x^s<x_L$. The threshold-gap bound gives
\[
  x_H\ge x_L-\Delta v>x^s-\Delta v>0,
\]
where the final inequality follows from \eqref{eq:xs-interiority}. Hence
$0<x_H<x^s<x_L<1$, both thresholds are interior, and the pricing equation
\eqref{eq:pricing} applies.

\emph{Step 5: Remaining equilibrium orderings.}
The strict threshold ordering is equivalent to
$v_H-p_H>v_L-p_L$. Since $\barF$ and $M$ are strictly decreasing on the
relevant region, the acceptance-probability and continuation-value orderings
follow. Finally, if $\lambda$ is strictly increasing on $[x_H,x_L]$, then
\eqref{eq:pricing} gives
\[
  \frac1{p_H}
  =\lambda(x_H)+\theta_p
  <\lambda(x_L)+\theta_p
  =\frac1{p_L},
\]
and hence $p_H>p_L$.
\end{proof}

\subsection{Proof of Corollary~\ref{cor:equilibrium-characterization}}
\label{app:proof-equilibrium-characterization}

\begin{proof}
If the tuple is an equilibrium, Proposition~\ref{prop:ordering} gives
$0<x_j<1$, Definition~\ref{def:equilibrium} supplies the recommendation rule
and reservation equation, and Lemma~\ref{lem:pricing} gives the two pricing
equations. Conversely, any solution to the system is interior because
$\lambda(x_j)$ in the pricing equations is defined only for $x_j\in(0,1)$.
Lemma~\ref{lem:pricing} then makes each price the seller's unique global best
response, while the recommendation rule and reservation equation supply the
remaining requirements in Definition~\ref{def:equilibrium}.
\end{proof}

\subsection{Proof of Lemma~\ref{lem:existence}}
\label{app:proof-existence}

\begin{proof}
\emph{Step 1: A common interior domain for $\Psi$.}
The increasing-hazard restriction gives
\[
  \frac{\partial h(x;\theta_p)}{\partial x}
  =1+\frac{\lambda'(x)}{[\lambda(x)+\theta_p]^2}>0.
\]
Thus $h(\cdot;\theta_p)$ is continuous and strictly increasing.

The threshold identity and the interior pricing equation are equivalent to
\[
  h(x_j;\theta_p)=u-v_j.
\]
Indeed, after solving this equation for $x_j$, the associated price is
\[
  p_j=\frac1{\lambda(x_j)+\theta_p}.
\]

We next identify reservation utilities for which this construction is interior
for both types. For any $0<x_1<x_2<1$, monotonicity of $\lambda$ implies
\[
\begin{aligned}
  h(x_2;\theta_p)-h(x_1;\theta_p)
  &=(x_2-x_1)
    +\frac1{\lambda(x_1)+\theta_p}
    -\frac1{\lambda(x_2)+\theta_p}\\
  &\ge x_2-x_1.
\end{aligned}
\]
Condition~\eqref{eq:xs-interiority} gives
$x^s-\Delta v>0$ and $x^s+\Delta v<1$. Applying the preceding inequality on
the two sides of $x^s$ yields
\[
  h(x^s-\Delta v;\theta_p)\le h(x^s;\theta_p)-\Delta v,
  \qquad
  h(x^s+\Delta v;\theta_p)\ge h(x^s;\theta_p)+\Delta v.
\]
Because $h(\cdot;\theta_p)$ is continuous and strictly increasing, it follows that
\[
  [h(x^s;\theta_p)-\Delta v,h(x^s;\theta_p)+\Delta v]
  \subset h((0,1);\theta_p).
\]

For the interval $\mathcal U(\theta_p)$ defined in \eqref{eq:scalar-domain},
every $u\in\mathcal U(\theta_p)$ satisfies
\[
\begin{aligned}
  u-v_H&\in[h(x^s;\theta_p)-\Delta v,h(x^s;\theta_p)],\\
  u-v_L&\in[h(x^s;\theta_p),h(x^s;\theta_p)+\Delta v].
\end{aligned}
\]
Both right-hand sides lie in $h((0,1);\theta_p)$. Hence, for every
$u\in\mathcal U(\theta_p)$ and each type, there is a unique
$x_j(u)\in(0,1)$ satisfying
\[
  h(x_j(u);\theta_p)=u-v_j.
\]
The thresholds vary continuously with $u$ because the inverse of the continuous,
strictly increasing function $h(\cdot;\theta_p)$ is continuous. Define
\[
  p_j(u;\alpha,\sigma)
  =\frac1{\lambda(x_j(u))+\theta_p}
\]
for each type. By the definition of $h(\cdot;\theta_p)$,
\[
  x_j(u)=u+p_j(u;\alpha,\sigma)-v_j,
\]
and $p_j(u;\alpha,\sigma)$ satisfies the pricing equation
\eqref{eq:pricing}. Since $x_j(u)\in(0,1)$, Lemma~\ref{lem:pricing} implies
that this price is the seller's unique global best response. Continuity of
$x_j(u)$ and $\lambda$ implies continuity of both prices; the recommendation
rule then implies continuity of $\rho(u;\mu,\alpha,\sigma)$. Consequently,
$\Psi(u;\mu,\alpha,\sigma)$ is well defined and continuous on
$\mathcal U(\theta_p)$.

\emph{Step 2: The scalar crossing.}
We first evaluate the thresholds at the lower endpoint. By the definition of
$\underline u$,
\[
\begin{aligned}
  h(x_L(\underline u);\theta_p)
  &=\underline u-v_L=h(x^s;\theta_p),\\
  h(x_H(\underline u);\theta_p)
  &=\underline u-v_H
    =h(x^s;\theta_p)-\Delta v<h(x^s;\theta_p).
\end{aligned}
\]
Because $h(\cdot;\theta_p)$ is strictly increasing,
$x_L(\underline u)=x^s$ and $x_H(\underline u)<x^s$. Since $M$ is strictly
decreasing, $M(x^s)=s$, and the recommendation weights are strictly positive,
\[
\begin{aligned}
  \Psi(\underline u;\mu,\alpha,\sigma)
  &=
  \rho(\underline u;\mu,\alpha,\sigma)M(x_H(\underline u))\\
  &\quad+[1-\rho(\underline u;\mu,\alpha,\sigma)]M(x^s)\\
  &>M(x^s)=s.
\end{aligned}
\]

At the upper endpoint,
\[
\begin{aligned}
  h(x_H(\overline u);\theta_p)
  &=\overline u-v_H=h(x^s;\theta_p),\\
  h(x_L(\overline u);\theta_p)
  &=\overline u-v_L
    =h(x^s;\theta_p)+\Delta v>h(x^s;\theta_p).
\end{aligned}
\]
Hence $x_H(\overline u)=x^s$ and $x_L(\overline u)>x^s$, which imply
\[
\begin{aligned}
  \Psi(\overline u;\mu,\alpha,\sigma)
  &=
  \rho(\overline u;\mu,\alpha,\sigma)M(x^s)\\
  &\quad+[1-\rho(\overline u;\mu,\alpha,\sigma)]M(x_L(\overline u))\\
  &<M(x^s)=s.
\end{aligned}
\]
Step~1 established that $\Psi$ is continuous on $\mathcal U(\theta_p)$.
The two endpoint inequalities and the
intermediate value theorem therefore yield some
$u^*\in(\underline u,\overline u)$ satisfying
\[
  \Psi(u^*;\mu,\alpha,\sigma)=s.
\]

\emph{Step 3: Equilibrium verification and scalar equivalence.}
At $u^*$, the prices satisfy \eqref{eq:pricing}, the recommendation
probability satisfies the recommendation rule, and the scalar equation is the
reservation equation. Corollary~\ref{cor:equilibrium-characterization}
therefore implies that the resulting tuple is a fixed-quality continuation
equilibrium. The same verification applies to any root of
\eqref{eq:scalar-equilibrium} on $\mathcal U(\theta_p)$. Conversely,
Proposition~\ref{prop:ordering} gives
$x_H<x^s<x_L$ at every equilibrium. Together with \eqref{eq:h-system} and
strict monotonicity of $h(\cdot;\theta_p)$, this implies
\[
  \underline u
  =h(x^s;\theta_p)+v_L
  <u
  <h(x^s;\theta_p)+v_H
  =\overline u.
\]
Hence every equilibrium reservation utility belongs to the interior of
$\mathcal U(\theta_p)$, so continuation equilibria are exactly the roots of
\eqref{eq:scalar-equilibrium} on that interval.
\end{proof}

\subsection{Proof of Lemma~\ref{lem:price-u}}
\label{app:proof-price-u}

\begin{proof}
Along each conditional best-response schedule $p_j(u)$ on
$\mathcal U(\theta_p)$, the interior pricing equation \eqref{eq:pricing}
holds. After moving all terms to the left, the derivative of that equation
with respect to $p_j$ is
\[
  -\frac1{p_j^2}-\lambda'(x_j)<0.
\]
The implicit function theorem therefore gives a locally continuously
differentiable best-response price as a function of $u$. Differentiating
\eqref{eq:pricing} with respect to $u$ gives
\[
  -\frac1{p_j^2}\frac{\partial p_j}{\partial u}
  =\lambda'(x_j)\left(1+\frac{\partial p_j}{\partial u}\right).
\]
Using $p_j^{-2}=[\lambda(x_j)+\theta_p]^2$ yields
\eqref{eq:price-u}. To compare types, differentiate its first right-hand side
as a function of the threshold:
\[
\frac{\dif}{\dif x}
\left\{
-\frac{\lambda'(x)}
{[\lambda(x)+\theta_p]^2+\lambda'(x)}
\right\}
=
\frac{[\lambda(x)+\theta_p]
\left\{2[\lambda'(x)]^2-\lambda''(x)[\lambda(x)+\theta_p]\right\}}
{\left\{[\lambda(x)+\theta_p]^2+\lambda'(x)\right\}^2}.
\]
Assumption~\ref{ass:mills} gives
\[
  2[\lambda'(x)]^2\le\lambda''(x)\lambda(x).
\]
Because $\lambda(x)>0$, this inequality implies $\lambda''(x)\ge0$; since
$\theta_p\ge0$, it follows that
\[
  2[\lambda'(x)]^2
  \le\lambda''(x)[\lambda(x)+\theta_p].
\]
The derivative above is therefore weakly nonpositive. Along the conditional
best-response schedules, \eqref{eq:h-system} gives
\[
  h(x_L;\theta_p)-h(x_H;\theta_p)=\Delta v>0.
\]
Strict monotonicity of $h(\cdot;\theta_p)$ then implies $x_H<x_L$, so the first
right-hand side of \eqref{eq:price-u} is weakly larger at $x_H$ than at $x_L$.
\end{proof}

\subsection{Proof of Proposition~\ref{prop:uniqueness}}
\label{app:proof-uniqueness}

\begin{proof}
Assumption~\ref{ass:mills} is equivalent to
\[
  2[\lambda'(x)]^2\le\lambda''(x)\lambda(x),
\]
which implies $\lambda''(x)\ge0$. Consequently, for every platform design,
\[
  2[\lambda'(x)]^2
  \le\lambda''(x)[\lambda(x)+\theta_p],
  \qquad x\in(0,1).
\]

Existence follows from Lemma~\ref{lem:existence}. Step~1 of its proof
constructs interior conditional prices and thresholds for every
$u\in\mathcal U(\theta_p)$. On this interval, the strict monotonicity of
$h(\cdot;\theta_p)$ gives $0<x_H<x_L<1$. Lemma~\ref{lem:price-u} gives
$\partial x_j/\partial u>0$, while Assumption~\ref{ass:mills} and the same
lemma give
\[
  \frac{\partial p_H}{\partial u}
  \ge
  \frac{\partial p_L}{\partial u}.
\]
Differentiating $\Psi$ and using \eqref{eq:logodds} therefore gives
\[
\begin{aligned}
  \frac{\partial\Psi}{\partial u}
  ={}&-\theta_p\rho(1-\rho)
  \left(\frac{\partial p_H}{\partial u}
  -\frac{\partial p_L}{\partial u}\right)
  [M(x_H)-M(x_L)]\\
  &-\rho\barF(x_H)\frac{\partial x_H}{\partial u}
  -(1-\rho)\barF(x_L)\frac{\partial x_L}{\partial u}
  <0.
\end{aligned}
\]
Thus $\Psi$ is strictly decreasing on $\mathcal U(\theta_p)$, and
$\Psi(u;\mu,\alpha,\sigma)=s$ has at most one solution there. Step~3 of the
proof of Lemma~\ref{lem:existence} shows that every equilibrium corresponds
to such a root. Hence the equilibrium established in
Lemma~\ref{lem:existence} is unique.
\end{proof}

\subsection{Proof of Lemma~\ref{lem:ift}}
\label{app:proof-ift}

\begin{proof}
With $F$ fixed, the implicit-function argument underlying
Lemma~\ref{lem:pricing} implies that the price schedules are jointly
continuously differentiable in $u$ and in each scalar parameter entering the
equilibrium system. The recommendation rule is smooth, and $M$ is
continuously differentiable by \eqref{eq:M-derivative}. Therefore, $\Psi$ is
continuously differentiable in $(u,a)$. Proposition~\ref{prop:uniqueness}
gives $\Psi_u<0$ at the equilibrium. The implicit function theorem therefore
gives a locally continuously differentiable reservation utility $u(a)$.
Differentiating the reservation equation with respect to $a$, holding $s$
fixed, yields
\[
  \Psi_u\frac{\dif u}{\dif a}+\Psi_a=0,
\]
which gives \eqref{eq:ift}. The sign result follows because $\Psi_u<0$.
\end{proof}

\section{Design Mechanisms}
\label{app:forces}

\subsection{Proof of Proposition~\ref{prop:quality-guidance}}
\label{app:proof-quality-guidance}

\begin{proof}
By the definition of $C_q$, differentiating the reservation equation with
respect to $\theta_q$ while holding $\theta_p$ fixed gives
\[
  \Psi_u\frac{\dif u}{\dif\theta_q}+C_q=0.
\]
Proposition~\ref{prop:uniqueness} gives $\Psi_u<0$, so
\[
  \frac{\dif u}{\dif\theta_q}
  =\frac{C_q}{-\Psi_u}>0.
\]
Because $\theta_q$ does not enter the pricing equation at fixed $u$,
\[
  \frac{\dif p_j}{\dif\theta_q}
  =
  \frac{\partial p_j}{\partial u}
  \frac{\dif u}{\dif\theta_q}
  =
  -\frac{\lambda'(x_j)}{A_j}
  \frac{\dif u}{\dif\theta_q}
  \le0.
\]
Under Assumption~\ref{ass:mills}, Lemma~\ref{lem:price-u} gives
$\partial p_H/\partial u\ge\partial p_L/\partial u$. Multiplying by
$\dif u/\dif\theta_q>0$ yields
\[
  \frac{\dif(p_H-p_L)}{\dif\theta_q}\ge0.
\]
Moreover,
\begin{equation}
  \frac{\dif x_j}{\dif\theta_q}
  =\left(1+\frac{\partial p_j}{\partial u}\right)
   \frac{\dif u}{\dif\theta_q}
  =\frac{[\lambda(x_j)+\theta_p]^2}{A_j}
   \frac{\dif u}{\dif\theta_q}>0.
  \label{eq:pure-quality-threshold-proof}
\end{equation}
The difference between the two threshold derivatives equals the price-gap
derivative, which proves the threshold ordering in part~(iii).

Finally, differentiate the reservation equation along the equilibrium branch:
\[
  \frac{\dif\rho}{\dif\theta_q}[M(x_H)-M(x_L)]
  -\rho\barF(x_H)\frac{\dif x_H}{\dif\theta_q}
  -(1-\rho)\barF(x_L)\frac{\dif x_L}{\dif\theta_q}
  =0.
\]
The last two terms are strictly negative and
$M(x_H)-M(x_L)>0$, so $\dif\rho/\dif\theta_q>0$. The consumer-surplus
claim follows from $\CS=u$.
\end{proof}

\subsection{Proof of Proposition~\ref{prop:price-discipline}}
\label{app:proof-price-discipline}

\begin{proof}
Fix the reservation utility and write the price determined by a threshold $x$ as
$$
  P(x)=\frac{1}{\lambda(x)+\theta_p}.
$$
The pricing equation gives $p_j=P(x_j)$. 
Moreover,
$$
  P'(x)
  =-\frac{\lambda'(x)}{[\lambda(x)+\theta_p]^2}\le0
$$
and Assumption~\ref{ass:mills} gives
$$
  P''(x)=\frac{2[\lambda'(x)]^2-\lambda''(x)[\lambda(x)+\theta_p]}{[\lambda(x)+\theta_p]^3}\le0.
$$
Hence $P$ is positive, weakly decreasing, and concave. 
Also,
$$
  A_{\theta_p}(x)
  =\frac{1-P'(x)}{P(x)^2},
  \qquad
  \frac{1}{A_{\theta_p}(x)}
  =\frac{P(x)^2}{1-P'(x)}.
$$

Using \eqref{eq:rho-price-intensity}, define the magnitude of the potentially adverse exposure response by
$$
  B_p
  =
  \left[P(x_H)-\frac{\theta_p}{A_H}\right]
  -
  \left[P(x_L)-\frac{\theta_p}{A_L}\right].
$$
Then
$$
  \left.\frac{\partial\rho}{\partial\theta_p}\right|_u
  =-\rho(1-\rho)B_p
$$
and \eqref{eq:Cp} becomes
\begin{align}
  C_p={}&-\rho(1-\rho)B_p[M(x_H)-M(x_L)]\notag\\
  &+\rho\frac{\barF(x_H)}{A_H}
  +(1-\rho)\frac{\barF(x_L)}{A_L}.
  \label{eq:Cp-Bp}
\end{align}
If $B_p\le0$, all three terms on the right-hand side are nonnegative and the last two are strictly positive, so $C_p>0$.

It remains to consider $B_p>0$. 
For either type, $P'(x_j)\le0$ and $\theta_pP(x_j)<1$ imply
$$
  P(x_j)-\frac{\theta_p}{A_j}
  =P(x_j)-\theta_p\frac{P(x_j)^2}{1-P'(x_j)}
  >0.
$$
Consequently,
\begin{equation}
  0<B_p<P(x_H)-\frac{\theta_p}{A_H}.
  \label{eq:Bp-bound}
\end{equation}

To bound $M(x_H)-M(x_L)$, let
$$
  a=P(x_H)>0,
  \qquad
  b=-P'(x_H)\ge0.
$$
Concavity gives
$$
  P(x_H+y)\le a-by,
  \qquad 0\le y\le x_L-x_H.
$$
Suppose first that $b>0$. 
Because $P$ is positive on $[x_H,x_L]$, one has $x_L-x_H<a/b$. 
Since $\barF'(x)=-f(x)$ and $\lambda(x)=f(x)/\barF(x)$,
$$
  \frac{\dif}{\dif x}\log\barF(x)
  =\frac{\barF'(x)}{\barF(x)}
  =-\lambda(x).
$$
Integrating from $x_H$ to $x_H+y$ and changing variables from $x$ to $t=x-x_H$ gives
$$
\begin{aligned}
  \log\frac{\barF(x_H+y)}{\barF(x_H)}
  &=-\int_{x_H}^{x_H+y}\lambda(x)\dif x\\
  &=-\int_0^y\lambda(x_H+t)\dif t.
\end{aligned}
$$
For every $t\in[0,y]$,
$$
  0<P(x_H+t)\le P(x_H)+P'(x_H)t=a-bt.
$$
Taking reciprocals reverses the inequality. 
Since $\lambda(x)=1/P(x)-\theta_p$,
$$
  \lambda(x_H+t)
  \ge\frac{1}{a-bt}-\theta_p.
$$
Consequently,
$$
\begin{aligned}
  -\int_0^y\lambda(x_H+t)\dif t
  &\le
  -\int_0^y\left(\frac{1}{a-bt}-\theta_p\right)\dif t\\
  &=\theta_p y+\frac{1}{b}
    \log\left(1-\frac{by}{a}\right).
\end{aligned}
$$
Because the exponential function is strictly increasing, exponentiating this inequality yields
$$
  \frac{\barF(x_H+y)}{\barF(x_H)}
  \le
  e^{\theta_p y}
  \left(1-\frac{by}{a}\right)^{1/b}.
$$

For the final inequality, let $z=by/a\in[0,1)$. 
Then $y=az/b$, and $-\log(1-z)\ge z$ implies
$$
  \theta_p y
  =\frac{\theta_pa}{b}z
  \le-\frac{\theta_pa}{b}\log(1-z).
$$
Exponentiating and substituting $z=by/a$ gives
$$
  e^{\theta_p y}
  \le
  \left(1-\frac{by}{a}\right)^{-\theta_pa/b}.
$$
Multiplying both sides by the positive term $(1-by/a)^{1/b}$ therefore gives
$$
  e^{\theta_p y}
  \left(1-\frac{by}{a}\right)^{1/b}
  \le
  \left(1-\frac{by}{a}\right)^{(1-\theta_pa)/b}.
$$
Combining the three steps, we obtain
$$
  \frac{\barF(x_H+y)}{\barF(x_H)}
  \le
  \left(1-\frac{by}{a}\right)^{(1-\theta_pa)/b}.
$$
This bound applies while $x_H+y<1$. 
Once $x_H+y\ge1$, its left-hand side is zero, so the same inequality remains valid up to $y=a/b$. 
Therefore,
\begin{equation}
\begin{aligned}
  M(x_H)-M(x_L)
  &=\int_{x_H}^{x_L}\barF(t)\dif t\\
  &\le
  \barF(x_H)\int_0^{a/b}
  \left(1-\frac{by}{a}\right)^{(1-\theta_pa)/b}\dif y\\
  &=\barF(x_H)\frac{a}{1+b-\theta_pa}.
\end{aligned}
\label{eq:M-gap-tangent}
\end{equation}
If $b=0$, then $P'(x_H)=0$. 
Because a differentiable concave function lies below its tangent at $x_H$,
$$
  P(x_H+y)
  \le P(x_H)+P'(x_H)y
  =a.
$$
It follows that
$$
  \lambda(x_H+y)
  =\frac{1}{P(x_H+y)}-\theta_p
  \ge\frac1a-\theta_p>0.
$$
Using the integrated-hazard identity derived above therefore gives
$$
  \frac{\barF(x_H+y)}{\barF(x_H)}
  \le
  \exp\left\{-\left(\frac1a-\theta_p\right)y\right\}.
$$
For $x_H+y\ge1$, the survival probability is zero, so this bound also extends to every $y\ge0$. 
Consequently,
$$
\begin{aligned}
  M(x_H)-M(x_L)
  &\le
  \barF(x_H)\int_0^\infty
  \exp\left\{-\left(\frac1a-\theta_p\right)y\right\}\dif y\\
  &=\barF(x_H)\frac{a}{1-\theta_pa},
\end{aligned}
$$
which is \eqref{eq:M-gap-tangent} evaluated at $b=0$.

At the high-quality threshold,
$$
  \frac1{A_H}=\frac{a^2}{1+b},
  \qquad
  P(x_H)-\frac{\theta_p}{A_H}
  =\frac{a(1+b-\theta_pa)}{1+b}.
$$
Combining the preceding bounds yields
$$
  B_p[M(x_H)-M(x_L)]
  <\frac{\barF(x_H)}{A_H}.
$$
Substitution into the expression for $C_p$ gives
$$
\begin{aligned}
  C_p
  &> -\rho(1-\rho)\frac{\barF(x_H)}{A_H}
  +\rho\frac{\barF(x_H)}{A_H}
  +(1-\rho)\frac{\barF(x_L)}{A_L}\\
  &=\rho^2\frac{\barF(x_H)}{A_H}
  +(1-\rho)\frac{\barF(x_L)}{A_L}
  >0.
\end{aligned}
$$
By the definition of $C_p$, differentiating the reservation equation with respect to $\theta_p$ while holding $\theta_q$ fixed gives
$$
  \Psi_u\frac{\dif u}{\dif\theta_p}+C_p=0.
$$
Proposition~\ref{prop:uniqueness} gives $\Psi_u<0$, so $\dif u/\dif\theta_p>0$. 
Equation~\eqref{eq:consumer-surplus} then gives $\dif\CS/\dif\theta_p>0$. 
Finally, \eqref{eq:pure_price_total_price}, together with $\lambda'(x_j)\ge0$, gives $\dif p_j/\dif\theta_p<0$ for both types.

To compare these total responses, recall that $P$ is decreasing and concave, so $x_H<x_L$ implies
$$
  0\le\lambda'(x_H)p_H^2\le\lambda'(x_L)p_L^2.
$$
First consider the case $p_H>p_L$.
Suppose, toward a contradiction, that $\dif(p_H-p_L)/\dif\theta_p\ge0$.
The threshold definitions then imply
$$
  \frac{\dif x_H}{\dif\theta_p}
  -\frac{\dif x_L}{\dif\theta_p}
  =\frac{\dif(p_H-p_L)}{\dif\theta_p}\ge0.
$$
Differentiating the recommendation equation while holding $\theta_q$ fixed then yields
$$
  \frac{\dif\rho}{\dif\theta_p}
  =-\rho(1-\rho)\left[
    p_H-p_L+\theta_p\frac{\dif(p_H-p_L)}{\dif\theta_p}
  \right]<0.
$$
Differentiating the reservation equation gives
$$
\begin{aligned}
  &\rho\barF(x_H)\frac{\dif x_H}{\dif\theta_p}
  +(1-\rho)\barF(x_L)\frac{\dif x_L}{\dif\theta_p}\\
  &\qquad=[M(x_H)-M(x_L)]\frac{\dif\rho}{\dif\theta_p}<0.
\end{aligned}
$$
Together with the ordering of the threshold derivatives, this implies $\dif x_L/\dif\theta_p<0$.
Direct differentiation of $p_j=1/[\lambda(x_j)+\theta_p]$ gives
$$
  \frac{\dif p_j}{\dif\theta_p}
  =-p_j^2-\lambda'(x_j)p_j^2\frac{\dif x_j}{\dif\theta_p}.
$$
Consequently,
$$
\begin{aligned}
  \frac{\dif(p_H-p_L)}{\dif\theta_p}
  ={}&-(p_H^2-p_L^2)\\
  &-\lambda'(x_H)p_H^2
  \left(\frac{\dif x_H}{\dif\theta_p}
       -\frac{\dif x_L}{\dif\theta_p}\right)\\
  &+\left[\lambda'(x_L)p_L^2-\lambda'(x_H)p_H^2\right]
     \frac{\dif x_L}{\dif\theta_p}
  <0.
\end{aligned}
$$
The first term is strictly negative and the remaining terms are nonpositive, contradicting our assumption that the price-gap derivative is nonnegative.
Thus $\dif p_H/\dif\theta_p<\dif p_L/\dif\theta_p$ whenever $p_H>p_L$.

Then consider the case $p_H=p_L$, the pricing equations imply $\lambda(x_H)=\lambda(x_L)$.
Since the hazard is continuously differentiable and weakly increasing, it is constant on $[x_H,x_L]$ and its derivative is zero at both endpoints.
Equation~\eqref{eq:pure_price_total_price} therefore gives
$$
  \frac{\dif p_H}{\dif\theta_p}
  =\frac{\dif p_L}{\dif\theta_p}=-p_H^2<0.
$$
This proves the weak ordering and its strictness condition.
\end{proof}

\section{The welfare set and optimal objectives}\label{app:set}

\subsection{Auxiliary Bounds and Limiting Payoffs}\label{app:general-welfare-accounting}

The welfare-region proof uses both regularity of finite equilibria and constructions of limiting payoffs. 
We establish uniform bounds and differentiability first, then identify when inspections concentrate on high quality and derive the limiting payoffs on $BC$ and $DC$.

\paragraph{Uniform threshold bounds.}
To take limits in the equilibrium equations, we need the acceptance probabilities and hazard terms to remain controlled as recommendation intensities vary. 
Proposition~\ref{prop:ordering} gives $x_H<x^s<x_L$ and $x_L-x_H\le \Delta v$. 
Consequently,
\begin{equation}
x^s-\Delta v<x_H<x^s<x_L<x^s+\Delta v,
\qquad 0\le p_H-p_L<\Delta v.
\label{eq:general-threshold-bounds}
\end{equation}
Assumption~\ref{ass:regularity} places the closed interval $[x^s-\Delta v,x^s+\Delta v]$ inside $(0,1)$. 
On this interval, the survival probability is bounded away from zero and the hazard and its required derivatives are bounded. 

\paragraph{Regularity at finite intensities.}
We also need the equilibrium map and its derivatives to remain well defined when one or both intensities are zero. 
This permits later comparisons to include pure-quality and pure-price systems and passive discovery.
The equilibrium and derivative arguments of Sections~\ref{sec:equilibrium}--\ref{sec:forces} also apply at $(\theta_q,\theta_p)=(0,0)$: 
the scalar search equation has a unique interior solution with $\Psi_u<0$, and the strict direct gains $C_q,C_p$ remain positive. 
Thus the payoff map is continuously differentiable at every finite nonnegative intensity pair, with $u_{\theta_q}>0$ and $u_{\theta_p}>0$.
\footnote{At $\theta_q=0$, derivatives with respect to $\theta_q$ are understood as right derivatives; the same convention applies to derivatives with respect to $\theta_p$ at $\theta_p=0$.}

\paragraph{Concentration of inspections.}
Before calculating limiting payoffs, we identify exactly when inspections concentrate on high-quality products, allowing both recommendation intensities to vary. 
The key is to bound the price penalty in the recommendation score. 
The pricing equation implies
\begin{equation}
0\le \theta_p(p_H-p_L)<1.
\label{eq:general-score-bound}
\end{equation}
Indeed $\theta_p p_H<1$ when $\theta_p>0$, while the assertion is immediate at $\theta_p=0$. 
Combining this bound with \eqref{eq:logodds} gives, for any sequence of finite nonnegative parameter pairs with $\mu$ fixed,
\begin{equation}
\rho_n\to1\quad\Longleftrightarrow\quad \theta_{q,n}\to\infty.
\label{eq:exposure-sequence}
\end{equation}
\paragraph{Efficient limiting payoffs on $BC$.}
We now construct limiting payoffs with welfare $U$, using the price intensity to determine how that welfare is divided. 
Fix a finite $\theta_p\geq0$ and let $\theta_q\to\infty$. 
Equation~\eqref{eq:exposure-sequence} gives $\rho\to1$, and the search equation then gives $x_H\to x^s$. 
By continuity of the hazard, the high-quality pricing equation implies
$$
p_H=\frac1{\lambda(x_H)+\theta_p}
\longrightarrow\frac1{\lambda(x^s)+\theta_p}>0.
$$
To obtain the industry-profit limit, we must also account for the composition of purchases. 
Since $x_H<x_L$, high-quality products are more likely to be accepted after inspection, so $\rho<\eta<1$ at every finite rule. 
Thus $\rho\to1$ implies $\eta\to1$. 
Using the profit identity \eqref{eq:revenue} and the price-gap bound in \eqref{eq:general-threshold-bounds},
$$
0\leq p_H-\Pi
=(1-\eta)(p_H-p_L)
\leq\Delta v(1-\eta)\longrightarrow0.
$$
Industry profit therefore converges to the limiting high-quality price. 
Consumer surplus follows from the threshold identity $u=v_H+x_H-p_H$. 
Since $v_H+x^s=U$, these observations give
\begin{equation}
\lim_{\theta_q\to\infty}\Pi(\theta_q,\theta_p)=\frac1{\lambda(x^s)+\theta_p},\qquad
\lim_{\theta_q\to\infty}u(\theta_q,\theta_p)=U-\frac1{\lambda(x^s)+\theta_p}.
\label{eq:general-high-quality-limit}
\end{equation}
For every fixed finite $\theta_p$, the two limiting payoffs sum to $U$, and industry profit remains strictly positive. 
To see how they generate $BC$, compare these limits across fixed values of $\theta_p$. 
At $\theta_p=0$, they give $B=(U-1/\lambda(x^s),1/\lambda(x^s))$. 
As $\theta_p$ increases, the limiting profit $1/[\lambda(x^s)+\theta_p]$ decreases continuously and strictly toward zero, while limiting consumer surplus increases by the same amount toward $U$. 
Hence every point on $BC$ with positive industry profit is approached as $\theta_q\to\infty$ for a unique fixed finite value of $\theta_p$. 
The endpoint $C=(U,0)$ is the limit of these payoff pairs as $\theta_p\to\infty$ and is therefore included in the closure.

\paragraph{Zero-profit limiting payoffs on $DC$.}
We next construct limiting payoffs with zero industry profit, allowing quality guidance to determine the remaining consumer surplus. 
The pricing equation and the uniform hazard bounds imply that, as $\theta_p\to\infty$, uniformly over $\theta_q\ge0$,
$$
p_j\to0,\qquad
\theta_p(p_H-p_L)
=\frac{\theta_p[\lambda(x_L)-\lambda(x_H)]}
{[\lambda(x_H)+\theta_p][\lambda(x_L)+\theta_p]}\to0.
$$
For fixed $\theta_q$, equation~\eqref{eq:logodds} therefore gives
$$
\lim_{\theta_p\to\infty}\rho
=\frac{\mu e^{\theta_q\Delta v}}
{\mu e^{\theta_q\Delta v}+1-\mu}.
$$
The limiting high-quality inspection share equals $\mu$ at $\theta_q=0$ and increases toward one as $\theta_q\to\infty$. 
For each fixed finite $\theta_q$, taking the limit in the reservation equation \eqref{eq:reservation} gives the following equation for limiting consumer surplus $u$:
\begin{equation}
\frac{\mu e^{\theta_q\Delta v}}{\mu e^{\theta_q\Delta v}+1-\mu}M(u-v_H)
+\frac{1-\mu}{\mu e^{\theta_q\Delta v}+1-\mu}M(u-v_L)
=s.
\label{eq:zero-price-search-general}
\end{equation}
For a fixed finite $\theta_q$, the left-hand side of \eqref{eq:zero-price-search-general} is continuous and strictly decreasing in $u$ on $[v_L+x^s,U]$. 
It exceeds $s$ at $u=v_L+x^s$ and is below $s$ at $u=U$. 
Thus the equation uniquely determines limiting consumer surplus. 
Increasing $\theta_q$ raises the high-quality inspection share and shifts weight toward $M(u-v_H)$, which is strictly larger than $M(u-v_L)$. 
At a given $u$, this raises the left-hand side of \eqref{eq:zero-price-search-general}; restoring equality therefore requires a higher $u$. 
Limiting consumer surplus consequently increases continuously and strictly with $\theta_q$.

At $\theta_q=0$, equation~\eqref{eq:zero-price-search-general} reduces to \eqref{eq:zero-price-population}, so limiting consumer surplus is $u_D$. 
As $\theta_q\to\infty$, the high-quality inspection share tends to one, and the limiting solution satisfies $M(u-v_H)=s$, giving $u=v_H+x^s=U$. 
Industry profit converges to zero for every fixed $\theta_q$, because both transaction prices vanish. 
Hence, for each $u\in[u_D,U)$, the payoff $(u,0)$ is approached by holding the corresponding $\theta_q$ fixed and letting $\theta_p\to\infty$. 
The zero-profit payoff pairs converge to $C=(U,0)$ as $\theta_q\to\infty$, completing $DC$ in the closure. 
This zero-price construction generates $DC$, while \eqref{eq:general-high-quality-limit} generates the efficient segment $BC$.

\subsection{Profit Along a Fixed Consumer-Surplus Slice}\label{app:proof-fixed-c-profit}

The following lemma compares industry profits across systems that deliver the same consumer surplus. 
It provides the ordering and derivative condition used to characterize the welfare boundary and prove unique finite implementation in Appendix~\ref{app:proof-payoff-set}.

\begin{lemma}[Profit along a fixed consumer-surplus slice]\label{lem:fixed-c-profit}
Along a feasible parameter path implementing a given $u$, with $\theta_q$ adjusting as $\theta_p$ varies,
\begin{equation}
\left.\frac{\partial \Pi}{\partial \theta_p}\right|_u<0,
\qquad u_{\theta_q}\Pi_{\theta_p}-u_{\theta_p}\Pi_{\theta_q}<0.
\label{eq:fixed-c-profit}
\end{equation}
These derivatives are strict even if $p_H=p_L$.
\end{lemma}

\begin{proof}
Fix an attainable consumer surplus $u>u_A$ and consider a feasible variation in $\theta_p$, with $\theta_q$ adjusting to keep $u$ unchanged. 
At an endpoint of the feasible parameter path, the derivative is taken from the feasible side. 
We first determine how prices and purchase shares change, then combine these responses to obtain the two inequalities.

\medskip\noindent
\textit{Step 1: Both prices and acceptance thresholds decrease at fixed consumer surplus.}
The pricing equation $1/p_j=\lambda(u+p_j-v_j)+\theta_p$ depends on $u$ and $\theta_p$, but not directly on $\theta_q$. 
Differentiating while holding $u$ fixed gives
$$
\left[p_j^{-2}+\lambda'(x_j)\right]
\left.\frac{\partial p_j}{\partial\theta_p}\right|_u=-1.
$$
Since $p_j^{-2}=[\lambda(x_j)+\theta_p]^2$ and $x_j=u+p_j-v_j$, the definition of $A_j$ in \eqref{eq:A} yields
\begin{equation}
\left.\frac{\partial x_j}{\partial \theta_p}\right|_u
=\left.\frac{\partial p_j}{\partial \theta_p}\right|_u
=-\frac1{A_j}<0,
\qquad j\in\{H,L\}.
\label{eq:fixed-c-prices}
\end{equation}
Thus both types become more likely to be accepted after inspection. 
The composition of inspections must adjust to keep consumer surplus unchanged.

\medskip\noindent
\textit{Step 2: The high-quality purchase share decreases.}
To account for the effect of purchase composition on industry profit, we determine how $\eta$ changes along the same parameter path. 
The reservation equation implies
$$
\rho=\frac{s-M(x_L)}{M(x_H)-M(x_L)},
\qquad
1-\rho=\frac{M(x_H)-s}{M(x_H)-M(x_L)}.
$$
Proposition~\ref{prop:ordering} gives $x_H<x^s<x_L$, so $M(x_H)>s>M(x_L)$ and all the numerators and denominators above are positive. 
Substituting these inspection shares into the ratio of high-quality to low-quality purchases gives
$$
\frac\eta{1-\eta}
=\frac{\rho\barF(x_H)}{(1-\rho)\barF(x_L)}
=\frac{\barF(x_H)[s-M(x_L)]}
{\barF(x_L)[M(x_H)-s]}.
$$
Substituting for $\rho$ accounts for the change in the high-quality inspection share required to keep consumer surplus $u$ fixed.
The logarithm of $\eta/(1-\eta)$ satisfies
\begin{align*}
\frac{\partial}{\partial x_H}\log\frac\eta{1-\eta}
&=\frac{\barF(x_H)}{M(x_H)-s}-\lambda(x_H),\\
\frac{\partial}{\partial x_L}\log\frac\eta{1-\eta}
&=\frac{\barF(x_L)}{s-M(x_L)}+\lambda(x_L)>0.
\end{align*}
The first derivative is also strictly positive. 
To see this, the weakly increasing hazard implies, for $0<x\leq t<1$,
$$
\barF(t)
=\barF(x)\exp\!\left(-\int_x^t\lambda(z)\dif z\right)
\leq\barF(x)e^{-\lambda(x)(t-x)}.
$$
Integrating over the remaining support gives
$$
M(x)=\int_x^1\barF(t)\dif t
\leq\barF(x)\int_x^1e^{-\lambda(x)(t-x)}\dif t
<\frac{\barF(x)}{\lambda(x)}.
$$
Since $0<M(x_H)-s<M(x_H)$, it follows that
$$
\frac{\barF(x_H)}{M(x_H)-s}
>\frac{\barF(x_H)}{M(x_H)}
>\lambda(x_H).
$$
Both partial derivatives of the logarithm of this purchase ratio are therefore positive. 
Combining this fact with the decrease in both thresholds from Step~1 gives
$$
\left.\frac{\partial\eta}{\partial\theta_p}\right|_u
=\eta(1-\eta)
\sum_{j\in\{H,L\}}
\left(\frac{\partial}{\partial x_j}\log\frac\eta{1-\eta}\right)
\left.\frac{\partial x_j}{\partial\theta_p}\right|_u
<0.
$$
Thus purchases shift toward the weakly lower-priced, low-quality type along a path that holds consumer surplus fixed.

\medskip\noindent
\textit{Step 3: Industry profit strictly decreases.}
Using $\Pi=\eta p_H+(1-\eta)p_L$, differentiation along the same path yields
$$
\begin{aligned}
\left.\frac{\partial\Pi}{\partial\theta_p}\right|_u
&=\eta\left.\frac{\partial p_H}{\partial\theta_p}\right|_u
 +(1-\eta)\left.\frac{\partial p_L}{\partial\theta_p}\right|_u
 +(p_H-p_L)\left.\frac{\partial\eta}{\partial\theta_p}\right|_u\\
&=-\frac\eta{A_H}-\frac{1-\eta}{A_L}
 +(p_H-p_L)\left.\frac{\partial\eta}{\partial\theta_p}\right|_u
<0.
\end{aligned}
$$
The first two terms are strictly negative because both prices fall. 
The composition term is nonpositive because $p_H\geq p_L$ and the high-quality purchase share falls. 
If $p_H=p_L$, the composition term vanishes, but the two price terms still make the profit response strictly negative.

\medskip\noindent
\textit{Step 4: Express the comparison using derivatives of the payoff map.}
Since $u_{\theta_q}>0$, the implicit function theorem permits $\theta_q$ to adjust locally with $\theta_p$ while holding $u$ fixed. 
Differentiating the constant-$u$ condition gives
$$
u_{\theta_q}\left.\frac{\partial\theta_q}{\partial\theta_p}\right|_u
+u_{\theta_p}=0,
\qquad
\left.\frac{\partial\theta_q}{\partial\theta_p}\right|_u
=-\frac{u_{\theta_p}}{u_{\theta_q}}.
$$
The chain rule therefore implies
$$
\left.\frac{\partial\Pi}{\partial\theta_p}\right|_u
=\Pi_{\theta_p}
 +\Pi_{\theta_q}\left.\frac{\partial\theta_q}{\partial\theta_p}\right|_u
=\Pi_{\theta_p}-\Pi_{\theta_q}\frac{u_{\theta_p}}{u_{\theta_q}}.
$$
Multiplying by $u_{\theta_q}>0$ and applying Step~3 yields
$$
u_{\theta_q}\Pi_{\theta_p}-u_{\theta_p}\Pi_{\theta_q}
=u_{\theta_q}\left.\frac{\partial\Pi}{\partial\theta_p}\right|_u<0,
$$
which is the second inequality in \eqref{eq:fixed-c-profit}.

At passive discovery, only $(0,0)$ delivers $u_A$: every nonzero nonnegative intensity pair gives strictly higher consumer surplus. 
There is therefore no feasible change in the system that keeps $u=u_A$. 
We verify the determinant inequality at $(0,0)$ by taking limits from positive intensity pairs.

For finite $\theta_q,\theta_p>0$, combining Steps~3 and~4 gives
$$
\begin{aligned}
u_{\theta_q}\Pi_{\theta_p}-u_{\theta_p}\Pi_{\theta_q}
&=u_{\theta_q}\left.\frac{\partial\Pi}{\partial\theta_p}\right|_u\\
&=-u_{\theta_q}\left(\frac{\eta}{A_H}+\frac{1-\eta}{A_L}\right)
+u_{\theta_q}(p_H-p_L)
\left.\frac{\partial\eta}{\partial\theta_p}\right|_u\\
&\leq-u_{\theta_q}\left(\frac{\eta}{A_H}+\frac{1-\eta}{A_L}\right).
\end{aligned}
$$
The inequality follows by omitting the nonpositive final term in the second line: $u_{\theta_q}>0$, $p_H-p_L\geq0$, and Step~2 gives $\left.\partial\eta/\partial\theta_p\right|_u<0$.

By Appendix~\ref{app:general-welfare-accounting}, the payoff derivatives and the equilibrium quantities $\eta,A_H,A_L$ are continuous up to $(0,0)$, where the payoff derivatives are understood as right derivatives. 
Taking $(\theta_q,\theta_p)\to(0,0)$ therefore preserves the upper bound in the last line. 
At passive discovery, $u_{\theta_q}>0$, $0<\eta<1$, and $A_H,A_L>0$, so this upper bound is still strictly negative. 
Hence the determinant inequality also holds at $(0,0)$.
\end{proof}

\subsection{Proof of Theorem~\ref{thm:payoff-set}}\label{app:proof-payoff-set}

\begin{proof}
We construct the welfare region one vertical interval at a time. 
Fixing consumer surplus $u$ means finding all profits that can be paired with that value of $u$. 
Step~1 uses Figure~\ref{fig:proof-price-intensities} to identify a horizontal interval of compatible values of $\theta_p$. 
Step~2 maps that interval into the vertical profit interval shown in Figure~\ref{fig:proof-profit-intervals}. 
Steps~3 and~4 establish that these profit intervals fill the stated region and that each payoff generated by a finite active rule has a unique implementation.

\medskip\noindent
\textit{Step 1: Determine which values of $\theta_p$ can deliver a given consumer surplus.}
Every finite active rule gives $u_A<u<U$: consumer surplus exceeds $u_A$ whenever $\theta_q>0$ or $\theta_p>0$, while positive profit and \eqref{eq:total-surplus-bound} imply $u<U$. 
Fix a target $u\in(u_A,U)$. 
We seek values of $\theta_p$ for which some finite $\theta_q\geq0$ delivers this target.

First hold $\theta_p$ fixed and vary $\theta_q$. 
Write $u_0(\theta_p)\equiv u(0,\theta_p)$ for consumer surplus under pure price. 
This is the lowest consumer surplus available at the chosen $\theta_p$, because increasing $\theta_q$ raises consumer surplus continuously and strictly. 
As $\theta_q\to\infty$, consumer surplus approaches $U-1/[\lambda(x^s)+\theta_p]$, by \eqref{eq:general-high-quality-limit}, but no finite $\theta_q$ attains that value. 
The target $u$ is therefore attainable at the chosen $\theta_p$ exactly when
\begin{equation}
u_0(\theta_p)\leq u<U-\frac1{\lambda(x^s)+\theta_p}.
\label{eq:feasible-b-condition}
\end{equation}
For each fixed $\theta_p$ satisfying \eqref{eq:feasible-b-condition}, continuity and strict monotonicity in $\theta_q$ give a unique finite $\theta_q$ delivering $u$. 
Figure~\ref{fig:proof-price-intensities} illustrates the condition for $u_B<u<u_D$: the horizontal line at $u$ must lie on or above $u_0(\theta_p)$ and strictly below $U-1/[\lambda(x^s)+\theta_p]$. 
The compatible values of $\theta_p$ form the orange interval, with a finite pure-price rule at its included endpoint and $\theta_q\to\infty$ at its excluded endpoint.

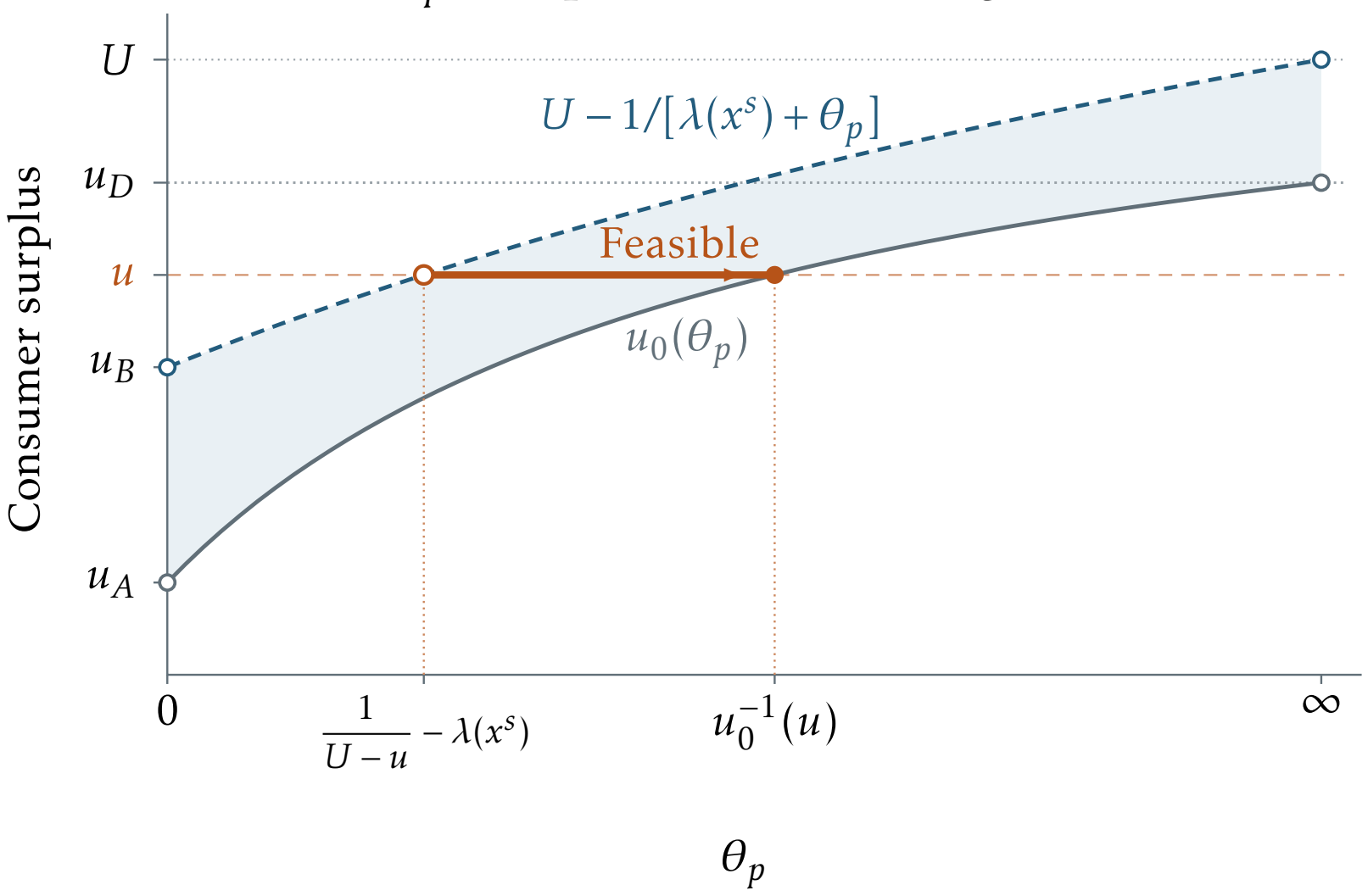
\begin{figure}[h]
\centering
\setstretch{1}
\caption{Values of $\theta_p$ compatible with a target consumer surplus}
\label{fig:proof-price-intensities}
\begin{tikzpicture}[x=9cm,y=4.8cm,font=\footnotesize,
  every node/.style={inner sep=1pt,outer sep=0pt}]
\def\rsUA{0.15}
\def\rsUD{0.80}
\def\rsTarget{0.65}
  \path[fill=rsfill]
    plot[domain=0:1,samples=65] (\x,{1-(1-\x)/(2+\x)})
    -- plot[domain=1:0,samples=65]
      (\x,{\rsUD-(\rsUD-\rsUA)*(1-\x)/(1+2*\x)}) -- cycle;
  \draw[rsguide] (0,1)--(1.02,1);
  \draw[rsguide,line width=.55pt] (0,\rsUD)--(1.02,\rsUD);
  \draw[rsorange!65,densely dashed,line width=.4pt]
    (0,\rsTarget)--(1.02,\rsTarget);
  \draw[rsupper,rslimit] plot[domain=0:1,samples=65]
    (\x,{1-(1-\x)/(2+\x)});
  \draw[rslower] plot[domain=0:1,samples=65]
    (\x,{\rsUD-(\rsUD-\rsUA)*(1-\x)/(1+2*\x)});
  \draw[rsaxis] (0,1.075)--(0,0)--(1.035,0);
  \foreach \rsY/\rsLabel in
    {\rsUA/{u_A},0.5/{u_B},\rsUD/{u_D},1/{U}}{
    \draw[rsaxis] (-.012,\rsY)--(0,\rsY);
    \node[anchor=east] at (-.022,\rsY) {$\rsLabel$};
  }
  \draw[rsaxis] (-.012,\rsTarget)--(0,\rsTarget);
  \node[anchor=east,text=rsorange] at (-.022,\rsTarget) {$u$};
  \foreach \rsX/\rsLabel in {0/{0},1/{\infty}}{
    \draw[rsaxis] (\rsX,0)--(\rsX,-.015);
    \node[anchor=north] at (\rsX,-.025) {$\rsLabel$};
  }
  \node[rotate=90,anchor=center] at (-.12,.53) {Consumer surplus};
  \node[anchor=north,align=center] at (.50,-.26)
    {$\theta_p$};
  \node[text=rsblue,anchor=center,font=\footnotesize] at (.47,.90)
    {$U-1/[\lambda(x^s)+\theta_p]$};
  \draw[draw=rsgray,fill=white,line width=.7pt] (0,\rsUA) circle[radius=1.7pt];
  \draw[draw=rsblue,fill=white,line width=.7pt] (0,.5) circle[radius=1.7pt];
  \draw[draw=rsgray,fill=white,line width=.7pt] (1,\rsUD) circle[radius=1.7pt];
  \draw[draw=rsblue,fill=white,line width=.7pt] (1,1) circle[radius=1.7pt];
    \node[text=rsgray,anchor=center] at (.45,.54) {$u_0(\theta_p)$};
    \pgfmathsetmacro{\rsLeftP}{1/(1-\rsTarget)-2}
    \pgfmathsetmacro{\rsRightP}{(\rsUD-\rsUA)/(\rsUD-\rsTarget)-1}
    \pgfmathsetmacro{\rsLeft}{\rsLeftP/(3+\rsLeftP)}
    \pgfmathsetmacro{\rsRight}{\rsRightP/(3+\rsRightP)}
    \foreach \rsX in {\rsLeft,\rsRight}{
      \draw[rsorange!70,densely dotted,line width=.45pt]
        (\rsX,0)--(\rsX,\rsTarget);
      \draw[rsaxis] (\rsX,0)--(\rsX,-.015);
    }
    \draw[rsinterval] (\rsLeft,\rsTarget)--(\rsRight,\rsTarget);
    \draw[rsarrow] ({\rsLeft+.035},\rsTarget)--({\rsRight-.025},\rsTarget);
    \draw[draw=rsorange,fill=white,line width=.8pt]
      (\rsLeft,\rsTarget) circle[radius=2pt];
    \fill[rsorange] (\rsRight,\rsTarget) circle[radius=2pt];
    \node[anchor=north,align=center,font=\scriptsize] at (\rsLeft,-.025)
      {$\dfrac{1}{U-u}-\lambda(x^s)$};
    \node[anchor=north] at (\rsRight,-.025) {$u_0^{-1}(u)$};
    \node[text=rsorange,anchor=south,font=\footnotesize]
      at ({\rsLeft+.73*(\rsRight-\rsLeft)},{\rsTarget+.02}) {Feasible};
\end{tikzpicture}
\par\smallskip
\begin{minipage}{.98\linewidth}
\footnotesize
\textit{Notes:} The solid curve approaches $u_D$. 
The filled orange endpoint is included and has $\theta_q=0$; the open orange endpoint is excluded and requires $\theta_q\to\infty$. Other open markers denote limits. 
\end{minipage}
\end{figure}

\emph{The pure-price requirement gives an upper bound on $\theta_p$.}
If $u_0(\theta_p)>u$, pure price already gives consumers more than the target, and increasing $\theta_q$ can only raise their surplus further. 
Such a value of $\theta_p$ cannot deliver $u$. 
Since $u_0(\theta_p)$ increases continuously from $u_A$ toward $u_D$, the condition $u_0(\theta_p)\leq u$ has two cases. 
If $u<u_D$, it requires
$$
\theta_p\leq u_0^{-1}(u),
$$
where $u_0^{-1}(u)$ uniquely solves $u_0(\theta_p)=u$. 
This largest compatible $\theta_p$ is included and delivers $u$ with $\theta_q=0$. 
If $u\geq u_D$, every finite $\theta_p$ satisfies $u_0(\theta_p)<u$, so there is no upper bound on $\theta_p$.

\emph{The limit as $\theta_q\to\infty$ gives a lower bound on $\theta_p$.}
The limiting consumer surplus as $\theta_q\to\infty$ must exceed $u$ for a finite $\theta_q$ to attain the target. 
Because $u<U$, the required condition is equivalent to
$$
u<U-\frac1{\lambda(x^s)+\theta_p}
\quad\Longleftrightarrow\quad
\theta_p>\frac1{U-u}-\lambda(x^s).
$$
If $u<u_B=U-1/\lambda(x^s)$, the expression on the right is negative, so $\theta_p=0$ is the included lower endpoint and a finite pure-quality rule delivers $u$. 
If $u\geq u_B$, the nonnegative value $1/(U-u)-\lambda(x^s)$ is an excluded lower endpoint. 

\emph{The compatible interval for $\theta_p$ has positive length.}
The upper and lower restrictions characterize all compatible values of $\theta_p$; their intersection is an interval. 
We now show that this interval has positive length.

If $u<u_B$, choose $\theta_p=0$. Then
$$
u_0(0)=u_A<u<u_B=U-\frac1{\lambda(x^s)}.
$$
The target is already attainable at $\theta_p=0$, and continuity preserves both strict inequalities for all sufficiently small positive $\theta_p$.

If $u\geq u_B$, choose $\theta_p=1/(U-u)-\lambda(x^s)$, so that the limiting consumer surplus as $\theta_q\to\infty$ equals $u$. 
Since increasing $\theta_q$ strictly raises consumer surplus from its pure-price value, this choice gives
$$
u_0(\theta_p)<U-\frac1{\lambda(x^s)+\theta_p}=u.
$$
For every sufficiently small positive increase in $\theta_p$, the limiting surplus $U-1/[\lambda(x^s)+\theta_p]$ rises above $u$, while continuity keeps $u_0(\theta_p)<u$. 
The target then lies in the range attainable with finite $\theta_q$.

The full compatible interval for $\theta_p$ therefore has positive length. 

\medskip\noindent
\textit{Step 2: Identify the profit bounds and whether they are attained.}
For each fixed $u\in(u_A,U)$, the upper and lower profit bounds are the supremum and infimum of $\Pi$ over finite active rules delivering $u$. A bound may be attained by a finite active rule or approached only as a limit.
Along the compatible interval, $\theta_q$ adjusts continuously to keep $u$ fixed because $u_{\theta_q}>0$. 
Lemma~\ref{lem:fixed-c-profit} implies that industry profit is continuous and strictly decreasing in $\theta_p$ along this path. 
Moving from left to right along the orange interval in Figure~\ref{fig:proof-price-intensities} therefore moves the payoff downward along the vertical orange interval in Figure~\ref{fig:proof-profit-intervals}. 
The lower endpoint of the compatible interval for $\theta_p$ determines the profit supremum, possibly as an unattained limit.
The profit infimum is attained at the upper endpoint, or approached as $\theta_p\to\infty$ when the compatible interval is unbounded.

\begin{figure}[h]
\centering
\setstretch{1}
\caption{Profit intervals at a fixed consumer surplus}
\label{fig:proof-profit-intervals}
\begin{tikzpicture}[x=9cm,y=7.2cm,font=\footnotesize,
  every node/.style={inner sep=1pt,outer sep=0pt}]
\def\rsUA{0.15}
\def\rsUD{0.80}
\def\rsTarget{0.65}
  \pgfmathsetmacro{\rsCurvature}{(1-\rsUA-.45)/pow(.5-\rsUA,2)}
  \pgfmathsetmacro{\rsTop}{1-\rsTarget-\rsCurvature*pow(max(.5-\rsTarget,0),2)}
  \pgfmathsetmacro{\rsBottom}{.45*pow(max((\rsUD-\rsTarget)/(\rsUD-\rsUA),0),1.4)}
  \path[fill=rsfill]
    plot[domain=\rsUA:.5,samples=65] (\x,{1-\x-\rsCurvature*pow(.5-\x,2)})
    -- (1,0)--(\rsUD,0)
    -- plot[domain=\rsUD:\rsUA,samples=65]
      (\x,{.45*pow(max((\rsUD-\x)/(\rsUD-\rsUA),0),1.4)}) -- cycle;
  \foreach \rsX in {.22,.33,.44,.55,.66,.77,.88,.95}{
    \pgfmathsetmacro{\rsHi}{1-\rsX-\rsCurvature*pow(max(.5-\rsX,0),2)}
    \pgfmathsetmacro{\rsLo}{.45*pow(max((\rsUD-\rsX)/(\rsUD-\rsUA),0),1.4)}
    \draw[rsblue!18,line width=.35pt] (\rsX,\rsLo)--(\rsX,\rsHi);
  }
  \draw[rsupper] plot[domain=\rsUA:.5,samples=65]
    (\x,{1-\x-\rsCurvature*pow(.5-\x,2)});
  \draw[rsupper,rslimit] (.5,.5)--(1,0);
  \draw[rslower] plot[domain=\rsUA:\rsUD,samples=65]
    (\x,{.45*pow(max((\rsUD-\x)/(\rsUD-\rsUA),0),1.4)});
  \draw[rslower,rslimit] (\rsUD,0)--(1,0);
  \draw[rsaxis] (.075,.68)--(.075,-.035)--(1.035,-.035);
  \foreach \rsY/\rsLabel in {0/{0},.45/{\Pi_A}}{
    \draw[rsaxis] (.063,\rsY)--(.075,\rsY);
    \node[anchor=east] at (.053,\rsY) {$\rsLabel$};
  }
  \foreach \rsX/\rsLabel in {\rsUA/{u_A},.5/{u_B},\rsUD/{u_D},1/{U}}{
    \draw[rsaxis] (\rsX,-.035)--(\rsX,-.046);
    \node[anchor=north] at (\rsX,-.056) {$\rsLabel$};
  }
  \draw[rsaxis] (\rsTarget,-.035)--(\rsTarget,-.046);
  \node[anchor=north,text=rsorange] at (\rsTarget,-.056) {$u$};
  \node[rotate=90,anchor=center] at (-.04,.32) {Industry profit, $\Pi$};
  \node[anchor=north] at (.55,-.145) {Consumer surplus, $u$};
  \draw[rsorange!70,densely dotted,line width=.45pt]
    (\rsTarget,-.035)--(\rsTarget,\rsBottom);
  \draw[rsinterval] (\rsTarget,\rsBottom)--(\rsTarget,\rsTop);
  \draw[rsarrow]
    ({\rsTarget+.045},{\rsBottom+.74*(\rsTop-\rsBottom)})
    -- ({\rsTarget+.045},{\rsBottom+.25*(\rsTop-\rsBottom)});
    \node[text=rsorange,anchor=west]
      at ({\rsTarget+.075},{\rsTop-.02}) {$\theta_p\uparrow$};
    \draw[draw=rsorange,fill=white,line width=.8pt]
      (\rsTarget,\rsTop) circle[radius=2pt];
    \fill[rsorange] (\rsTarget,\rsBottom) circle[radius=2pt];
    \node[text=rsgray,anchor=center] at (.38,.15) {$AD$};
    \node[text=rsgray,anchor=south] at (.90,.022) {$DC$};
  \foreach \rsX/\rsY in {\rsUA/.45,.5/.5,1/0,\rsUD/0}{
    \draw[draw=rsgray,fill=white,line width=.7pt]
      (\rsX,\rsY) circle[radius=1.8pt];
  }
  \node[anchor=south,font=\bfseries\footnotesize] at (\rsUA,.485) {A};
  \node[anchor=south west,font=\bfseries\footnotesize] at (.512,.52) {B};
  \node[anchor=south,font=\bfseries\footnotesize] at (1,.032) {C};
  \node[anchor=south,font=\bfseries\footnotesize] at (\rsUD,.032) {D};
  \node[text=rsblue,anchor=south] at (.32,.60) {$AB$};
  \node[text=rsblue,anchor=center] at (.86,.21) {$BC$};
\end{tikzpicture}
\par\smallskip
\begin{minipage}{.98\linewidth}
\footnotesize
\textit{Notes:} The filled orange endpoint is attained by a finite pure-price rule; the open orange endpoint is a limiting payoff in $\overline{\mathcal S}$. Point $A$ is passive discovery. Dashed boundaries require limits; lighter vertical lines correspond to other values of $u$. 
\end{minipage}
\end{figure}
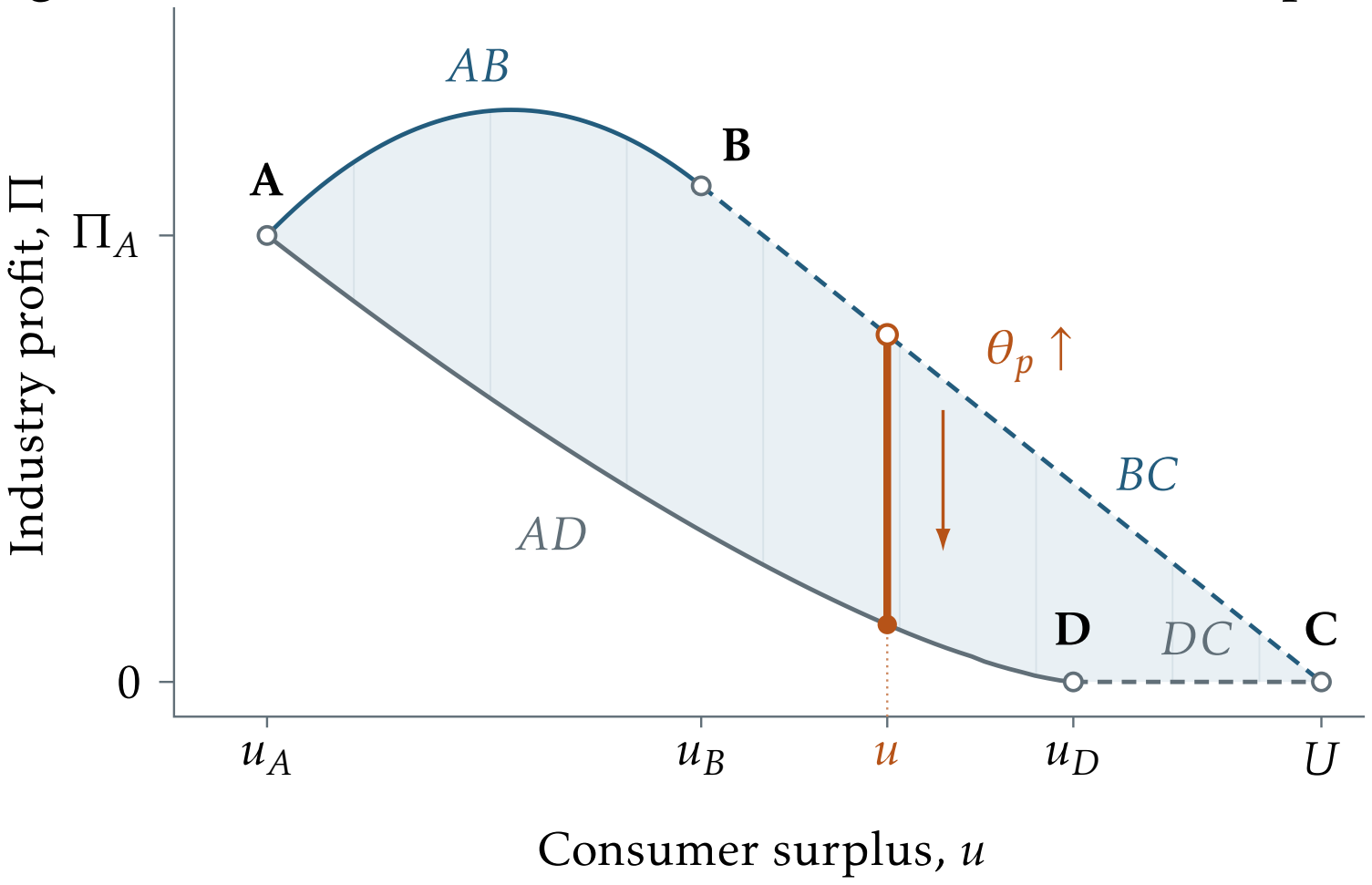

If $u<u_B$, the profit supremum is attained at $\theta_p=0$. 
The corresponding finite pure-quality rule generates a point on $AB$. 
If $u\geq u_B$, let $\theta_p$ decrease toward the excluded endpoint $1/(U-u)-\lambda(x^s)$. 
By continuity and the endpoint characterization in Step~1, maintaining the target $u$ requires $\theta_q\to\infty$. 
Equation~\eqref{eq:exposure-sequence} then gives $\rho\to1$, so $x_H\to x^s$ and $\eta\to1$. 
Since consumer surplus is fixed, the threshold identity and the bounded price gap give
$$
p_H=v_H+x_H-u\longrightarrow U-u,
\qquad
\Pi-p_H=-(1-\eta)(p_H-p_L)\longrightarrow0.
$$
Hence the profit supremum is $U-u$, giving the limiting boundary $BC$. It is not attained by a finite active rule, since every such rule has $W<U$. 
This argument also covers $u=u_B$, where $\theta_p\downarrow0$ and the limiting payoff is $B$.

If $u<u_D$, the profit infimum is attained at $\theta_p=u_0^{-1}(u)$, where $\theta_q=0$. 
The resulting pure-price rule generates a point on $AD$. 
If $u\geq u_D$, compatible values of $\theta_p$ can increase without bound. 
Since the pricing equation gives $0<\Pi\leq1/\theta_p$, profit then converges to zero while consumer surplus remains at the target $u$. 
Thus the profit infimum is zero and can only be approached by finite active rules, giving the limiting payoffs $(u,0)$ on $DC$.

\medskip\noindent
\textit{Step 3: Establish the full payoff closure.}
Step~2 has identified the profit supremum and infimum at each $u\in(u_A,U)$ and established whether each is attained. We now prove that every profit strictly between these bounds is attained by a finite active rule, and that the resulting intervals and their limits constitute the entire payoff closure.

\emph{Every profit strictly between the bounds is attained by a finite active rule.}
Fix $u\in(u_A,U)$. 
The compatible interval for $\theta_p$ has positive length, and profit decreases continuously and strictly along it, so the upper and lower profit bounds are distinct. 
For any desired profit strictly between the bounds, choose two finite compatible values of $\theta_p$ that give profits above and below the desired value. 
The intermediate value theorem then gives a finite $\theta_p$ implementing that profit, with the finite $\theta_q$ determined in Step~1. 
Step~2 already places the payoffs at the upper and lower profit bounds for the same $u$ in $\overline{\mathcal S}$, since each is attained or approached by finite active rules. 
Point $A$ is approached as $(\theta_q,\theta_p)\to(0,0)$, and $C$ as $\theta_q,\theta_p\to\infty$. 
Hence every payoff pair between $AD\cup DC$ and $AB\cup BC$ for $u\in[u_A,U]$, including the boundary, belongs to $\overline{\mathcal S}$.

\emph{Limiting payoffs stay within the four boundaries.}
Steps~1 and~2 show that payoffs generated by finite active rules lie within the region bounded by $AB$, $BC$, $DC$, and $AD$. 
It remains to show that limits of these payoffs stay within the same boundaries. 

The upper industry-profit bound follows $AB$ for $u_A\leq u<u_B$ and equals $U-u$ on $BC$ for $u_B\leq u\leq U$. 
Along $AB$, consumer surplus $u(\theta_q,0)$ is continuous and strictly increasing in $\theta_q$. 
Hence $u$ determines $\theta_q$ continuously, and the continuous profit function $\Pi(\theta_q,0)$ can also be expressed as a continuous function of $u$. 
At $B$, the limiting profit on $AB$ is $1/\lambda(x^s)=U-u_B$, by Appendix~\ref{app:general-welfare-accounting}. 
This equals the profit on $BC$ at $u=u_B$, so the upper bound has no jump at the junction.

The lower industry-profit bound follows $AD$ for $u_A\leq u<u_D$ and equals zero on $DC$ for $u_D\leq u\leq U$. 
The continuous and strictly increasing function $u(0,\theta_p)$ allows the same argument to express profit on $AD$ continuously in terms of $u$. 
Profit on $AD$ converges to zero at $D$, matching the zero profit on $DC$. 
As $u\downarrow u_A$, the upper bound on $AB$ and the lower bound on $AD$ converge to $\Pi_A$. As $u\uparrow U$, the upper bound $U-u$ on $BC$ tends to zero, while the lower bound on $DC$ is zero. 
Thus each bound is continuous on the entire closed interval $[u_A,U]$.

Consider all payoff pairs $(u,\Pi)$ with $u\in[u_A,U]$ and profit between the lower and upper bounds at that $u$, including equality. 
To verify that this region is closed, take any convergent sequence $(u_n,\Pi_n)\to(u,\Pi)$ within it. 
The limiting consumer surplus $u$ remains in $[u_A,U]$ because this interval includes its endpoints. 
By continuity, the profit bounds evaluated at $u_n$ converge to the corresponding bounds at $u$, so $\Pi$ remains between the bounds at $u$. 
Since equality is allowed, the limit pair belongs to the region even if its profit equals one of the bounds. 
The region therefore contains all its limit points and is closed. 
Steps~1 and~2 place $\mathcal S$ inside this closed region, which consequently also contains $\overline{\mathcal S}$.

The two inclusions establish that $\overline{\mathcal S}$ is exactly the closed region bounded by $AB$, $BC$, $DC$, and $AD$.

\medskip\noindent
\textit{Step 4: Identify finite implementation and prove uniqueness.}
Take any payoff pair $(u,\Pi)$ in the interior of $\overline{\mathcal S}$. 
Then $u_A<u<U$, and $\Pi$ lies strictly between the upper and lower profit bounds at that $u$. 
Step~3 provides a finite active rule implementing $(u,\Pi)$. 
If its parameters had $\theta_p=0$, Step~2 would place the payoff on $AB$ at the upper profit bound; if $\theta_q=0$, the payoff would lie on $AD$ at the lower profit bound. 
Both possibilities contradict the choice of an interior payoff. 
The implementing pair therefore satisfies $\theta_p>0$ and $\theta_q>0$.

Finite rules with $\theta_p=0$ and $\theta_q>0$ generate $AB$ except $A$ and $B$; finite rules with $\theta_q=0$ and $\theta_p>0$ generate $AD$ except $A$ and $D$. 
No finite active rule reaches $BC$, because $W<U$, or $DC$, because $\Pi>0$. 
Point $A$ requires passive discovery and is excluded from $\mathcal S$.

For each payoff generated by a finite active rule, the strict profit monotonicity established in Lemma~\ref{lem:fixed-c-profit} identifies at most one compatible $\theta_p$ at the given $u$.
Step~1 then determines a unique $\theta_q$. 
Since $\theta_q+\theta_p>0$, the unique pair $(\theta_q,\theta_p)$ determines a unique original recommendation rule through
$$
\alpha=\frac{\theta_q}{\theta_q+\theta_p},
\qquad
\sigma=\frac1{\theta_q+\theta_p}.
$$
\end{proof}

\subsection{Proof of Proposition~\ref{prop:objectives}}\label{app:proof-objectives}
\begin{proof}
For finite active systems, $\Pi>0$ and \eqref{eq:total-surplus-bound} give $u<W<U$. 
Sending both intensities to infinity gives $C=(U,0)$, so the consumer and social suprema are both $U$, neither attained by a finite active system. 
Nonnegative profits and $W\le U$ imply that $C$ is the only consumer-optimal payoff in the closure. 
By Theorem~\ref{thm:payoff-set}, $BC$ is the set of socially optimal limiting payoffs in the closure, all satisfying $W=U$. Every finite active rule has $W<U$, so the welfare bound can only be approached through a sequence of finite active rules.

For industry profit, Theorem~\ref{thm:payoff-set} reduces maximization to the upper boundary $AB\cup BC$. 
The highest profit on $BC$ is attained at $B$, already the endpoint of $AB$. 
Hence all industry maxima are precisely the maximizing points of the completed pure-quality path. 
Industry profit attains a maximum on the completed boundary $AB$, which is compact. 
The notation $\theta_q\in[0,\infty]$ in \eqref{eq:general-industry-optimum} denotes this same path, with the limiting endpoint included. 
A finite active maximizer exists if and only if at least one maximizing payoff lies on $AB$ other than $A$ or $B$. Such a payoff is implemented with $\theta_q\in(0,\infty)$ and $\theta_p=0$.
\end{proof}

\subsection{Proof of Proposition~\ref{prop:sequences}}\label{app:proof-sequences}
\begin{proof}
We first establish a bound linking the welfare gap to the share of low-quality purchases. 
For any finite active system, convexity of $M$ and $M'=-\barF$ give
$$
s=M(x^s)\geq M(x_j)+(x_j-x^s)\barF(x_j),
\qquad j\in\{H,L\}.
$$
Weighting the two inequalities by $\rho$ and $1-\rho$ and using the reservation equation yields
$$
\begin{aligned}
&\rho(x_H-x^s)\barF(x_H)
 +(1-\rho)(x_L-x^s)\barF(x_L)\\
&\qquad\leq s-\rho M(x_H)-(1-\rho)M(x_L)=0.
\end{aligned}
$$
Dividing by $\varphi>0$ and substituting the purchase shares gives $\eta(x_H-x^s)+(1-\eta)(x_L-x^s)\leq0$.
The payoff identity $W=\eta(v_H+x_H)+(1-\eta)(v_L+x_L)$ therefore implies
\begin{equation}
\begin{aligned}
U-W
&=\Delta v(1-\eta)-\eta(x_H-x^s)-(1-\eta)(x_L-x^s)\\
&\geq\Delta v(1-\eta)\geq0.
\end{aligned}
\label{eq:welfare-gap}
\end{equation}

\medskip\noindent
\textit{Step 1: Welfare approaches $U$ if and only if $\theta_{q,n}\to\infty$.}
The uniform threshold bounds in \eqref{eq:general-threshold-bounds} give
$\barF(x_{L,n})\geq\barF(x^s+\Delta v)>0$.
The purchase-share formula, the fact that the overall acceptance probability is at most one, and $\eta_n\geq\rho_n$ imply
$$
(1-\rho_n)\barF(x^s+\Delta v)
\leq1-\eta_n\leq1-\rho_n.
$$
Thus $\eta_n\to1$ if and only if $\rho_n\to1$.
If $W_n\to U$, inequality~\eqref{eq:welfare-gap} forces $\eta_n\to1$, hence $\rho_n\to1$ and $\theta_{q,n}\to\infty$ by \eqref{eq:exposure-sequence}.

Conversely, suppose $\theta_{q,n}\to\infty$. Then $\rho_n\to1$ by \eqref{eq:exposure-sequence}, and hence $\eta_n\to1$. 
The reservation equation gives
$$
0\leq M(x_{H,n})-s
=\frac{1-\rho_n}{\rho_n}\bigl[s-M(x_{L,n})\bigr]
\leq s\frac{1-\rho_n}{\rho_n}\longrightarrow0,
$$
so $x_{H,n}\to x^s$ by continuity and strict monotonicity of $M$.
The profit identity \eqref{eq:revenue} and the price-gap bound in \eqref{eq:equilibrium-gaps} also give
$$
0\leq p_{H,n}-\Pi_n
=(1-\eta_n)(p_{H,n}-p_{L,n})
\leq\Delta v(1-\eta_n)\longrightarrow0.
$$
Using $u_n+p_{H,n}=v_H+x_{H,n}$, we obtain
$$
W_n=v_H+x_{H,n}-(p_{H,n}-\Pi_n)\longrightarrow v_H+x^s=U.
$$
This proves \eqref{eq:social-sequences}. 
The argument places no convergence requirement on $\theta_{p,n}$.

\medskip\noindent
\textit{Step 2: Consumer surplus approaches $U$ if and only if $\theta_{q,n},\theta_{p,n}\to\infty$.}
Suppose $u_n\to U$. 
The identity
$$
U-u_n=(U-W_n)+\Pi_n
$$
has two nonnegative terms on the right. 
Consequently $W_n\to U$ and $\Pi_n\to0$. 
Step~1 gives $\theta_{q,n}\to\infty$, $x_{H,n}\to x^s$, and $p_{H,n}-\Pi_n\to0$, so $p_{H,n}\to0$. 
The pricing equation then implies
$$
\theta_{p,n}=\frac1{p_{H,n}}-\lambda(x_{H,n})\longrightarrow\infty,
$$
because $\lambda(x_{H,n})\to\lambda(x^s)<\infty$.
Conversely, if $\theta_{q,n},\theta_{p,n}\to\infty$, Step~1 gives $W_n\to U$, while the pricing equation gives $0<\Pi_n\leq1/\theta_{p,n}\to0$ for all sufficiently large $n$. 
Hence $u_n=W_n-\Pi_n\to U$, proving \eqref{eq:consumer-sequences}.

\medskip\noindent
\textit{Step 3: Identify the limiting division of welfare at positive industry profit.}
Fix $0<p\leq1/\lambda(x^s)$. 
If $(u_n,\Pi_n)\to(U-p,p)$, then $W_n\to U$. 
Step~1 therefore gives $\theta_{q,n}\to\infty$, $x_{H,n}\to x^s$, and $p_{H,n}-\Pi_n\to0$. 
Thus $p_{H,n}\to p$, and the pricing equation yields
$$
\theta_{p,n}=\frac1{p_{H,n}}-\lambda(x_{H,n})
\longrightarrow\frac1p-\lambda(x^s).
$$
Conversely, suppose $\theta_{q,n}\to\infty$ and $\theta_{p,n}\to1/p-\lambda(x^s)$. 
Step~1 gives $W_n\to U$, $x_{H,n}\to x^s$, and $p_{H,n}-\Pi_n\to0$. 
Therefore
$$
p_{H,n}=\frac1{\lambda(x_{H,n})+\theta_{p,n}}\longrightarrow p,
$$
which implies $\Pi_n\to p$ and $u_n=W_n-\Pi_n\to U-p$. 
The case $p=0$ is the consumer-surplus limit proved in Step~2.
\end{proof}

\section{Temperature floors and movements of the welfare boundary}\label{app:floor-motion}

\subsection{Proof of Proposition~\ref{prop:floor-boundary}}
\label{app:proof-floor-boundary}
\begin{proof}
By \eqref{eq:constrained-payoff-closure}, the constrained payoff closure is $\mathcal F(T_{\underline{\sigma}})$.
Proposition~\ref{prop:uniqueness} gives $\Psi_u<0$, allowing the implicit-function argument in the proof of Lemma~\ref{lem:ift} to apply. 
Together with the profit identity \eqref{eq:revenue}, this argument shows that $\mathcal F$ is continuous and has continuous first derivatives with respect to $\theta_q$ and $\theta_p$ whenever both parameters are positive.
Theorem~\ref{thm:payoff-set} establishes a one-to-one correspondence between finite active systems and their attainable payoff pairs. 
The point $(\theta_q,\theta_p)=(0,0)$ also has a distinct payoff: it gives $u_A$, whereas every active system gives $u>u_A$.

\medskip\noindent
\textit{Step 1: Identify which parameter pairs generate boundary payoffs.}
At an interior point of $T_{\underline{\sigma}}$, both parameters are positive and their sum is strictly below $1/\underline{\sigma}$. 
Lemma~\ref{lem:fixed-c-profit} gives
$$
\det D\mathcal F =u_{\theta_q}\Pi_{\theta_p}-u_{\theta_p}\Pi_{\theta_q}<0.
$$
The inverse function theorem therefore maps a sufficiently small open neighborhood of this pair, contained in $T_{\underline{\sigma}}$, onto an open payoff neighborhood. 
Thus interior parameter pairs generate interior payoffs. 
Since the constrained payoff closure is closed, every boundary payoff belongs to $\mathcal F(T_{\underline{\sigma}})$ and must therefore be generated on an edge of the triangle.

We now show that every edge payoff is indeed on the constrained boundary. 
The coordinate edges $\theta_p=0$ and $\theta_q=0$ map to portions of $AB$ and $AD$, respectively, by Theorem~\ref{thm:payoff-set}. 
These payoffs lie on the unrestricted boundary and cannot be interior points of the smaller constrained region.

Fix any pair $(\theta_q,\theta_p)\in T_{\underline{\sigma}}$ satisfying $\theta_q+\theta_p=1/\underline{\sigma}$. 
For any increase $\delta>0$, the pair $(\theta_q+\delta,\theta_p)$ remains feasible without the floor but lies outside $T_{\underline{\sigma}}$. 
By Theorem~\ref{thm:payoff-set}, no other pair can generate $\mathcal F(\theta_q+\delta,\theta_p)$. 
In particular, this payoff cannot be generated by any pair in $T_{\underline{\sigma}}$ and therefore lies outside $\overline{\mathcal S}_{\underline{\sigma}}$. 
Continuity gives
$$
\mathcal F(\theta_q+\delta,\theta_p)
\longrightarrow\mathcal F(\theta_q,\theta_p)
\qquad\text{as }\delta\downarrow0.
$$
The payoff $\mathcal F(\theta_q,\theta_p)$ is feasible under the floor and is approached by payoffs outside $\overline{\mathcal S}_{\underline{\sigma}}$, so it lies on the constrained boundary.

All three edges therefore generate boundary payoffs, while interior parameter pairs generate interior payoffs. 
Letting $\partial$ denote the boundary of a set, we obtain
$$
\partial\overline{\mathcal S}_{\underline{\sigma}}
=\mathcal F(\partial T_{\underline{\sigma}}).
$$

\medskip\noindent
\textit{Step 2: Identify the three boundary components and their implementation.}
The edge $\theta_p=0$ maps to the pure-quality arc from $A$ to $B_{\underline{\sigma}}$, and $\theta_q=0$ maps to the pure-price arc from $A$ to $D_{\underline{\sigma}}$. 
Except for $A$, these payoffs are implemented with $\alpha=1$ and $\alpha=0$, respectively. 
On $\theta_q+\theta_p=1/\underline{\sigma}$, the temperature equals $\underline{\sigma}$, and varying $\alpha$ from zero to one traces $\Gamma_{\underline{\sigma}}$ from $D_{\underline{\sigma}}$ to $B_{\underline{\sigma}}$. 
Its nonendpoints have $0<\alpha<1$.

Theorem~\ref{thm:payoff-set} ensures that every boundary payoff except $A$ has a unique finite implementation. 
Point $A$ requires passive discovery. 
The three edges of $T_{\underline{\sigma}}$ intersect only at their shared vertices. 
Since $\mathcal F$ maps distinct parameter pairs to distinct payoff pairs, their images intersect only at $A$, $B_{\underline{\sigma}}$, and $D_{\underline{\sigma}}$.

\medskip\noindent
\textit{Step 3: Compare the regions under two temperature floors.}
Let $\underline{\sigma}_2>\underline{\sigma}_1>0$. Then $T_{\underline{\sigma}_2}\subsetneq T_{\underline{\sigma}_1}$. Every pair removed from the larger triangle has a payoff that no pair in the smaller triangle can reproduce, by the injectivity of $\mathcal F$. Hence
\[
\overline{\mathcal S}_{\underline{\sigma}_2}
\subsetneq\overline{\mathcal S}_{\underline{\sigma}_1}.
\]
The two edges $\theta_q+\theta_p=1/\underline{\sigma}_1$ and $\theta_q+\theta_p=1/\underline{\sigma}_2$ are disjoint. Injectivity of $\mathcal F$ therefore implies that $\Gamma_{\underline{\sigma}_1}$ and $\Gamma_{\underline{\sigma}_2}$ do not intersect.

Every nonendpoint of $\Gamma_{\underline{\sigma}_2}$ is generated by a pair satisfying
\[
\theta_q,\theta_p>0,
\qquad
\theta_q+\theta_p=\frac1{\underline{\sigma}_2}<\frac1{\underline{\sigma}_1}.
\]
This pair lies in the interior of $T_{\underline{\sigma}_1}$, so Step~1 places its payoff strictly inside $\overline{\mathcal S}_{\underline{\sigma}_1}$. The two endpoints instead lie on the coordinate edges: $B_{\underline{\sigma}_2}$ remains on the arc from $A$ to $B_{\underline{\sigma}_1}$, and $D_{\underline{\sigma}_2}$ remains on the arc from $A$ to $D_{\underline{\sigma}_1}$.
\end{proof}

\subsection{Proof of Corollary~\ref{cor:floor-profit-envelopes}}
\label{app:proof-floor-profit-envelopes}
\begin{proof}
\textit{Step 1: The upper and lower profit bounds are attained.}
The triangle $T_{\underline{\sigma}}$ is compact and connected. 
Continuity of $u$ therefore makes its attainable values a closed interval, with minimum $u_A$ and maximum $u^*(\underline{\sigma})$. 
The minimum is attained only at $(0,0)$ because $u$ increases strictly with both parameters. 
For each $u\in[u_A,u^*(\underline{\sigma})]$, the payoff pairs with that consumer surplus form a nonempty closed subset of the compact region $\mathcal F(T_{\underline{\sigma}})$. 
Industry profit consequently attains both a maximum and a minimum on this subset, as required by \eqref{eq:constrained-profit-envelopes}.

\medskip\noindent
\textit{Step 2: A higher floor narrows the profit bounds at each feasible $u$.}
Let $\underline{\sigma}_2>\underline{\sigma}_1>0$ and fix $u\in[u_A,u^*(\underline{\sigma}_2)]$. 
Proposition~\ref{prop:floor-boundary} gives $\overline{\mathcal S}_{\underline{\sigma}_2}\subsetneq\overline{\mathcal S}_{\underline{\sigma}_1}$. 
Thus every profit attainable at this $u$ under $\underline{\sigma}_2$ is also attainable at the same $u$ under $\underline{\sigma}_1$. 
Restricting the available profits cannot raise their maximum or lower their minimum, proving \eqref{eq:profit-envelope-nesting}. 

\medskip\noindent
\textit{Step 3: Identify the systems attaining the profit bounds.}
A payoff attaining either bound must lie on the constrained boundary. 
An interior payoff would permit small increases and decreases in profit at the same $u$, contradicting maximality or minimality. 
Proposition~\ref{prop:floor-boundary} therefore restricts the possible locations to $AB_{\underline{\sigma}}$, $AD_{\underline{\sigma}}$, and $\Gamma_{\underline{\sigma}}$.

For $u\in[u_A,u(1/\underline{\sigma},0)]$, the point on $AB_{\underline{\sigma}}$ with consumer surplus $u$ already yields the highest industry profit in the unrestricted welfare region, by Theorem~\ref{thm:payoff-set}. 
This point remains feasible under the temperature floor, so the highest attainable profit at $u$ is unchanged.
Similarly, for $u\in[u_A,u(0,1/\underline{\sigma})]$, the point on $AD_{\underline{\sigma}}$ with consumer surplus $u$ yields the lowest industry profit in the unrestricted welfare region. 
This point also remains feasible under the floor, so the lowest attainable profit at $u$ is unchanged.

We next exclude the pure-price arc from the upper bound and the pure-quality arc from the lower bound, apart from their endpoints. 
Because $u_{\theta_q}>0$, the implicit-function argument for a local path keeping $u$ fixed gives
$$
\left.\frac{\dif\theta_q}{\dif\theta_p}\right|_u
=-\frac{u_{\theta_p}}{u_{\theta_q}}<0.
$$
At a point strictly between $A$ and $D_{\underline{\sigma}}$, reducing $\theta_p$ slightly and increasing $\theta_q$ to keep $u$ fixed raises profit by Lemma~\ref{lem:fixed-c-profit}. 
The change remains feasible because $\theta_p>0$ and $\theta_q+\theta_p<1/\underline{\sigma}$ before the adjustment. 
Such a point cannot attain the upper bound. 
At a point strictly between $A$ and $B_{\underline{\sigma}}$, increasing $\theta_p$ slightly and reducing $\theta_q$ preserves $u$ and strictly lowers profit. 
This change is feasible because $\theta_q>0$ and the same strict cap inequality holds. 
Such a point cannot attain the lower bound.

At $u=u_A$, both bounds equal $\Pi_A$. 
The other pure-arc endpoints, $B_{\underline{\sigma}}$ and $D_{\underline{\sigma}}$, already belong to $\Gamma_{\underline{\sigma}}$. 
Thus, for feasible values of $u$, the upper profit bound is attained on $\Gamma_{\underline{\sigma}}$ when $u>u(1/\underline{\sigma},0)$, and the lower profit bound is attained on $\Gamma_{\underline{\sigma}}$ when $u>u(0,1/\underline{\sigma})$.
\end{proof}

\subsection{Proof of Proposition~\ref{prop:floor-consumer-motion}}
\label{app:proof-floor-consumer-motion}
\begin{proof}
Continuity of $u$ on $T_{\underline{\sigma}}$ gives a maximizer. If $\theta_q+\theta_p<1/\underline{\sigma}$, increasing either intensity a sufficiently small amount is feasible and strictly raises $u$. 
Every maximizer therefore has $\theta_q+\theta_p=1/\underline{\sigma}$, and corresponds to a finite active system. 
It follows that maximizing over active systems gives the same value as maximizing over the fixed weight interval $[0,1]$ in \eqref{eq:floor-consumer-value}. Joint continuity of $u_{\underline{\sigma}}(\alpha)$ for $(\underline{\sigma},\alpha)\in(0,\infty)\times[0,1]$ and compactness of the weight interval imply continuity of $u^*$.

To prove strict decline, take $\underline{\sigma}_2>\underline{\sigma}_1$ and any maximizer $(\theta_{q,2},\theta_{p,2})$ at $\underline{\sigma}_2$. Because $\theta_{q,2}+\theta_{p,2}=1/\underline{\sigma}_2<1/\underline{\sigma}_1$, a positive increase in $\theta_{q,2}$, holding $\theta_{p,2}$ fixed, is feasible under $\underline{\sigma}_1$. It strictly raises consumer surplus, so $u^*(\underline{\sigma}_1)>u^*(\underline{\sigma}_2)$.

As $\underline{\sigma}\to\infty$, every coefficient pair in $T_{\underline{\sigma}}$ converges uniformly to $(0,0)$. Continuity of $\mathcal F$ gives convergence to $A$ for every selection of consumer-optimal payoffs. As $\underline{\sigma}\downarrow0$, the feasible comparison $\theta_q=\theta_p=1/(2\underline{\sigma})$ has consumer surplus converging to $U$ by Proposition~\ref{prop:sequences}. The bound $u\le U$ therefore implies $u^*(\underline{\sigma})\to U$. Proposition~\ref{prop:sequences}, applied to any sequence of optimal rules, then implies that both intensities diverge. The same proposition yields convergence of their payoffs to $C=(U,0)$.

For all sufficiently small positive $\underline{\sigma}$, Proposition~\ref{prop:low-noise} gives a unique interior consumer optimum at the binding temperature $\sigma=\underline{\sigma}$, proving the remaining uniqueness claim.
\end{proof}

\subsection{Proof of Proposition~\ref{prop:floor-industry-motion}}
\label{app:proof-floor-industry-motion}
\begin{proof}
\textit{Step 1: Establish existence and locate the maximizing payoffs.}
Continuity of $\mathcal F$ and compactness of $T_{\underline{\sigma}}$ imply that $\overline{\mathcal S}_{\underline{\sigma}}=\mathcal F(T_{\underline{\sigma}})$ is compact. 
Industry profit therefore attains a maximum on this set.

Every industry-optimal payoff must attain the upper profit bound at its consumer-surplus coordinate. 
Otherwise, another feasible payoff would give higher profit at the same $u$. 
Corollary~\ref{cor:floor-profit-envelopes} places the upper profit bound on $AB_{\underline{\sigma}}\cup\Gamma_{\underline{\sigma}}$, proving \eqref{eq:floor-industry-value}. 
Proposition~\ref{prop:floor-boundary} identifies the implementing systems: points on $\Gamma_{\underline{\sigma}}$ have $\sigma=\underline{\sigma}$, while points on $AB_{\underline{\sigma}}$ other than $A$ have $\alpha=1$. 
Hence every finite industry-optimal system with $\sigma>\underline{\sigma}$ is pure quality.

Every maximizing payoff other than $A$ has a unique finite active implementation. 
If $A$ is the sole maximizer, no finite active system attains $\Pi^*(\underline{\sigma})$. 
Pure-quality systems with $\theta_q\downarrow0$ remain feasible for sufficiently small $\theta_q$ and approach $A$, so their profits approach $\Pi^*(\underline{\sigma})$.

\medskip\noindent
\textit{Step 2: Establish continuity and the effect of a higher floor on maximal profit.}
Equilibrium profit is continuous in $(\theta_q,\theta_p)$. 
The temperature floor restricts which parameter pairs are feasible but does not change the profit associated with a given pair. 
Each $T_{\underline{\sigma}}$ is a nonempty compact triangle with vertices $(0,0)$, $(1/\underline{\sigma},0)$, and $(0,1/\underline{\sigma})$. These vertices vary continuously for $\underline{\sigma}>0$, so their convex hull $T_{\underline{\sigma}}$ defines a continuous feasible correspondence. Berge's maximum theorem therefore implies that $\Pi^*(\underline{\sigma})$ is continuous for positive floors.

If $\underline{\sigma}_2>\underline{\sigma}_1$, every pair in $T_{\underline{\sigma}_2}$ also belongs to $T_{\underline{\sigma}_1}$. 
Maximizing profit over the smaller set gives
$$
\Pi^*(\underline{\sigma}_2)\leq\Pi^*(\underline{\sigma}_1).
$$
Suppose a finite $\theta_q>0$ maximizes profit on the completed path $AB$. 
By Proposition~\ref{prop:objectives}, $(\theta_q,0)$ attains the unrestricted industry maximum. 
For every $\underline{\sigma}\leq1/\theta_q$, this pair remains in $T_{\underline{\sigma}}$, and no constrained system can yield a higher profit. 
The pure-quality system $(\alpha,\sigma)=(1,1/\theta_q)$ therefore remains optimal.

\medskip\noindent
\textit{Step 3: Let the temperature floor approach zero.}
Since every system satisfying the temperature floor is also feasible without the floor, maximal industry profit under the floor cannot exceed the unrestricted maximum. 
For any $\varepsilon>0$, continuity of the completed pure-quality path, including $A$ and $B$, provides a finite $\theta_q>0$ whose profit is within $\varepsilon$ of the unrestricted maximum. 
This pure-quality system is feasible whenever $\underline{\sigma}\leq1/\theta_q$. 
Hence, for all sufficiently small positive floors,
$$
\max_{\theta_q\in[0,\infty]}\Pi(\theta_q,0)-\varepsilon
\leq\Pi^*(\underline{\sigma})
\leq\max_{\theta_q\in[0,\infty]}\Pi(\theta_q,0).
$$
Since $\varepsilon$ is arbitrary, maximal industry profit converges to the unrestricted maximum as $\underline{\sigma}\downarrow0$.

Consider any sequence of industry-optimal payoff pairs as the temperature floor tends to zero. 
All these pairs lie in the unrestricted payoff closure $\overline{\mathcal S}$, which is compact by Theorem~\ref{thm:payoff-set}. 
The sequence therefore has convergent subsequences, and every subsequential limit remains in $\overline{\mathcal S}$. 
The profit convergence just proved implies that each limiting payoff pair has profit equal to the unrestricted maximum. 
Hence every limiting payoff pair belongs to the unrestricted industry-optimal set in \eqref{eq:general-industry-optimum}.

\medskip\noindent
\textit{Step 4: Let the temperature floor diverge.}
Every feasible pair satisfies $0\leq\theta_q,\theta_p\leq1/\underline{\sigma}$. 
Consequently, both parameters converge to zero uniformly over $T_{\underline{\sigma}}$ as $\underline{\sigma}\to\infty$. 
Continuity of $\mathcal F$ at $(0,0)$ implies that all feasible payoff pairs approach $A$. 
In particular, industry-optimal payoff pairs converge to $A$, and maximal industry profit converges to $\Pi_A$.
\end{proof}

\subsection{Proof of Proposition~\ref{prop:floor-social-motion}}
\label{app:proof-floor-social-motion}
\begin{proof}
\textit{Step 1: Establish existence and locate the socially optimal payoffs.}
First hold $\theta_p$ fixed. 
Proposition~\ref{prop:quality-guidance} establishes that increasing $\theta_q$ raises both acceptance thresholds, with $x_{H,\theta_q}>0$ and $x_{L,\theta_q}>0$.

To determine how purchases change, substitute the inspection share $\rho$ implied by the reservation equation into the formula for $\eta$, as in Step~2 of the proof of Lemma~\ref{lem:fixed-c-profit}:
$$
\eta=
\frac{\barF(x_H)[s-M(x_L)]}
{\barF(x_H)[s-M(x_L)]+\barF(x_L)[M(x_H)-s]}.
$$
The sign calculations in that step imply that this expression for $\eta$ has strictly positive partial derivatives with respect to both $x_H$ and $x_L$. 
These derivatives account for the adjustment of $\rho$ required by the reservation equation. 
Since both thresholds rise with $\theta_q$, the chain rule gives
$$
\eta_{\theta_q}
=\frac{\partial\eta}{\partial x_H}x_{H,\theta_q}
+\frac{\partial\eta}{\partial x_L}x_{L,\theta_q}>0.
$$

Now apply the welfare derivative identity \eqref{eq:quality-total-welfare}. 
Because $0<\eta<1$, both $\eta x_{H,\theta_q}$ and $(1-\eta)x_{L,\theta_q}$ are strictly positive. 
The remaining term $(p_H-p_L)\eta_{\theta_q}$ is nonnegative because $p_H\geq p_L$ by Proposition~\ref{prop:ordering}. 
Adding the three terms gives $W_{\theta_q}>0$.

At passive discovery $(\theta_q,\theta_p)=(0,0)$, the derivative with respect to $\theta_q$ is taken from the right, holding $\theta_p=0$. 
Appendix~\ref{app:general-welfare-accounting} establishes that the equilibrium and derivative formulas remain valid at this point. 
Evaluating the same formulas at $(0,0)$ gives the same strict signs, so $W_{\theta_q}(0,0)>0$ as well.

Continuity of $W=u+\Pi$ on the compact triangle $T_{\underline{\sigma}}$ ensures that a maximizer exists. 
A pair with $\theta_q+\theta_p<1/\underline{\sigma}$ cannot maximize welfare: increasing $\theta_q$ slightly remains feasible and strictly raises $W$. 
Thus every socially optimal system has $\sigma=\underline{\sigma}$, and its payoff lies on $\Gamma_{\underline{\sigma}}$. 
This proves the maximization formula \eqref{eq:floor-social-value}. 
Moreover, a payoff dominated by another feasible payoff has strictly lower welfare. 
Every socially optimal payoff is therefore Pareto efficient in $\overline{\mathcal S}_{\underline{\sigma}}$.

\medskip\noindent
\textit{Step 2: Establish continuity and strict decline of maximal welfare.}
Step~2 of the proof of Proposition~\ref{prop:floor-industry-motion} establishes that the feasible correspondence $\underline{\sigma}\mapsto T_{\underline{\sigma}}$ is continuous and has nonempty compact values for positive floors. 
Since $W=u+\Pi$ is continuous, Berge's maximum theorem gives continuity of $W^*(\underline{\sigma})$.

For strict decline, take $\underline{\sigma}_2>\underline{\sigma}_1>0$ and a socially optimal parameter pair under $\underline{\sigma}_2$. 
By Step~1, this pair satisfies
$$
\theta_q+\theta_p=\frac1{\underline{\sigma}_2}<\frac1{\underline{\sigma}_1}.
$$
Under the lower floor $\underline{\sigma}_1$, increasing $\theta_q$ slightly while holding $\theta_p$ fixed is therefore feasible and strictly raises welfare above $W^*(\underline{\sigma}_2)$. 
Maximizing over all systems feasible under $\underline{\sigma}_1$ gives $W^*(\underline{\sigma}_1)>W^*(\underline{\sigma}_2)$.

\medskip\noindent
\textit{Step 3: Let the temperature floor approach zero.}
The pure-quality system $(\theta_q,\theta_p)=(1/\underline{\sigma},0)$ is feasible under the floor. 
By the pure-quality limit in Theorem~\ref{thm:payoff-set}, its payoff approaches $B$ and its welfare approaches $U$ as $\underline{\sigma}\downarrow0$. 
Maximal welfare is at least the welfare of this feasible system and cannot exceed $U$ by \eqref{eq:total-surplus-bound}. 
Hence $W^*(\underline{\sigma})\to U$.

Consider any sequence of socially optimal payoff pairs as the floor tends to zero. 
Theorem~\ref{thm:payoff-set} places all these pairs in the compact set $\overline{\mathcal S}$. 
The sequence therefore has convergent subsequences, whose limits remain in $\overline{\mathcal S}$. 
Since maximal welfare converges to $U$, every limiting payoff pair has welfare $U$ and thus belongs to $BC$ by Proposition~\ref{prop:objectives}.

\medskip\noindent
\textit{Step 4: Let the temperature floor diverge.}
Step~4 of the proof of Proposition~\ref{prop:floor-industry-motion} shows that all feasible payoff pairs converge to $A$ as $\underline{\sigma}\to\infty$. 
This applies in particular to socially optimal payoff pairs, so their welfare converges to $u_A+\Pi_A$. 
Therefore $W^*(\underline{\sigma})\to u_A+\Pi_A$.
\end{proof}

\subsection{Proof of Corollary~\ref{cor:consumer-ties}}
\label{app:proof-consumer-ties}
\begin{proof}
At fixed $\underline{\sigma}$, $\alpha_2>\alpha_1$ implies $(1-\alpha_2)/\underline{\sigma}<(1-\alpha_1)/\underline{\sigma}$. If the two rules deliver the same consumer surplus, Lemma~\ref{lem:fixed-c-profit} gives strictly higher profit under $\alpha_2$. Welfare differs by exactly the same amount. Proposition~\ref{prop:floor-consumer-motion} places every consumer optimum on $\Gamma_{\underline{\sigma}}$. Continuity of $u_{\underline{\sigma}}$ on $[0,1]$ makes its maximizing weight set nonempty and compact, so its largest element exists. The strict ranking just proved makes that weight the unique maximizer of both profit and welfare among consumer-optimal rules.
\end{proof}

\section{Consumer-optimal implementation}\label{app:buyer}

Section~\ref{sec:limited} compares the consumer, industry, and social objectives on the constrained welfare boundary. This appendix studies how the consumer-optimal boundary points are implemented. Since every consumer optimum binds the temperature floor, its quality weight solves a composition problem at a fixed temperature. We first characterize the marginal trade-off and the fixed-temperature boundary and low-temperature optima. The final subsections develop further local comparisons and study discontinuous adjustment when high-quality products are rare.

\subsection{The Marginal Composition Comparison}
\label{app:composition-comparison}\label{app:proof-weight-foc}

For a fixed temperature $\sigma$, use the consumer coordinate $u_\sigma(\alpha)$ of $\Gamma_\sigma$ from \eqref{eq:binding-payoff-curve}. The set of optimal weights is
\begin{equation}
\mathcal A(\sigma)=\argmax_{\alpha\in[0,1]}u_\sigma(\alpha).
\label{eq:consumer-design-problem}
\end{equation}
Changing the weight reallocates a fixed response budget between the two instruments:
\begin{equation}
u_\sigma'(\alpha)=\frac{u_{\theta_q}-u_{\theta_p}}{\sigma}.
\label{eq:composition-marginal}
\end{equation}
We use $\alpha^*(\sigma)$ only where the optimizer is unique.


\begin{proposition}[Marginal Characterization of the Optimal Weight]
\label{prop:weight-foc}
Under Assumptions~\ref{ass:regularity} and~\ref{ass:mills},
\begin{equation}
  \frac{\dif u}{\dif\alpha}
  =\frac{1}{\sigma(-\Psi_u)}(C_q-C_p),
  \label{eq:CS-alpha}
\end{equation}
where the marginal design index is
\begin{align}
  C_q-C_p={}&\rho(1-\rho)
  \left[
    \Delta v+(p_H-p_L)
    -\theta_p\left(\frac1{A_H}-\frac1{A_L}\right)
  \right]
  [M(x_H)-M(x_L)] \notag\\
  &-\rho\frac{\barF(x_H)}{A_H}
   -(1-\rho)\frac{\barF(x_L)}{A_L}.
  \label{eq:design-index}
\end{align}
Any interior optimum requires $C_q=C_p$. 
If the index is strictly negative (strictly positive) throughout $[0,1]$, consumer surplus is strictly decreasing (strictly increasing) in $\alpha$, and $\alpha=0$ ($\alpha=1$) is the unique global optimum.
\end{proposition}

\begin{proof}[Proof of Proposition~\ref{prop:weight-foc}]
Under the stated assumptions, Lemma~\ref{lem:ift} implies that the unique
equilibrium reservation utility is locally continuously differentiable in
$\alpha$ and that $\Psi_u<0$. Because
$\theta_q=\alpha/\sigma$ and $\theta_p=(1-\alpha)/\sigma$,
\[
  \frac{\dif\theta_q}{\dif\alpha}=\frac1\sigma,
  \qquad
  \frac{\dif\theta_p}{\dif\alpha}=-\frac1\sigma.
\]
Holding $u$ fixed, the chain rule and the definitions of $C_q$ and $C_p$ give
\begin{equation}
  \left.\frac{\partial\Psi}{\partial\alpha}\right|_u
  =\frac1\sigma
  \left.\frac{\partial\Psi}{\partial\theta_q}\right|_u
  -\frac1\sigma
  \left.\frac{\partial\Psi}{\partial\theta_p}\right|_u
  =\frac1\sigma(C_q-C_p).
  \label{eq:weight-foc-chain-proof}
\end{equation}
Lemma~\ref{lem:ift} and \eqref{eq:consumer-surplus} then imply
\[
  \frac{\dif u}{\dif\alpha}
  =\frac{1}{\sigma(-\Psi_u)}(C_q-C_p).
\]
Since $-\Psi_u>0$, the derivative of consumer surplus has the same sign as
$\partial\Psi/\partial\alpha$, and hence as $C_q-C_p$. The interior
first-order condition and the two one-sided boundary conditions follow. If
$\partial\Psi/\partial\alpha$ is strictly negative or strictly positive on
$[0,1]$, consumer surplus is strictly decreasing or strictly increasing,
respectively, which proves the two global conclusions.

To obtain the explicit index, first subtract \eqref{eq:Cp} from
\eqref{eq:Cq}:
\[
\begin{aligned}
  C_q-C_p
  ={}&\left[
  \rho(1-\rho)\Delta v
  -\left.\frac{\partial\rho}{\partial\theta_p}\right|_u
  \right][M(x_H)-M(x_L)]\\
  &-\rho\frac{\barF(x_H)}{A_H}
  -(1-\rho)\frac{\barF(x_L)}{A_L}.
\end{aligned}
\]
Equation~\eqref{eq:price-discipline-direct} implies
\[
  \left.\frac{\partial(p_H-p_L)}{\partial\theta_p}\right|_u
  =-\left(\frac1{A_H}-\frac1{A_L}\right).
\]
Substituting this derivative into \eqref{eq:rho-price-intensity} yields
\[
  \left.\frac{\partial\rho}{\partial\theta_p}\right|_u
  =\rho(1-\rho)
  \left[-(p_H-p_L)+\theta_p
  \left(\frac1{A_H}-\frac1{A_L}\right)\right].
\]
Therefore,
\[
\begin{aligned}
  \sigma\left.\frac{\partial\Psi}{\partial\alpha}\right|_u
  =C_q-C_p
  ={}&\rho(1-\rho)
  \left[\Delta v+(p_H-p_L)
  -\theta_p\left(\frac1{A_H}-\frac1{A_L}\right)\right]
  [M(x_H)-M(x_L)]\\
  &-\rho\frac{\barF(x_H)}{A_H}
  -(1-\rho)\frac{\barF(x_L)}{A_L},
\end{aligned}
\]
which is \eqref{eq:design-index}.
\end{proof}

The same marginal comparison can also be expressed in the form used below:
\begin{equation}
\begin{aligned}
(-\Psi_u)(u_{\theta_p}-u_{\theta_q})
={}&\frac{\rho\barF(x_H)}{A_H}
+\frac{(1-\rho)\barF(x_L)}{A_L}\\
&-\rho(1-\rho)
\left[\Delta v+p_H-p_L-\theta_p\left(\frac1{A_H}-\frac1{A_L}\right)\right]
[M(x_H)-M(x_L)].
\end{aligned}
\label{eq:composition-comparison-general}
\end{equation}

\subsection{Nearly Homogeneous Products}\label{app:proof-small-gap}

\begin{proposition}[Nearly Homogeneous Products]
\label{prop:small-gap}
Suppose Assumptions \ref{ass:regularity} and \ref{ass:mills} hold.
There exists $\overline\Delta=\overline\Delta(F,\mu,s,\sigma)>0$ such that, for every $\Delta v\in(0,\overline\Delta)$, consumer surplus is strictly decreasing in $\alpha$ on $[0,1]$. 
The unique conditional optimum is $\alpha^*(\sigma)=0.$
\end{proposition}

\begin{proof}[Proof of Proposition~\ref{prop:small-gap}]
To study the limit as $\Delta v\downarrow0$, extend the equilibrium system
continuously to the auxiliary symmetric benchmark $\Delta v=0$. At this
benchmark, the two types have a common threshold $x^0$ uniquely determined by
\[
  M(x^0)=s.
\]
Thus $x^0=x^s$. Equations~\eqref{eq:Cq} and~\eqref{eq:Cp} then give, for
every $\alpha\in[0,1]$,
\[
  C_q=0,
  \qquad
  C_p=
  \frac{\barF(x^0)}
  {[\lambda(x^0)+(1-\alpha)/\sigma]^2+\lambda'(x^0)}>0.
\]
The expression for $C_p$ is continuous and uniformly bounded away from zero
on the compact interval $[0,1]$. Hence
\eqref{eq:weight-foc-chain-proof} implies that
$\left.\partial\Psi/\partial\alpha\right|_u<0$ uniformly over $\alpha$ at
$\Delta v=0$.

For positive quality gaps, the implicit-function argument in
Lemma~\ref{lem:ift}, together with the uniqueness result in
Proposition~\ref{prop:uniqueness}, implies joint continuity of the equilibrium
in $(\Delta v,\alpha)$. The same argument applies at the auxiliary symmetric
benchmark: the pricing equations have nonzero price derivatives, and the
scalar reservation equation has a strictly negative slope. Hence the
equilibrium, and therefore $C_q-C_p$, admits a joint continuous extension to
$\Delta v=0$, with one-sided continuity at the parameter boundaries. Compactness
of $[0,1]$ then yields $\overline\Delta>0$ such that $C_q-C_p<0$ for every
$(\Delta v,\alpha)\in[0,\overline\Delta)\times[0,1]$.
Restricting attention to $\Delta v\in(0,\overline\Delta)$ and applying
\eqref{eq:CS-alpha} therefore gives $\dif u/\dif\alpha<0$ on $(0,1)$.
Continuity and the mean value theorem then imply that consumer surplus is
strictly decreasing on $[0,1]$, so its unique maximizer is $\alpha=0$.
\end{proof}

\subsection{Rare Product Types}\label{app:proof-rare-types}

Hold the temperature $\sigma$ fixed in the following result.

\begin{proposition}[Rare Product Types]
\label{prop:rare-types}
Suppose Assumptions \ref{ass:regularity} and \ref{ass:mills} hold.
There exists $\underline\mu\in(0,1/2)$ such that, whenever
$$
  \mu\in(0,\underline\mu)\cup(1-\underline\mu,1),
$$
consumer surplus is strictly decreasing in $\alpha$, and the unique conditional optimum is $\alpha^*(\sigma)=0$.
\end{proposition}

\begin{proof}[Proof of Proposition~\ref{prop:rare-types}]
Proposition~\ref{prop:ordering} places $(x_H,x_L)$ in the compact interval
$[x^s-\Delta v,x^s+\Delta v]\subset(0,1)$ for every $(\mu,\alpha)$. Since
$\theta_p\in[0,1/\sigma]$, continuity and compactness imply that the
price-discipline loss in \eqref{eq:design-index} is bounded away from zero:
there exists $\underline\ell>0$ such that
\[
  \rho\frac{\barF(x_H)}{A_H}
  +(1-\rho)\frac{\barF(x_L)}{A_L}
  \ge\underline\ell.
\]
The remaining factors in the exposure term are bounded on the same compact
domain. Hence there exists a finite $K_0$ such that
\[
  C_q-C_p
  \le K_0\rho(1-\rho)-\underline\ell.
\]

Proposition~\ref{prop:ordering} and the logarithmic exposure equation give,
uniformly over $\alpha\in[0,1]$,
\[
  \left|
  \log\frac{\rho}{1-\rho}
  -\log\frac{\mu}{1-\mu}
  \right|
  \le\frac{\Delta v}{\sigma}.
\]
It follows that $\rho\to0$ uniformly over $\alpha$ as $\mu\downarrow0$, and
that $\rho\to1$ uniformly as $\mu\uparrow1$. Thus
$\rho(1-\rho)\to0$ uniformly at either boundary. For a sufficiently small
$\underline\mu>0$, the preceding bound gives $C_q-C_p<0$ throughout the
weight interval. Equation~\eqref{eq:CS-alpha} and
Proposition~\ref{prop:weight-foc} then imply the result.
\end{proof}

\subsection{High-Temperature Boundary Weights}\label{app:proof-high-noise}\label{app:proof-buyer-weight-high-sigma}

When $\sigma$ is large, both $\theta_q$ and $\theta_p$ are small for every $\alpha$, so the equilibrium is close to the same zero-intensity benchmark.
Consequently, the leading-order sign of $\dif u/\dif\alpha$ is determined by that benchmark and is uniform across $\alpha$. 
To state the result, let a bar denote the infinite-temperature, zero-intensity limit and define
$$
  \overline P(x)=\frac1{\lambda(x)},
  \qquad
  \overline A(x)=\lambda(x)^2+\lambda'(x),
  \qquad
  \overline h(x)=x-\overline P(x).
$$
The limiting thresholds $(\overline x_H,\overline x_L)$ uniquely solve
\begin{align}
  &\overline h(\overline x_L)-\overline h(\overline x_H)=\Delta v,
  \label{eq:high-noise-compatibility}
  \\
  &\mu M(\overline x_H)+(1-\mu)M(\overline x_L)=s.
  \label{eq:high-noise-reservation}
\end{align}
The existence and uniqueness arguments in Lemma~\ref{lem:existence} and
Proposition~\ref{prop:uniqueness} apply directly to the auxiliary design
$\theta_q=\theta_p=0$. Proposition~\ref{prop:ordering} also gives $0<\overline x_H<x^s<\overline x_L<1,$ so every denominator in the condition below is strictly positive.
Using these limiting objects, define the high-temperature dominance index
$$
\begin{aligned}
  \mathcal H\equiv{}&
  2\Delta v-(\overline x_L-\overline x_H)
  -\frac{\barF(\overline x_H)}
  {\overline A(\overline x_H)[M(\overline x_H)-s]}\\
  &-\frac{\barF(\overline x_L)}
  {\overline A(\overline x_L)[s-M(\overline x_L)]}.
\end{aligned}
$$

\begin{proposition}[High-Temperature Boundary Weights]
\label{prop:high-noise}\label{prop:buyer-weight-high-sigma}
Suppose the assumptions \ref{ass:regularity} and \ref{ass:mills} hold.
\begin{enumerate}[label=(\roman*),leftmargin=*,itemsep=0.25em]
  \item If $\mathcal H>0$, there exists a finite
  $\overline\sigma_{+}>0$ such that, whenever
  $\sigma>\overline\sigma_{+}$, consumer surplus is strictly increasing in
  $\alpha$ on $[0,1]$, and the unique conditional optimum is
  $\alpha^*(\sigma)=1$.
  \item If $\mathcal H<0$, there exists a finite
  $\overline\sigma_{-}>0$ such that, whenever
  $\sigma>\overline\sigma_{-}$, consumer surplus is strictly decreasing in
  $\alpha$ on $[0,1]$, and the unique conditional optimum is
  $\alpha^*(\sigma)=0$.
\end{enumerate}
\end{proposition}

\begin{proof}[Proof of Proposition~\ref{prop:high-noise}]
Let $\tau$ be the inverse-temperature index defined in
\eqref{eq:intensities}. Proposition~\ref{prop:ordering}
places every equilibrium threshold in the common compact interval
$[x^s-\Delta v,x^s+\Delta v]\subset(0,1)$, uniformly over
$\alpha\in[0,1]$ and $\tau\ge0$. It also gives
\[
  0\le p_H-p_L<\Delta v.
\]
Equations~\eqref{eq:intensities} and \eqref{eq:logodds} then
imply
\[
  \left|
  \log\frac{\rho}{1-\rho}
  -\log\frac{\mu}{1-\mu}
  \right|
  \le\tau\Delta v.
\]
Hence $\rho\to\mu$ uniformly over $\alpha\in[0,1]$. Because
$\mu\in(0,1)$, the limiting recommendation probability remains interior.

Take any sequences $\tau_n\downarrow0$ and $\alpha_n\in[0,1]$. Compactness
gives a convergent subsequence of the corresponding equilibrium thresholds.
Every such convergent subsequence satisfies
\eqref{eq:high-noise-compatibility} and
\eqref{eq:high-noise-reservation}: both score intensities vanish, the price
associated with any limiting threshold $x_j$ is $\overline P(x_j)$, and
$\rho\to\mu$. Uniqueness of the limiting pair implies that every such
subsequence converges to $(\overline x_H,\overline x_L)$. It follows that the
threshold sequence itself converges to that pair. Since the original
sequences $(\tau_n,\alpha_n)$ were arbitrary, the sequential characterization
of uniform convergence gives
\[
  (x_H,x_L)\longrightarrow(\overline x_H,\overline x_L)
  \quad\text{uniformly over }\alpha\in[0,1].
\]

The two limiting-equilibrium equations imply
\[
  \overline P(\overline x_H)-\overline P(\overline x_L)
  =\Delta v-(\overline x_L-\overline x_H)
\]
and
\[
\begin{aligned}
  M(\overline x_H)-s
  &=(1-\mu)[M(\overline x_H)-M(\overline x_L)],\\
  s-M(\overline x_L)
  &=\mu[M(\overline x_H)-M(\overline x_L)].
\end{aligned}
\]
Using these identities in \eqref{eq:design-index}, the uniform high-temperature
limit becomes
\begin{align*}
  \lim_{\sigma\to\infty}(C_q-C_p)
  ={}&\mu(1-\mu)[M(\overline x_H)-M(\overline x_L)]\\
  &\times
  \Bigg\{2\Delta v-(\overline x_L-\overline x_H)
  -\frac{\barF(\overline x_H)}
  {\overline A(\overline x_H)[M(\overline x_H)-s]}\\
  &\hspace{4.5em}
  -\frac{\barF(\overline x_L)}
  {\overline A(\overline x_L)[s-M(\overline x_L)]}\Bigg\}.
\end{align*}
The factor outside braces is strictly positive, and the expression in braces
is $\mathcal H$. If $\mathcal H>0$, uniform convergence yields a finite
$\overline\sigma_{+}$ such that $C_q-C_p>0$ throughout $[0,1]$ whenever
$\sigma>\overline\sigma_{+}$. If $\mathcal H<0$, it yields a finite
$\overline\sigma_{-}$ such that $C_q-C_p<0$ throughout $[0,1]$ whenever
$\sigma>\overline\sigma_{-}$. Equation~\eqref{eq:CS-alpha} and
Proposition~\ref{prop:weight-foc} then give the respective strict
monotonicity conclusions and unique optima $\alpha=1$ and $\alpha=0$.
\end{proof}

At passive discovery, the marginal index satisfies
\[
(-\Psi_u)\bigl[u_{\theta_q}(0,0)-u_{\theta_p}(0,0)\bigr]
=\mu(1-\mu)[M(\overline x_H)-M(\overline x_L)]\mathcal H,
\]
with $\Psi_u$ evaluated at $A$. The factor multiplying $\mathcal H$ is positive. Thus $\mathcal H>0$ is equivalent to $u_{\theta_q}(0,0)>u_{\theta_p}(0,0)$, while $\mathcal H<0$ is equivalent to the reverse inequality. Equivalently, the price-minus-quality comparison at $A$ is
\begin{equation}
\begin{aligned}
(-\Psi_u)[u_{\theta_p}(0,0)-u_{\theta_q}(0,0)]
={}&
\frac{\mu\barF(x_H)}{A_H}
+\frac{(1-\mu)\barF(x_L)}{A_L}\\
&-\mu(1-\mu)[\Delta v+p_H-p_L][M(x_H)-M(x_L)].
\end{aligned}
\label{eq:passive-composition-comparison}
\end{equation}
All prices, thresholds, and $\Psi_u$ in this expression are evaluated at passive discovery.

\subsection{Nonemptiness of the High-Temperature Boundary Regions}
\label{app:high-noise-examples}

\begin{proof}[Verification of the high-temperature examples]
For
\[
  F(x)=1-(1-x)^3,
  \qquad x\in[0,1],
\]
the survival function, hazard rate, Mills ratio, and tail integral are
\[
  \barF(x)=(1-x)^3,
  \qquad
  \lambda(x)=\frac3{1-x},
  \qquad
  \frac1{\lambda(x)}=\frac{1-x}{3},
  \qquad
  M(x)=\frac{(1-x)^4}{4}.
\]
Moreover,
\[
  \overline A(x)=\frac{12}{(1-x)^2}.
\]
Thus both maintained hazard and Mills-ratio assumptions hold. At zero score
intensity, $\overline P(x)=(1-x)/3$ and
$\overline h(x)=(4x-1)/3$.

\emph{The positive-index region.} Set
\[
  \mu=\frac12,
  \qquad
  \Delta v=\frac25,
  \qquad
  s=\frac{1377}{80000},
  \qquad
  \overline x_H=\frac25,
  \qquad
  \overline x_L=\frac7{10}.
\]
The limiting compatibility and reservation equations hold:
\[
  \overline h(\overline x_L)-\overline h(\overline x_H)
  =\frac25=\Delta v,
  \qquad
  \frac12M(\overline x_H)+\frac12M(\overline x_L)
  =\frac{1377}{80000}=s.
\]
\[
  \mathcal H
  =\frac45-\frac3{10}-\frac{32}{75}-\frac1{75}
  =\frac3{50}>0.
\]
Finally,
\[
  x^s=1-\left(\frac{1377}{20000}\right)^{1/4}\simeq0.488,
\]
so $\Delta v<x^s<1-\Delta v$. The example therefore satisfies the
bounded-support interior restriction.

\emph{The negative-index region.} Set
\[
  \mu=\frac12,
  \qquad
  \Delta v=\frac13,
  \qquad
  s=\frac{97}{2048},
  \qquad
  \overline x_H=\frac14,
  \qquad
  \overline x_L=\frac12.
\]
The limiting compatibility and reservation equations hold:
\[
  \overline h(\overline x_L)-\overline h(\overline x_H)
  =\frac13=\Delta v,
  \qquad
  \frac12M(\overline x_H)+\frac12M(\overline x_L)
  =\frac{97}{2048}=s.
\]
The components of the high-temperature index are
\[
  2\Delta v-(\overline x_L-\overline x_H)=\frac5{12},
  \qquad
  \frac{\barF(\overline x_H)}
  {\overline A(\overline x_H)[M(\overline x_H)-s]}
  =\frac{81}{130},
  \qquad
  \frac{\barF(\overline x_L)}
  {\overline A(\overline x_L)[s-M(\overline x_L)]}
  =\frac{16}{195}.
\]
Therefore,
\[
  \mathcal H
  =\frac5{12}-\frac{81}{130}-\frac{16}{195}
  =-\frac{15}{52}<0.
\]
Finally,
\[
  x^s=1-\left(\frac{97}{512}\right)^{1/4}\simeq0.3403,
  \qquad
  \frac13<x^s<\frac23,
\]
so $\Delta v<x^s<1-\Delta v$. The example therefore satisfies the
bounded-support interior restriction.
\end{proof}

\subsection{The Low-Temperature Optimum}\label{app:proof-low-noise}

\begin{proposition}[Unique Low-Temperature Optimum]
\label{prop:low-noise}
Suppose Assumptions~\ref{ass:regularity} and~\ref{ass:mills} hold.
There exists $\sigma_0>0$ such that, whenever $0<\sigma<\sigma_0$, consumer surplus has a unique maximizer $\alpha^*(\sigma)\in(0,1)$.
Let $\rho^*(\sigma)$, $p_j^*(\sigma)$, and $x_j^*(\sigma)$ denote the induced exposure, prices, and thresholds. 
As $\sigma\downarrow0$, the following limits characterize the optimal design and its induced equilibrium:
\begin{enumerate}[label=(\roman*),leftmargin=*,itemsep=0.35em]
  \item \emph{Weight and exposure.}
  The raw quality weight vanishes, but its effective intensity diverges and recommendations concentrate on high quality:
  $$
    \alpha^*(\sigma)\to0,
    \qquad
    \frac{\alpha^*(\sigma)}{\sigma}\to\infty,
    \qquad
    \rho^*(\sigma)\to1.
  $$

  \item \emph{Prices and thresholds.}
  Both types charge the same vanishing price to first order, while their limiting acceptance thresholds remain separated by the quality gap:
  \begin{align}
    \frac{p_j^*(\sigma)}{\sigma}&\to1,
    \qquad
    p_H^*(\sigma)-p_L^*(\sigma)=O(\sigma^2),
    \label{eq:low-noise-price-limits}\\
    x_H^*(\sigma)&\to x^s,
    \qquad
    x_L^*(\sigma)\to x^s+\Delta v.
    \label{eq:low-noise-threshold-limits}
  \end{align}

  \item \emph{Residual low-quality exposure.}
  The low-quality exposure share vanishes at the quadratic rate:
  $$
    \frac{1-\rho^*(\sigma)}{\sigma^2}
    \longrightarrow
    \frac{\barF(x^s)}
    {\Delta v[M(x^s)-M(x^s+\Delta v)]}.
  $$
\end{enumerate}
\end{proposition}

\begin{proof}[Proof of Proposition~\ref{prop:low-noise}]
The proof has seven steps. Steps~1--4 establish existence of an interior
optimum. Steps~5--6 characterize every solution to $C_q=C_p$ as temperature
tends to zero and show that each solution is a strict downward crossing. Step~7
then proves uniqueness and derives the stated limits.

\emph{Step 1: A common compact domain.}
Proposition~\ref{prop:uniqueness} gives a unique continuation equilibrium for
every $(\alpha,\sigma)$. Proposition~\ref{prop:ordering} first establishes
pointwise interiority:
\[
  0<x_H<x^s<x_L<1.
\]
Its threshold-gap bound,
\[
  0<x_L-x_H\le\Delta v,
\]
then strengthens this result to a common compact domain that is uniform in
$(\alpha,\sigma)$. Indeed,
\[
  x_H=x_L-(x_L-x_H)>x^s-\Delta v
\]
and
\[
  x_L=x_H+(x_L-x_H)<x^s+\Delta v.
\]
Hence
\[
  x^s-\Delta v<x_H<x^s<x_L<x^s+\Delta v,
\]
so both equilibrium thresholds lie in the common compact interval
\[
  K\equiv[x^s-\Delta v,x^s+\Delta v].
\]
Condition~\eqref{eq:xs-interiority} gives $\Delta v<x^s<1-\Delta v$, so
$K\subset(0,1)$. Thus both thresholds remain in the same compact interval,
independently of $(\alpha,\sigma)$. In particular, $M$, $\barF$, $\lambda$,
$\lambda'$, and $\lambda''$ are uniformly bounded on the relevant domain,
and every sequence of equilibrium threshold pairs has a convergent
subsequence.

\emph{Step 2: $C_q-C_p$ is positive at $\alpha=0$.}
We first determine the limiting exposure and thresholds, and then compare
$C_q$ with $C_p$. Pure price ranking gives $\theta_q=0$ and
$\theta_p=1/\sigma$. The pricing equation becomes
\[
  p_j=\frac{\sigma}{1+\sigma\lambda(x_j)},
\]
so
\begin{equation}
\begin{aligned}
  0\le p_H-p_L
  &=\frac{\sigma^2[\lambda(x_L)-\lambda(x_H)]}
  {[1+\sigma\lambda(x_H)][1+\sigma\lambda(x_L)]}
  =O(\sigma^2),
\end{aligned}
\label{eq:low_noise_price_gap_alpha_zero}
\end{equation}
uniformly as $\sigma\downarrow0$. The logarithmic exposure equation and the
threshold identity therefore give
\[
  \log\frac{\rho}{1-\rho}-\log\frac{\mu}{1-\mu}
  =-\frac{p_H-p_L}{\sigma}\longrightarrow0,
  \qquad
  x_L-x_H=\Delta v-(p_H-p_L)\longrightarrow\Delta v.
\]
Thus $\rho\to\mu$.

We next identify the limiting thresholds. Let $\underline x$ be the unique
solution to
\begin{equation}
  \mu M(\underline x)+(1-\mu)M(\underline x+\Delta v)=s.
  \label{eq:low_noise_alpha_zero_threshold_limit}
\end{equation}
Existence follows because the left-hand side is continuous and crosses $s$;
uniqueness follows because it is strictly decreasing wherever it is positive.
Indeed, at $\underline x=x^s-\Delta v$ it is strictly above $s$, whereas at
$\underline x=x^s$ it is strictly below $s$. For any sequence
$\sigma_n\downarrow0$, compactness gives a convergent subsequence of
$(x_H,x_L)$. The limits $\rho\to\mu$ and
$x_L-x_H\to\Delta v$, together with the reservation equation, imply that
every such subsequential limit solves
\eqref{eq:low_noise_alpha_zero_threshold_limit}. Uniqueness therefore forces
the same limit for every subsequence, and hence
\[
  (x_H,x_L)\longrightarrow(\underline x,\underline x+\Delta v).
\]
Equation~\eqref{eq:Cq} now yields
\begin{equation}
  \left.C_q\right|_{\alpha=0}
  \longrightarrow
  \mu(1-\mu)\Delta v
  [M(\underline x)-M(\underline x+\Delta v)]>0.
  \label{eq:low_noise_Cq_alpha_zero_limit}
\end{equation}

Thus the quality-guidance value has a strictly positive limit. It remains to
show that the forgone price-discipline value vanishes. Recalling
\eqref{eq:A}, at $\alpha=0$ we have
\[
  A_j
  =\left[\lambda(x_j)+\frac1\sigma\right]^2+\lambda'(x_j)
  \ge\left[\lambda(x_j)+\frac1\sigma\right]^2
  \ge\frac1{\sigma^2},
\]
where the inequalities use $\lambda'(x_j)\ge0$ and $\lambda(x_j)\ge0$.
Hence $A_j^{-1}\le\sigma^2$. Combining this bound with
\eqref{eq:low_noise_price_gap_alpha_zero} and
\eqref{eq:rho-price-intensity} gives
\[
\left|
  \left.\frac{\partial\rho}{\partial\theta_p}\right|_u
\right|
\le
\rho(1-\rho)
\left[
  (p_H-p_L)+\frac1\sigma\left(\frac1{A_H}+\frac1{A_L}\right)
\right]
=O(\sigma).
\]
For the two direct price-response terms in \eqref{eq:Cp},
$0\le\barF(x_j)\le1$ and $A_j^{-1}\le\sigma^2$ imply
\[
\begin{aligned}
0
&\le
\rho\frac{\barF(x_H)}{A_H}
+(1-\rho)\frac{\barF(x_L)}{A_L} \\
&\le \rho\sigma^2+(1-\rho)\sigma^2
=\sigma^2.
\end{aligned}
\]
Separately, continuity of $M$ on the compact set $K$ implies that
$M(x_H)-M(x_L)$ is uniformly bounded. Hence the exposure-composition term is
$O(\sigma)$, the two direct terms are $O(\sigma^2)$, and therefore
\[
  \left.C_p\right|_{\alpha=0}=O(\sigma)\longrightarrow0,
\]
and \eqref{eq:low_noise_Cq_alpha_zero_limit} implies
\begin{equation}
  \lim_{\sigma\downarrow0}
  \left.(C_q-C_p)\right|_{\alpha=0}>0.
  \label{eq:low_noise_index_alpha_zero_limit}
\end{equation}

\emph{Step 3: $C_q-C_p$ is negative at $\alpha=1$.}
At this endpoint, we show that $C_q$ vanishes while $C_p$ converges to a
strictly positive limit. Pure quality ranking gives $\theta_p=0$ and
\[
  \rho=\frac{\mu\exp\{\Delta v/\sigma\}}
  {\mu\exp\{\Delta v/\sigma\}+1-\mu}
  \longrightarrow1.
\]
The reservation equation can be rearranged as
\[
  M(x_H)-s=(1-\rho)[M(x_H)-M(x_L)]\longrightarrow0.
\]
Strict monotonicity of $M$ on $K$ therefore gives $x_H\to x^s$.
Consequently,
\[
  \left.C_q\right|_{\alpha=1}
  =\rho(1-\rho)\Delta v[M(x_H)-M(x_L)]
  \longrightarrow0.
\]
At $\theta_p=0$, equation~\eqref{eq:Cp} becomes
\[
\begin{aligned}
  \left.C_p\right|_{\alpha=1}
  ={}&-\rho(1-\rho)(p_H-p_L)[M(x_H)-M(x_L)]\\
  &+\rho\frac{\barF(x_H)}{\lambda(x_H)^2+\lambda'(x_H)}
  +(1-\rho)\frac{\barF(x_L)}{\lambda(x_L)^2+\lambda'(x_L)}.
\end{aligned}
\]
The ratio
$\barF(x)/[\lambda(x)^2+\lambda'(x)]$ is uniformly bounded on $K$, because
$K\subset(0,1)$ and $\lambda$ is bounded away from zero there. The first term
in $C_p$ vanishes because $\rho(1-\rho)\to0$, $0\le (p_H-p_L)<\Delta v$, and the
search-value gap is bounded. The third term also vanishes: its ratio is
uniformly bounded, while $1-\rho\to0$. The second term converges to
\[
  \frac{\barF(x^s)}{\lambda(x^s)^2+\lambda'(x^s)}>0.
\]
Therefore,
\begin{equation}
  \lim_{\sigma\downarrow0}
  \left.(C_q-C_p)\right|_{\alpha=1}<0.
  \label{eq:low_noise_index_alpha_one_limit}
\end{equation}

\emph{Step 4: Existence of an interior optimum.}
The endpoint signs in Steps~2--3, together with
\eqref{eq:CS-alpha}, imply that neither endpoint
maximizes consumer surplus when $\sigma>0$ is sufficiently small. Consumer
surplus is continuous on the compact interval $[0,1]$, so it has a global
maximizer. Every such maximizer is interior and therefore satisfies
$C_q=C_p$.

\emph{Step 5: Limiting behavior of solutions to $C_q=C_p$.}
Consider any sequence $\sigma_n\downarrow0$. For all sufficiently large $n$,
Step~4 guarantees an interior optimum and hence at least one solution to the
first-order condition $C_q=C_p$. For each such $n$, choose any solution
$\alpha_n\in(0,1)$. We first show that $\alpha_n\to0$, then derive the
associated price expansions, and finally identify the limiting exposure and
thresholds.

Suppose instead that, along a subsequence, $\alpha_n\ge\varepsilon>0$.
Because $p_{L,n}\ge0$, the pricing equation \eqref{eq:pricing}
gives
\[
  \frac{1-\alpha_n}{\sigma_n}(p_{H,n}-p_{L,n})
  \le
  \frac{1-\alpha_n}{\sigma_n}p_{H,n}
  =
  \frac{(1-\alpha_n)/\sigma_n}
  {\lambda(x_{H,n})+(1-\alpha_n)/\sigma_n}
  <1.
\]
The logarithmic exposure equation therefore implies
\[
  \log\frac{\rho_n}{1-\rho_n}
  \ge
  \log\frac{\mu}{1-\mu}
  +\frac{\varepsilon\Delta v}{\sigma_n}-1.
\]
Exponentiating the preceding inequality and taking reciprocals gives
\[
  \frac{1-\rho_n}{\rho_n}
  \le
  \frac{1-\mu}{\mu}
  \exp\left\{1-\frac{\varepsilon\Delta v}{\sigma_n}\right\}.
\]
Since $0<\rho_n<1$,
\[
  \rho_n(1-\rho_n)
  \le1-\rho_n
  \le\frac{1-\rho_n}{\rho_n}.
\]
Combining the last two displays and dividing by $\sigma_n^2$ gives
\[
0\le
  \frac{\rho_n(1-\rho_n)}{\sigma_n^2}
\le
  \frac{1-\mu}{\mu}e
  \frac{\exp\{-\varepsilon\Delta v/\sigma_n\}}{\sigma_n^2}.
\]
Set $t_n=1/\sigma_n$. Then the last ratio equals
$t_n^2e^{-\varepsilon\Delta v t_n}$. Its logarithm is
\[
  2\log t_n-\varepsilon\Delta v t_n\longrightarrow-\infty,
\]
because $\log t_n/t_n\to0$. Hence the ratio, and therefore
$\rho_n(1-\rho_n)/\sigma_n^2$, converges to zero. Thus, if $\alpha_n$ were
bounded away from zero, the exposure-composition term in
\eqref{eq:design-index} would be too small. We now show that the
stationary equation requires this term to be at least of order $\sigma_n^2$.

Let $L=\max_{x\in K}\lambda(x)$ and
$L'=\max_{x\in K}\lambda'(x)$, which are finite because $K$ is compact.
Since $\sigma_n\downarrow0$, we may take $n$ large enough that
$\sigma_n\le1$. Then $(1-\alpha_n)/\sigma_n\le1/\sigma_n$ and
\[
\begin{aligned}
  A_{j,n}
  &=\left[\lambda(x_{j,n})+\frac{1-\alpha_n}{\sigma_n}\right]^2
    +\lambda'(x_{j,n})\\
  &\le\left(L+\frac1{\sigma_n}\right)^2+L'\\
  &\le\frac{(L+1)^2+L'}{\sigma_n^2}.
\end{aligned}
\]
Since $A_{j,n}>0$, taking reciprocals yields
\[
  A_{j,n}^{-1}\ge
  \frac{\sigma_n^2}{(L+1)^2+L'}.
\]
Because $\barF$ is bounded away from zero on $K$, there is a constant $c>0$,
independent of $n$, such that
\[
  \rho_n\frac{\barF(x_{H,n})}{A_{H,n}}
  +(1-\rho_n)\frac{\barF(x_{L,n})}{A_{L,n}}
  \ge c\sigma_n^2.
\]
At a solution to $C_q=C_p$, equation \eqref{eq:design-index}
equates the positive exposure-reallocation term with the direct price-response
term. The preceding lower bound therefore requires the exposure-reallocation
term to be at least $c\sigma_n^2$. On the other hand, $A_{H,n}\le A_{L,n}$
and $0\le p_{H,n}-p_{L,n}<\Delta v$, so
\[
\begin{aligned}
0
&<\Delta v+p_{H,n}-p_{L,n}
-\frac{1-\alpha_n}{\sigma_n}
 \left(\frac1{A_{H,n}}-\frac1{A_{L,n}}\right)\\
&<2\Delta v.
\end{aligned}
\]
The remaining factor $M(x_{H,n})-M(x_{L,n})$ is uniformly bounded because
both thresholds lie in $K$. Together with
$\rho_n(1-\rho_n)=o(\sigma_n^2)$, the preceding upper bounds imply that the
exposure-reallocation term is $o(\sigma_n^2)$. It cannot simultaneously be at
least $c\sigma_n^2$, a contradiction. Therefore $\alpha_n\to0$.

We next derive the price and pass-through expansions implied by this limit.
Because
\[
  \frac{(1-\alpha_n)/\sigma_n}{1/\sigma_n}
  =1-\alpha_n\longrightarrow1,
\]
we have $(1-\alpha_n)/\sigma_n\sim1/\sigma_n$. Uniformly on $K$, the pricing
equation and the definition of $A_j$ then give
\begin{equation}
  \frac{p_{j,n}}{\sigma_n}\to1,
  \qquad
  \frac1{\sigma_n^2A_{j,n}}\to1,
  \qquad
  p_{H,n}-p_{L,n}=O(\sigma_n^2).
  \label{eq:low_noise_stationary_price_expansions}
\end{equation}
Also, boundedness of $\lambda$ and $\lambda'$ on $K$ gives
\[
\begin{aligned}
  A_{L,n}-A_{H,n}
  ={}&[\lambda(x_{L,n})-\lambda(x_{H,n})]
  \left[
    \frac{2(1-\alpha_n)}{\sigma_n}
    +\lambda(x_{L,n})+\lambda(x_{H,n})
  \right]\\
  &+\lambda'(x_{L,n})-\lambda'(x_{H,n})
  =O(\sigma_n^{-1}).
\end{aligned}
\]
Moreover, the preceding limits imply
$\sigma_n^4A_{H,n}A_{L,n}\to1$. It follows that
\[
  \frac1{A_{H,n}}-\frac1{A_{L,n}}
  =\frac{A_{L,n}-A_{H,n}}{A_{H,n}A_{L,n}}
  =O(\sigma_n^3).
\]
Thus the bracket multiplying $\rho_n(1-\rho_n)$ in
\eqref{eq:design-index} converges to $\Delta v$. The threshold
identity gives
\[
  x_{L,n}-x_{H,n}\to\Delta v,
\]
and therefore
\[
  M(x_{H,n})-M(x_{L,n})
  =\int_{x_{H,n}}^{x_{L,n}}\barF(t)\,\mathrm dt
\]
is bounded away from zero and uniformly bounded above. At $C_q=C_p$,
equation~\eqref{eq:design-index} can be rearranged as
\[
\rho_n(1-\rho_n)
=
\frac{
\displaystyle
\rho_n\frac{\barF(x_{H,n})}{A_{H,n}}
+(1-\rho_n)\frac{\barF(x_{L,n})}{A_{L,n}}
}{
\displaystyle
\left[
\Delta v+p_{H,n}-p_{L,n}
-\frac{1-\alpha_n}{\sigma_n}
 \left(\frac1{A_{H,n}}-\frac1{A_{L,n}}\right)
\right]
[M(x_{H,n})-M(x_{L,n})]
}.
\]
Because $1/(\sigma_n^2A_{j,n})\to1$ and $\barF$ is bounded above and away
from zero on $K$, the numerator is bounded above and below by positive
constant multiples of $\sigma_n^2$. The two factors in the denominator are
also bounded above and away from zero: the first converges to
$\Delta v>0$, and the second has the bounds established above. Hence there
exist constants $c_1,c_2>0$, independent of $n$, such that, for all
sufficiently large $n$,
\[
  c_1\sigma_n^2
  \le\rho_n(1-\rho_n)
  \le c_2\sigma_n^2.
\]
These bounds imply $\rho_n(1-\rho_n)\to0$. The same pricing bound used above,
now requiring only $\alpha_n\ge0$, gives the bound on the logarithmic exposure ratio
\[
  \log\frac{\rho_n}{1-\rho_n}
  \ge\log\frac{\mu}{1-\mu}-1
\]
and therefore places $\rho_n$ uniformly away from zero. Since
$\rho_n(1-\rho_n)\to0$, it follows that $1-\rho_n\to0$ and hence
$\rho_n\to1$. The reservation equation \eqref{eq:reservation}
then gives
\[
  s=\rho_nM(x_{H,n})+(1-\rho_n)M(x_{L,n}).
\]
Because $M$ is bounded on $K$ and $1-\rho_n\to0$, it follows that
$M(x_{H,n})\to s=M(x^s)$. Strict monotonicity of $M$ on $K$ therefore gives
$x_{H,n}\to x^s$. Because
$x_{L,n}-x_{H,n}\longrightarrow\Delta v$,
$x_{L,n}\to x^s+\Delta v$.

Return to the rearranged stationary condition above and divide it by
$\sigma_n^2$. The numerator divided by $\sigma_n^2$ converges to
$\barF(x^s)$, while the denominator converges to
$\Delta v[M(x^s)-M(x^s+\Delta v)]$. Therefore,
\begin{equation}
  \frac{\rho_n(1-\rho_n)}{\sigma_n^2}
  \longrightarrow
  \frac{\barF(x^s)}
  {\Delta v[M(x^s)-M(x^s+\Delta v)]}.
  \label{eq:low_noise_stationary_exposure_limit}
\end{equation}
Since $\rho_n\to1$, the same limit holds for
$(1-\rho_n)/\sigma_n^2$. Because both $\sigma_n\downarrow0$ and the
associated selection of solutions $\alpha_n$ were arbitrary, these
conclusions hold for every sequence $(\sigma_n,\alpha_n)$ satisfying
$C_q=C_p$.

\emph{Step 6: Every solution to $C_q=C_p$ is a strict downward crossing.}
Continue with the arbitrary sequence of solutions from Step~5, suppressing
its index. All orders below are evaluated along this sequence, and all partial
derivatives hold $u$ fixed. We first collect the derivative bounds needed
below and then identify the leading term in the derivative of $C_q-C_p$.
Step~5 gives
\[
  \rho(1-\rho)=O(\sigma^2),
  \qquad
  1-\rho=O(\sigma^2),
  \qquad
  \theta_p=O(\sigma^{-1}),
  \qquad
  A_j^{-1}=O(\sigma^2).
\]
Equation~\eqref{eq:price-discipline-direct},
$\partial\theta_p/\partial\alpha=-1/\sigma$, and the threshold identity
$x_j=u+p_j-v_j$ give
\[
  \left.\frac{\partial p_j}{\partial\alpha}\right|_u
  =\left.\frac{\partial x_j}{\partial\alpha}\right|_u
  =\frac1{\sigma A_j}
\]
while the recommendation equation gives
\[
  \left.\frac{\partial\rho}{\partial\alpha}\right|_u
  =\frac{\rho(1-\rho)}\sigma
  \left[
    \Delta v+p_H-p_L
    -\theta_p\left(\frac1{A_H}-\frac1{A_L}\right)
  \right].
\]
The expression in square brackets converges to $\Delta v$ and is therefore
$O(1)$. Hence
\[
  \left.\frac{\partial\rho}{\partial\alpha}\right|_u
  =\frac{O(\sigma^2)}\sigma O(1)
  =O(\sigma).
\]
Since $A_j=[\lambda(x_j)+\theta_p]^2+\lambda'(x_j)$,
$\left.\partial x_j/\partial\alpha\right|_u=1/(\sigma A_j)$, and
$\partial\theta_p/\partial\alpha=-1/\sigma$, the chain rule gives
\[
  \left.\frac{\partial A_j}{\partial\alpha}\right|_u
  =2[\lambda(x_j)+\theta_p]
  \left[
    \frac{\lambda'(x_j)}{\sigma A_j}-\frac1\sigma
  \right]
  +\frac{\lambda''(x_j)}{\sigma A_j}.
\]
Because $\lambda$, $\lambda'$, and $\lambda''$ are bounded on $K$,
\[
  \lambda(x_j)+\theta_p=O(\sigma^{-1}),
  \qquad
  \frac{\lambda'(x_j)}{\sigma A_j}=O(\sigma),
  \qquad
  \frac{\lambda''(x_j)}{\sigma A_j}=O(\sigma).
\]
The expression in square brackets in the preceding derivative is therefore
$O(\sigma^{-1})$. Its product with $\lambda(x_j)+\theta_p$ is
$O(\sigma^{-2})$, while the final term is only $O(\sigma)$. Hence
\[
  \left.\frac{\partial A_j}{\partial\alpha}\right|_u
  =O(\sigma^{-2}).
\]
Together with $A_j^{-1}=O(\sigma^2)$, the reciprocal rule gives
\[
  \left.\frac{\partial A_j^{-1}}{\partial\alpha}\right|_u
  =-A_j^{-2}
  \left.\frac{\partial A_j}{\partial\alpha}\right|_u
  =O(\sigma^4)O(\sigma^{-2})
  =O(\sigma^2).
\]
Moreover, $\barF'(x)=-f(x)=-\lambda(x)\barF(x)$ and
$\left.\partial x_j/\partial\alpha\right|_u=1/(\sigma A_j)$. Hence
\[
\begin{aligned}
  \left.\frac{\partial}{\partial\alpha}
  \frac{\barF(x_j)}{A_j}\right|_u
  ={}&-\frac{\lambda(x_j)\barF(x_j)}{\sigma A_j^2}
  +\barF(x_j)
  \left.\frac{\partial A_j^{-1}}{\partial\alpha}\right|_u\\
  ={}&O(\sigma^3)+O(\sigma^2)
  =O(\sigma^2),
\end{aligned}
\]
where boundedness of $\lambda$ and $\barF$ on $K$ is used in the last line.

Before comparing orders, differentiate \eqref{eq:design-index} term
by term:
\begin{align*}
\left.\frac{\partial(C_q-C_p)}{\partial\alpha}\right|_u
={}&
\left.\frac{\partial[\rho(1-\rho)]}{\partial\alpha}\right|_u
\left[
\Delta v+p_H-p_L
-\theta_p\left(\frac1{A_H}-\frac1{A_L}\right)
\right]
[M(x_H)-M(x_L)]\\
&+\rho(1-\rho)
\left.\frac{\partial}{\partial\alpha}
\left[
\Delta v+p_H-p_L
-\theta_p\left(\frac1{A_H}-\frac1{A_L}\right)
\right]\right|_u
[M(x_H)-M(x_L)]\\
&+\rho(1-\rho)
\left[
\Delta v+p_H-p_L
-\theta_p\left(\frac1{A_H}-\frac1{A_L}\right)
\right]
\left.\frac{\partial[M(x_H)-M(x_L)]}{\partial\alpha}\right|_u\\
&-\left.\frac{\partial\rho}{\partial\alpha}\right|_u
\left[
\frac{\barF(x_H)}{A_H}
-\frac{\barF(x_L)}{A_L}
\right]\\
&-\rho
\left.\frac{\partial}{\partial\alpha}
\frac{\barF(x_H)}{A_H}\right|_u
-(1-\rho)
\left.\frac{\partial}{\partial\alpha}
\frac{\barF(x_L)}{A_L}\right|_u.
\end{align*}
We next determine the order of each line. First,
\[
  \left.\frac{\partial(p_H-p_L)}{\partial\alpha}\right|_u
  =\frac1\sigma
  \left(\frac1{A_H}-\frac1{A_L}\right)
  =O(\sigma^2),
\]
and the preceding reciprocal-derivative bound gives
\[
  \left.\frac{\partial}{\partial\alpha}
  \left(\frac1{A_H}-\frac1{A_L}\right)\right|_u
  =O(\sigma^2).
\]
Since $\partial\theta_p/\partial\alpha=-1/\sigma$,
$\theta_p=O(\sigma^{-1})$, and
$A_H^{-1}-A_L^{-1}=O(\sigma^3)$, it follows that
\begin{align*}
&\left.\frac{\partial}{\partial\alpha}
\left[
\Delta v+p_H-p_L
-\theta_p\left(\frac1{A_H}-\frac1{A_L}\right)
\right]\right|_u\\
&\qquad=
\frac2\sigma\left(\frac1{A_H}-\frac1{A_L}\right)
-\theta_p
\left.\frac{\partial}{\partial\alpha}
\left(\frac1{A_H}-\frac1{A_L}\right)\right|_u
=O(\sigma).
\end{align*}
Moreover,
\[
\begin{aligned}
&\left.\frac{\partial}{\partial\alpha}
[M(x_H)-M(x_L)]\right|_u\\
&\qquad=
-\frac{\barF(x_H)}{\sigma A_H}
+\frac{\barF(x_L)}{\sigma A_L}
=O(\sigma).
\end{aligned}
\]
Finally, using
$\left.\partial\rho/\partial\alpha\right|_u=O(\sigma)$ and the derivative
bounds above,
\begin{align*}
&\left.\frac{\partial}{\partial\alpha}
\left[
\rho\frac{\barF(x_H)}{A_H}
+(1-\rho)\frac{\barF(x_L)}{A_L}
\right]\right|_u\\
&\quad=
\left.\frac{\partial\rho}{\partial\alpha}\right|_u
\left[
\frac{\barF(x_H)}{A_H}
-\frac{\barF(x_L)}{A_L}
\right]\\
&\qquad+\rho
\left.\frac{\partial}{\partial\alpha}
\frac{\barF(x_H)}{A_H}\right|_u
+(1-\rho)
\left.\frac{\partial}{\partial\alpha}
\frac{\barF(x_L)}{A_L}\right|_u
=O(\sigma^2).
\end{align*}
In this expansion, the two terms multiplied by $\rho(1-\rho)$ are
$O(\sigma^3)$. The exposure-share derivative in the direct price-response
term is also $O(\sigma^3)$. The high-quality direct derivative is
$O(\sigma^2)$, whereas the low-quality direct derivative is $O(\sigma^4)$.
Thus all terms except the first sum to $O(\sigma^2)$.

The first term is the only one that can contribute at order $\sigma$; it comes
from differentiating $\rho(1-\rho)$. Indeed,
\[
  \left.\frac{\partial[\rho(1-\rho)]}{\partial\alpha}\right|_u
  =\frac{\rho(1-\rho)(1-2\rho)}\sigma
  \left[
    \Delta v+p_H-p_L
    -\theta_p\left(\frac1{A_H}-\frac1{A_L}\right)
  \right].
\]
Hence, along this arbitrary sequence of solutions to $C_q=C_p$,
\begin{align}
  \left.\frac{\partial(C_q-C_p)}{\partial\alpha}\right|_u
  ={}&
  \frac{\rho(1-\rho)(1-2\rho)}\sigma
  \left[
    \Delta v+p_H-p_L
    -\theta_p\left(\frac1{A_H}-\frac1{A_L}\right)
  \right]^2\notag\\
  &\qquad\times[M(x_H)-M(x_L)]+O(\sigma^2).
  \label{eq:low_noise_stationary_index_derivative}
\end{align}
Dividing \eqref{eq:low_noise_stationary_index_derivative} by $\sigma$ gives
\begin{align*}
  \frac1\sigma
  \left.\frac{\partial(C_q-C_p)}{\partial\alpha}\right|_u
  ={}&
  \frac{\rho(1-\rho)}{\sigma^2}(1-2\rho)
  \left[
    \Delta v+p_H-p_L
    -\theta_p\left(\frac1{A_H}-\frac1{A_L}\right)
  \right]^2\\
  &\qquad\times[M(x_H)-M(x_L)]+O(\sigma).
\end{align*}
Along the sequence considered in Step~5,
\[
  \frac{\rho(1-\rho)}{\sigma^2}
  \longrightarrow
  \frac{\barF(x^s)}
  {\Delta v[M(x^s)-M(x^s+\Delta v)]},
  \qquad
  1-2\rho\longrightarrow-1,
\]
and
\[
  \Delta v+p_H-p_L
  -\theta_p\left(\frac1{A_H}-\frac1{A_L}\right)
  \longrightarrow\Delta v,
  \qquad
  M(x_H)-M(x_L)
  \longrightarrow M(x^s)-M(x^s+\Delta v).
\]
Substituting these limits and cancelling the common search-value difference
yields
\begin{align}
  \frac1\sigma
  \left.\frac{\partial(C_q-C_p)}{\partial\alpha}\right|_u
  &\longrightarrow
  \frac{\barF(x^s)}
  {\Delta v[M(x^s)-M(x^s+\Delta v)]}
  (-1)(\Delta v)^2
  [M(x^s)-M(x^s+\Delta v)]\notag\\
  &=-\Delta v\,\barF(x^s)<0.
  \label{eq:low_noise_stationary_downward_slope}
\end{align}
At a solution to $C_q=C_p$, \eqref{eq:weight-foc-chain-proof} and the
reservation equation give
\[
  \frac{\dif u}{\dif\alpha}
  =-\frac{C_q-C_p}{\sigma\Psi_u}=0.
\]
Thus the total equilibrium derivative of $C_q-C_p$ equals its fixed-$u$
partial derivative at such a solution. Because the sequence of solutions was
arbitrary, \eqref{eq:low_noise_stationary_downward_slope} rules out any
sequence of solutions with nonnegative equilibrium slopes as
$\sigma\downarrow0$. Hence every solution to $C_q=C_p$ has a negative slope
for all sufficiently small $\sigma$.

\emph{Step 7: Uniqueness, global optimality, and limiting behavior.}
Shrink $\sigma_0$, if necessary, so that the endpoint conclusions
from Steps~2--3 and the negative-slope property from Step~6 hold
simultaneously. Step~4 guarantees at least one solution to $C_q=C_p$; we now
show that it is unique.

First, there can be only finitely many solutions. Suppose instead that there
were infinitely many solutions. Choose a sequence of distinct roots
$\{\alpha_n\}$ of $C_q-C_p=0$. Compactness of $[0,1]$ gives a subsequence
converging to some $\bar\alpha\in[0,1]$. Continuity implies that
$C_q-C_p=0$ also at $\bar\alpha$. But the strictly negative derivative at
$\bar\alpha$ makes it an isolated root, contradicting the existence of
distinct roots converging to it. If there were at least two solutions, choose
two adjacent ones, $\alpha_1<\alpha_2$, with no solution between them. The
negative derivative at $\alpha_1$ implies that $C_q-C_p<0$ immediately to its
right, whereas the negative derivative at $\alpha_2$ implies that
$C_q-C_p>0$ immediately to its left. Continuity would then produce another
solution in $(\alpha_1,\alpha_2)$, contradicting adjacency. Hence
$C_q=C_p$ has exactly one solution, denoted $\alpha^*(\sigma)$.

The endpoint signs imply that $C_q-C_p$ is positive before this solution and
negative afterward. By \eqref{eq:CS-alpha}, consumer
surplus is strictly increasing before $\alpha^*(\sigma)$ and strictly
decreasing afterward, so $\alpha^*(\sigma)$ is its unique global maximizer.
Its second derivative is
\[
  \left.\frac{\dif^2u}{\dif\alpha^2}
  \right|_{\alpha=\alpha^*(\sigma)}
  =
  \frac{1}{\sigma(-\Psi_u)}
  \left.\frac{\dif(C_q-C_p)}{\dif\alpha}
  \right|_{\alpha=\alpha^*(\sigma)}<0,
\]
so the optimum is also regular.

Finally, take any sequence $\sigma_n\downarrow0$ and apply Step~5 to the
unique solution $\alpha^*(\sigma_n)$. Since the sequence was arbitrary, this
gives
\[
  \alpha^*(\sigma)\to0,
  \qquad
  \rho^*(\sigma)\to1,
  \qquad
  p_H-p_L=O(\sigma^2),
\]
where the price gap is evaluated at $\alpha^*(\sigma)$. Hence
$\log[\rho^*/(1-\rho^*)]\to\infty$. The logarithmic exposure identity can
be rearranged as
\[
  \frac{\alpha^*(\sigma)\Delta v}{\sigma}
  =
  \log\frac{\rho^*}{1-\rho^*}
  -\log\frac\mu{1-\mu}
  +\frac{(1-\alpha^*)(p_H-p_L)}\sigma.
\]
The final term is $O(\sigma)$ and therefore converges to zero. Consequently,
the right-hand side diverges to infinity. Since $\Delta v>0$, this proves
$\alpha^*(\sigma)/\sigma\to\infty$, completing the proof.
\end{proof}

\subsection{Low-Temperature Primitive Comparisons}\label{app:proof-low-noise-comparative-statics}

\begin{proposition}[Low-Temperature Primitive Comparisons]
\label{prop:low-noise-comparative-statics}
Under the conditions of Proposition~\ref{prop:low-noise}, write
$\alpha^*(\sigma;\Delta v,\mu,s)$ for the unique optimal weight. In each
comparison below, hold the other primitives fixed and suppose that both
configurations are admissible.
\begin{enumerate}[label=(\roman*),leftmargin=*,itemsep=0.3em]
  \item If $0<\Delta v_1<\Delta v_2$, then
  $\alpha^*(\sigma;\Delta v_2,\mu,s)
  <\alpha^*(\sigma;\Delta v_1,\mu,s)$ for all sufficiently small $\sigma$.

  \item If $0<\mu_1<\mu_2<1$, then
  $\alpha^*(\sigma;\Delta v,\mu_2,s)
  <\alpha^*(\sigma;\Delta v,\mu_1,s)$ for all sufficiently small $\sigma$.

  \item If $s_1<s_2$, increasing the search cost from $s_1$ to $s_2$ has a
  weakly positive leading-order effect on the optimal raw quality weight. If
  the hazard is strictly increasing on
  $[x^{s_2},x^{s_1}+\Delta v]$, then
  $\alpha^*(\sigma;\Delta v,\mu,s_2)
  >\alpha^*(\sigma;\Delta v,\mu,s_1)$ for all sufficiently small $\sigma$.
\end{enumerate}
\end{proposition}

\begin{proof}[Proof of Proposition~\ref{prop:low-noise-comparative-statics}]
At the unique optimum, Step~5 in the proof of
Proposition~\ref{prop:low-noise} gives
\[
  \frac{1-\rho^*(\sigma)}{\sigma^2}
  \longrightarrow
  \frac{\barF(x^s)}
  {\Delta v[M(x^s)-M(x^s+\Delta v)]},
\]
together with $\rho^*(\sigma)\to1$ and
$p_H^*(\sigma)-p_L^*(\sigma)=O(\sigma^2)$. Therefore,
\[
  \log\frac{\rho^*}{1-\rho^*}
  =2\log\frac1\sigma
  +\log
  \frac{\Delta v[M(x^s)-M(x^s+\Delta v)]}{\barF(x^s)}
  +o(1).
\]
The logarithmic exposure equation also gives
\[
  \log\frac{\rho^*}{1-\rho^*}
  =\log\frac\mu{1-\mu}
  +\frac{\alpha^*\Delta v}{\sigma}
  -\frac{(1-\alpha^*)(p_H^*-p_L^*)}{\sigma}.
\]
The final term is $O(\sigma)$. Comparing the last two displays and multiplying
by $\sigma/\Delta v$ yields
\begin{align}
  \alpha^*(\sigma;\Delta v,\mu,s)
  =\frac{\sigma}{\Delta v}
  \Bigg[&2\log\frac1\sigma
  +\log\frac{\Delta v[M(x^s)-M(x^s+\Delta v)]}{\barF(x^s)}
  -\log\frac{\mu}{1-\mu}\Bigg]
  +o(\sigma).
  \label{eq:alpha-expansion}
\end{align}

If $0<\Delta v_1<\Delta v_2$, applying the expansion to the two fixed
quality gaps and subtracting gives
\begin{equation}
  \frac{\alpha^*(\sigma;\Delta v_2,\mu,s)
       -\alpha^*(\sigma;\Delta v_1,\mu,s)}
       {\sigma\log(1/\sigma)}
  \longrightarrow
  2\left(\frac1{\Delta v_2}-\frac1{\Delta v_1}\right)<0.
  \label{eq:gap-comparison}
\end{equation}
If $0<\mu_1<\mu_2<1$, the same argument gives
\begin{equation}
  \frac{\alpha^*(\sigma;\Delta v,\mu_2,s)
       -\alpha^*(\sigma;\Delta v,\mu_1,s)}{\sigma}
  \longrightarrow
  -\frac1{\Delta v}
  \log\frac{\mu_2/(1-\mu_2)}{\mu_1/(1-\mu_1)}<0.
  \label{eq:mu-comparison}
\end{equation}

For two fixed admissible search costs $s_1<s_2$, let $M(x^{s_i})=s_i$.
Then $x^{s_2}<x^{s_1}$ because $M$ is strictly decreasing. Moreover,
\begin{align*}
  \frac{M(x)-M(x+\Delta v)}{\barF(x)}
  &=\int_0^{\Delta v}\frac{\barF(x+t)}{\barF(x)}\dif t\\
  &=\int_0^{\Delta v}
  \exp\left\{-\int_0^t\lambda(x+r)\dif r\right\}\dif t.
\end{align*}
Applying \eqref{eq:alpha-expansion} at $s_1$ and $s_2$ and
subtracting gives
\begin{equation}
  \frac{\alpha^*(\sigma;\Delta v,\mu,s_2)
       -\alpha^*(\sigma;\Delta v,\mu,s_1)}{\sigma}
  \longrightarrow
  \frac1{\Delta v}\log
  \frac{[M(x^{s_2})-M(x^{s_2}+\Delta v)]/\barF(x^{s_2})}
       {[M(x^{s_1})-M(x^{s_1}+\Delta v)]/\barF(x^{s_1})}
  \ge0.
  \label{eq:search-cost-comparison}
\end{equation}
It remains to sign the right-hand side. Because $\lambda$ is weakly
increasing, lowering $x$ weakly reduces
$\int_0^t\lambda(x+r)\dif r$ and increases
$\int_0^{\Delta v}\exp\{-\int_0^t\lambda(x+r)\dif r\}\dif t$.
Hence the ratio at $x^{s_2}$ is weakly larger than the ratio at $x^{s_1}$,
which proves the weak inequality in
\eqref{eq:search-cost-comparison}. If $\lambda$ is strictly
increasing on $[x^{s_2},x^{s_1}+\Delta v]$, the inequality between the two
ratios is strict. Therefore, for all sufficiently small $\sigma$,
\[
  \alpha^*(\sigma;\Delta v,\mu,s_2)
  >\alpha^*(\sigma;\Delta v,\mu,s_1).
\]
\end{proof}


\subsection{Further Low-Temperature Comparisons}
\label{app:proof-buyer-weight-sigma}

The next result sharpens Proposition~\ref{prop:low-noise} and expansion~\eqref{eq:alpha-expansion}. 
It gives a tighter remainder and the initial response of the optimal quality weight to temperature. 
It also gives the payoff expansions and derivative bounds along these consumer-optimal systems.
We use the notation $\logit t\equiv\log[t/(1-t)]$ for $t\in(0,1)$.

\begin{proposition}[Further low-temperature comparisons]
\label{prop:buyer-weight-sigma}
Under the conditions of Proposition~\ref{prop:low-noise}, the unique consumer-optimal weight has the following expansion as $\sigma\downarrow0$ and increases with $\sigma$ for all sufficiently small positive temperatures:
\begin{align}
\alpha^*(\sigma)
&=\frac{\sigma}{\Delta v}
\left[
2\log\frac1\sigma
+\log\!\left(\frac{\Delta v[M(x^s)-M(x^s+\Delta v)]}{\barF(x^s)}\right)
-\logit\mu
\right]
+O\!\left(\sigma^2\log\frac1\sigma\right),
\label{eq:buyer-weight-small-sigma}\\
\frac{\dif\alpha^*(\sigma)}{\dif\sigma}&>0.
\label{eq:buyer-weight-initial-rise}
\end{align}
In particular, $\alpha^*(\sigma)\to0$, while both $\alpha^*(\sigma)/\sigma$ and $(1-\alpha^*(\sigma))/\sigma$ diverge as $\sigma\downarrow0$.

Along these consumer-optimal systems, consumer surplus and industry profit satisfy
\begin{equation}
\begin{aligned}
u_\sigma(\alpha^*(\sigma))
&=U-\sigma+O\!\left(\sigma^2\log\frac1\sigma\right),\\
\Pi_\sigma(\alpha^*(\sigma))
&=\sigma+O\!\left(\sigma^2\log\frac1\sigma\right).
\end{aligned}
\label{eq:buyer-payoff-small-sigma}
\end{equation}
Their total derivatives with respect to temperature satisfy
\begin{equation}
\begin{aligned}
\frac{\dif}{\dif\sigma}\bigl[u_\sigma(\alpha^*(\sigma))\bigr]
&=-1+O\!\left(\sigma\log\frac1\sigma\right),\\
\frac{\dif}{\dif\sigma}\bigl[\Pi_\sigma(\alpha^*(\sigma))\bigr]
&=1+O\!\left(\sigma\log\frac1\sigma\right).
\end{aligned}
\label{eq:buyer-payoff-derivatives}
\end{equation}
Consequently, along the consumer-optimal systems, consumer surplus strictly decreases and industry profit strictly increases with temperature for all sufficiently small positive $\sigma$.
\end{proposition}

These conclusions also apply to consumer-optimal systems under a sufficiently small temperature floor: set $\sigma=\underline{\sigma}$ and use $u^*(\underline{\sigma})=u_{\underline{\sigma}}(\alpha^*(\underline{\sigma}))$, since every consumer optimum operates at the floor.

Approaching the best consumer payoff requires both efficient discovery and vanishing markups. These requirements do not require comparable weights on quality and price. Quality guidance enters the ratio of high-quality to low-quality inspections through an exponential term, whereas strong price discipline reduces prices at an algebraic rate. The optimum therefore assigns a vanishing share of a growing response budget to quality while retaining an unbounded quality coefficient. In particular,
\[
\frac{\alpha^*(\sigma)}{\sigma}
=\frac2{\Delta v}\log\frac1\sigma+O(1),
\qquad
\frac{1-\alpha^*(\sigma)}{\sigma}\sim\frac1\sigma.
\]
As temperature initially rises, the quality share increases even though both absolute response coefficients decline. 

\begin{proof}[Proof of Proposition~\ref{prop:buyer-weight-sigma}]
\textit{Step 1: Use the established low-temperature optimum.}
Proposition~\ref{prop:low-noise} gives a unique interior consumer optimum for all sufficiently small positive $\sigma$, with $\alpha^*(\sigma)\to0$, $\theta_q\to\infty$, $\rho\to1$, and thresholds converging to $(x^s,x^s+\Delta v)$. Since $\theta_p=(1-\alpha^*)/\sigma$, we also have $\theta_p\to\infty$. We refine this optimum using the exact first-order condition.

\medskip\noindent
\textit{Step 2: Solve the local first-order condition.}
Temporarily write $t=1/\theta_p$ and $e=1-\rho$. Prices and thresholds satisfy
\begin{align*}
&p_j=\frac{t}{1+t\lambda(x_j)},\\
&x_L-x_H+p_H-p_L=\Delta v,\\
&(1-e)M(x_H)+eM(x_L)=s.
\end{align*}
At $(e,t)=(0,0)$, prices are zero and the last two equations are solved by $(x_H,x_L)=(x^s,x^s+\Delta v)$. Both thresholds lie in $(0,1)$ by Assumption~\ref{ass:regularity}. After substituting the price formula, these two equations are jointly $C^2$ in $(x_H,x_L,e,t)$ near this point: $M''=f$ is continuous, $\lambda\in C^2$ by Assumption~\ref{ass:mills}, and the denominators $1+t\lambda(x_j)$ equal one at $t=0$ and remain nonzero in a sufficiently small open neighborhood.

At the same point, the Jacobian of the two equations with respect to $(x_H,x_L)$ is
\[
\begin{pmatrix}
-1&1\\
-\barF(x^s)&0
\end{pmatrix},
\]
whose determinant is $\barF(x^s)>0$. The $C^2$ implicit-function theorem therefore gives $C^2$ threshold functions $x_H(e,t)$ and $x_L(e,t)$ for $(e,t)$ near $(0,0)$. For each such parameter pair, these functions give the unique solution near $(x^s,x^s+\Delta v)$.

For brevity within this proof, set
\[
D_j=(1+t\lambda(x_j))^2+t^2\lambda'(x_j),\qquad j\in\{H,L\}.
\]
Then $A_j^{-1}=t^2/D_j$. After substituting the threshold functions, the first-order condition $u_{\theta_q}=u_{\theta_p}$ in \eqref{eq:composition-comparison-general} is
\begin{equation}
\begin{aligned}
t^2\left[\frac{(1-e)\barF(x_H)}{D_H}
+\frac{e\barF(x_L)}{D_L}\right]
={}&(1-e)e[M(x_H)-M(x_L)]\\
&\times\left[\Delta v+p_H-p_L
-t\left(\frac1{D_H}-\frac1{D_L}\right)\right].
\end{aligned}
\label{eq:general-weight-stationarity}
\end{equation}
After substituting $x_H(e,t)$ and $x_L(e,t)$, the difference between the two sides of \eqref{eq:general-weight-stationarity} is $C^1$ in $(e,t)$. This follows from the $C^2$ threshold functions, $\lambda'\in C^1$, and the nonzero denominators near the origin, where $D_H=D_L=1$. At $(e,t)=(0,0)$, both sides vanish: the left side contains the factor $t^2$, and the right side contains $e(1-e)$.

Differentiate both sides with respect to $e$ at $(0,0)$. The derivative of the left side is zero because of the factor $t^2$. On the right, only the derivative of $e(1-e)$ contributes; derivatives of the remaining factors are multiplied by $e(1-e)$ and therefore vanish. Since $p_H=p_L=0$ and $(x_H,x_L)=(x^s,x^s+\Delta v)$ at the origin, the derivative of the left side minus the right side is
\[
-\Delta v[M(x^s)-M(x^s+\Delta v)]<0.
\]
The strict inequality follows from $\Delta v>0$ and the strict decrease of $M$. Thus the equation holds at the origin and its derivative with respect to $e$ is nonzero there. Treating $t$ as the parameter and $e$ as the unknown, the $C^1$ implicit-function theorem gives a unique local solution $e=e(t)$ with $e(0)=0$, and this solution is continuously differentiable in $t$.

Along the local solution $e=e(t)$, equation~\eqref{eq:general-weight-stationarity} can be rearranged as
\begin{equation}
e(t)=t^2
\frac{(1-e)\barF(x_H)/D_H+e\barF(x_L)/D_L}
{(1-e)[M(x_H)-M(x_L)]
\left[\Delta v+p_H-p_L-t(D_H^{-1}-D_L^{-1})\right]}.
\label{eq:general-stationary-exposure}
\end{equation}
All terms on the right are evaluated at $e=e(t)$ and $x_j=x_j(e(t),t)$. Since $e(t)$ is $C^1$, the threshold functions are $C^2$, and $\lambda\in C^2$, the numerator and denominator of the fraction are $C^1$ functions of $t$. At $t=0$, the numerator equals $\barF(x^s)>0$ and the denominator equals $\Delta v[M(x^s)-M(x^s+\Delta v)]>0$. By continuity, both remain positive near zero, so their ratio is positive and $C^1$ there. The derivative of the ratio is continuous at zero and therefore bounded nearby. The mean value theorem then bounds the difference between the ratio and its value at zero by a constant times $|t|$, giving an $O(t)$ difference.
Multiplying by $t^2$ gives
\[
e(t)=\frac{\barF(x^s)t^2}{\Delta v[M(x^s)-M(x^s+\Delta v)]}+O(t^3).
\]

To bound $e'(t)$, temporarily denote the fraction multiplying $t^2$ in \eqref{eq:general-stationary-exposure} by $g(t)$. The preceding argument shows that $g$ is $C^1$ near zero, so both $g(t)$ and $g'(t)$ are bounded there. Differentiating the exact identity $e(t)=t^2g(t)$ gives
\[
e'(t)=2t\,g(t)+t^2g'(t)
=O(t)+O(t^2)=O(t).
\]

\medskip\noindent
\textit{Step 3: Recover the system and the derivative of its quality weight.}
Substituting $\rho=1-e(t)$ and $\theta_p=1/t$ into the exposure equation \eqref{eq:logodds} gives
\[
\logit[1-e(t)]=\logit\mu+\theta_q(t)\Delta v-\frac{p_H-p_L}{t}.
\]
Solving for $\theta_q(t)$ yields
\[
\theta_q(t)=\frac{\logit[1-e(t)]-\logit\mu+(p_H-p_L)/t}{\Delta v}.
\]
The price formula in Step~2 gives
\begin{align*}
\frac{p_H-p_L}{t}
&=\frac1{1+t\lambda(x_H)}-\frac1{1+t\lambda(x_L)}\\
&=t\frac{\lambda(x_L)-\lambda(x_H)}
{[1+t\lambda(x_H)][1+t\lambda(x_L)]}.
\end{align*}
Here $x_j=x_j(e(t),t)$. The fraction multiplying $t$ is $C^1$ near zero, since the thresholds are $C^1$ along this solution and both denominator factors equal one at zero. The fraction and its derivative are therefore bounded. The product rule then implies
\[
\frac{p_H-p_L}{t}=O(t),\qquad
\frac{\dif}{\dif t}\left(\frac{p_H-p_L}{t}\right)=O(1).
\]

To expand the exposure term, use the exact identity $e(t)=t^2g(t)$ from Step~2. Since $g$ is positive and $C^1$ near zero, $g(t)=g(0)+O(t)$ and $\log g(t)=\log g(0)+O(t)$. Also, $e(t)=O(t^2)$ implies $\log[1-e(t)]=O(t^2)$. Hence
\begin{align*}
\logit[1-e(t)]
&=\log[1-e(t)]-\log e(t)\\
&=2\log\frac1t-\log g(t)+\log[1-e(t)]\\
&=2\log\frac1t-\log g(0)+O(t).
\end{align*}
Evaluating the fraction in \eqref{eq:general-stationary-exposure} at zero gives
\[
g(0)=\frac{\barF(x^s)}{\Delta v[M(x^s)-M(x^s+\Delta v)]}.
\]
Substituting the exposure expansion and the $O(t)$ price term into $\theta_q(t)$ therefore yields
\[
\theta_q(t)=\frac1{\Delta v}\left[
2\log\frac1t+
\log\!\left(\frac{\Delta v[M(x^s)-M(x^s+\Delta v)]}{\barF(x^s)}\right)
-\logit\mu\right]+O(t).
\]
All terms inside the brackets other than $2\log(1/t)$ are constant in $t$. Thus
\[
\theta_q(t)=\frac2{\Delta v}\log\frac1t+O(1)
=O\!\left(\log\frac1t\right).
\]

For the derivative, the same exact identity $e(t)=t^2g(t)$ gives
\[
\frac{e'(t)}{e(t)}=\frac2t+\frac{g'(t)}{g(t)}=\frac2t+O(1),
\]
because $g'$ is bounded and $g$ is bounded away from zero near the origin. Combining this equality with $e'(t)=O(t)$ gives
\[
\frac{\dif}{\dif t}\logit[1-e(t)]
=-\frac{e'(t)}{1-e(t)}-\frac{e'(t)}{e(t)}
=-\frac2t+O(1).
\]
The price term has bounded derivative and $\logit\mu$ is constant, so
\[
\theta_q'(t)=-\frac2{\Delta v t}+O(1).
\]

We next recover temperature and the quality weight from $\theta_q+\theta_p=1/\sigma$ and $\alpha=\sigma\theta_q$:
\[
\sigma(t)=\frac1{\theta_q(t)+1/t}
=\frac{t}{1+t\theta_q(t)},\qquad
\alpha(t)=\frac{t\theta_q(t)}{1+t\theta_q(t)}.
\]
Differentiation gives
\begin{align*}
\sigma'(t)
&=\frac{1+t\theta_q(t)-t[\theta_q(t)+t\theta_q'(t)]}
{[1+t\theta_q(t)]^2}
=\frac{1-t^2\theta_q'(t)}{[1+t\theta_q(t)]^2},\\
\alpha'(t)
&=\frac{\theta_q(t)+t\theta_q'(t)}{[1+t\theta_q(t)]^2}.
\end{align*}
The preceding expansions imply
\begin{align*}
1-t^2\theta_q'(t)&=1+\frac{2t}{\Delta v}+O(t^2)>0,\\
\theta_q(t)+t\theta_q'(t)&=\frac2{\Delta v}\log\frac1t+O(1)>0
\end{align*}
for all sufficiently small positive $t$. Consequently, $\sigma'(t)>0$ and
\[
\frac{\dif\alpha}{\dif\sigma}
=\frac{\alpha'(t)}{\sigma'(t)}
=\frac{\theta_q(t)+t\theta_q'(t)}{1-t^2\theta_q'(t)}>0.
\]
Since $\sigma'(t)>0$, temperature can be used to parameterize this local solution. The unique optima established in Proposition~\ref{prop:low-noise} lie on this solution path for sufficiently small $\sigma$. Thus the formulas above describe the consumer-optimal systems.

Finally, we express the expansion in terms of $\sigma$. The bound $\theta_q(t)=O(\log(1/t))$ implies $t\theta_q(t)\to0$, because $t\log(1/t)\to0$. Hence
\[
\frac{\sigma}{t}=\frac1{1+t\theta_q(t)}\longrightarrow1.
\]
In particular, $t\sim\sigma$ and $\log(t/\sigma)\to0$, so $\log(1/t)\sim\log(1/\sigma)$. Subtracting the exact expression for $\sigma$ from $t$ gives
\[
t-\sigma
=\frac{t^2\theta_q(t)}{1+t\theta_q(t)}
=O\!\left(t^2\log\frac1t\right)
=O\!\left(\sigma^2\log\frac1\sigma\right).
\]
Thus $t=\sigma+O(\sigma^2\log(1/\sigma))$. To replace $t$ inside the logarithm as well, use
\begin{align*}
\log\frac1t
&=\log\frac1\sigma-\log\frac t\sigma\\
&=\log\frac1\sigma-\log[1+t\theta_q(t)]\\
&=\log\frac1\sigma+O\!\left(t\log\frac1t\right)
=\log\frac1\sigma+O\!\left(\sigma\log\frac1\sigma\right),
\end{align*}
where the third line uses $\log[1+t\theta_q(t)]=O(t\theta_q(t))$ as $t\theta_q(t)\to0$. Substituting into the expansion for $\theta_q(t)$ and using the exact relation $\alpha^*(\sigma)=\sigma\theta_q(t)$ yields
\begin{align*}
\alpha^*(\sigma)
&=\frac{\sigma}{\Delta v}\left[
2\log\frac1\sigma+
\log\!\left(\frac{\Delta v[M(x^s)-M(x^s+\Delta v)]}{\barF(x^s)}\right)
-\logit\mu\right]\\
&\quad+O\!\left(\sigma^2\log\frac1\sigma\right).
\end{align*}
The logarithm replacement contributes $O(\sigma^2\log(1/\sigma))$, while the $O(t)$ remainder in $\theta_q(t)$ contributes only $\sigma O(t)=O(\sigma^2)$. This proves \eqref{eq:buyer-weight-small-sigma}.

\medskip\noindent
\textit{Step 4: Obtain the payoff expansions and derivative bounds.}
Along the branch, the search equation gives $x_H=x^s+O(e)$, with derivative $\dif x_H/\dif t=O(t)$. Prices satisfy $p_j=t+O(t^2)$ with derivative $\dif p_j/\dif t=1+O(t)$. It follows that
\[
u=U-t+O(t^2),\qquad \Pi=t+O(t^2),\qquad
\frac{\dif u}{\dif t}=-1+O(t),\qquad\frac{\dif\Pi}{\dif t}=1+O(t).
\]
For the profit derivative, use the smooth purchase share in \eqref{eq:revenue} together with $1-\rho=O(t^2)$ and $p_H-p_L=O(t^2)$.
Substituting $t=\sigma+O(\sigma^2\log(1/\sigma))$ gives the payoff expansions in \eqref{eq:buyer-payoff-small-sigma}.
To obtain the derivatives with respect to temperature, Step~3 gives
\[
\frac{\dif\sigma}{\dif t}
=\frac{1-t^2\theta_q'(t)}{[1+t\theta_q(t)]^2}
=1+O\!\left(t\log\frac1t\right),
\]
using $\theta_q(t)=O(\log(1/t))$ and $\theta_q'(t)=-2/(\Delta v t)+O(1)$. The chain rule therefore yields
\begin{align*}
\frac{\dif}{\dif\sigma}\bigl[u_\sigma(\alpha^*(\sigma))\bigr]
&=\frac{-1+O(t)}{1+O(t\log(1/t))}
=-1+O\!\left(\sigma\log\frac1\sigma\right),\\
\frac{\dif}{\dif\sigma}\bigl[\Pi_\sigma(\alpha^*(\sigma))\bigr]
&=\frac{1+O(t)}{1+O(t\log(1/t))}
=1+O\!\left(\sigma\log\frac1\sigma\right).
\end{align*}
This proves \eqref{eq:buyer-payoff-derivatives}. Since $\sigma\log(1/\sigma)\to0$, the two derivatives are strictly negative and strictly positive, respectively, for all sufficiently small positive $\sigma$.
\end{proof}

\subsection{Rare High Quality and Discontinuous Adjustment}
\label{app:proof-rare-quality-discontinuity}

Proposition~\ref{prop:rare-types} fixes temperature and studies sufficiently rare product types. The following extension instead follows the optimal weight as temperature varies in a market with a fixed, small high-quality share.

The need for a global comparison is especially important when high-quality sellers are rare. A small quality weight may do too little to overcome their low population share, while a larger weight substantially changes discovery. Indeed,
\begin{equation}
\rho\geq\frac12
\quad\Longleftrightarrow\quad
\alpha \Delta v-(1-\alpha)(p_H-p_L)
\geq\sigma\log\frac{1-\mu}{\mu}.
\label{eq:rarity-odds-hurdle}
\end{equation}
The price gap is endogenous. For small $\mu$, modest quality guidance can leave high-quality exposure too low to offset the immediate loss of price discipline. A larger reallocation can overcome the exposure disadvantage. This yields separated consumer optima even though the maximal consumer-surplus value remains continuous.

\begin{proposition}[Coexistence of consumer-optimal weights with rare high quality]
\label{prop:rare-quality-discontinuity}
Given Assumptions~\ref{ass:regularity} and~\ref{ass:mills}, there exists $\bar\mu>0$ such that, for every $0<\mu<\bar\mu$, the following statements hold. Write
\[
\sigma_\mu=\frac{\Delta v}{4\log(1/\mu)}.
\]
At some finite $\sigma^\dagger>\sigma_\mu$, pure price and a strictly positive quality weight are both globally consumer-optimal. There is no continuous choice of a globally consumer-optimal weight for every $\sigma\in[\sigma_\mu,\infty)$.
\end{proposition}

At a temperature of order $1/\log(1/\mu)$, pure price is a strict local optimum for sufficiently small $\mu$. Yet assigning half the weight to quality concentrates exposure on high quality while still driving prices down, so consumer surplus approaches $U$ as $\mu\downarrow0$. Pure price instead approaches $U-\Delta v$. At sufficiently high temperature, pure price becomes uniquely optimal for these sufficiently rare high-quality types: at the passive point its marginal gain stays positive as $\mu\downarrow0$, while the marginal gain from quality guidance vanishes. A uniform negative derivative at zero prevents positive global optima from approaching the pure-price corner continuously over the relevant temperature interval. Continuity of the optimized value then implies coexistence of optimal systems with separated quality weights.

At the coexistence temperature, Corollary~\ref{cor:consumer-ties} ranks the consumer-optimal payoffs: every positive optimal weight yields strictly higher profit and welfare than pure price.

\begin{proof}[Proof of Proposition~\ref{prop:rare-quality-discontinuity}]
\textit{Step 1: Pure price is locally optimal over the relevant range.}
Every equilibrium threshold belongs to the fixed interval $[x^s-\Delta v,x^s+\Delta v]\subset(0,1)$. On this interval $\barF$ is bounded away from zero and $\lambda,\lambda'$ are bounded. Hence some constant $k_0>0$, independent of $\mu,\theta_q,\theta_p$, satisfies
\[
\frac{\rho\barF(x_H)}{A_H}
+\frac{(1-\rho)\barF(x_L)}{A_L}
\geq\frac{k_0}{(1+\theta_p)^2}.
\]
Assumption~\ref{ass:mills} implies $\lambda''\geq0$, so $A_H\leq A_L$. Furthermore, $0\leq p_H-p_L<\Delta v$ and
$0<M(x_H)-M(x_L)\leq \Delta v$. At pure price, $\rho\leq\mu$. Applying these bounds to \eqref{eq:composition-comparison-general} gives
\[
(-\Psi_u)(u_{\theta_p}-u_{\theta_q})
\geq\frac{k_0}{(1+\theta_p)^2}-2\mu (\Delta v)^2.
\]
For $\sigma\geq\sigma_\mu$, the pure-price intensity obeys
$\theta_p=1/\sigma\leq4\log(1/\mu)/\Delta v$. The lower bound is then strictly positive for all sufficiently small $\mu$, because $\mu[\log(1/\mu)]^2\to0$. Thus
\begin{equation}
u_\sigma'(0)<0\qquad\text{for every }\sigma\geq\sigma_\mu
\label{eq:rare-quality-local-zero}
\end{equation}
whenever $\mu$ is sufficiently small.

\medskip\noindent
\textit{Step 2: A positive weight initially beats pure price.}
At $(\alpha,\sigma)=(1/2,\sigma_\mu)$, both intensities equal $2\log(1/\mu)/\Delta v$, and
\[
\logit\rho=\log(1/\mu)-\log(1-\mu)-\theta_p(p_H-p_L)\to\infty,
\]
since $0\leq \theta_p(p_H-p_L)<1$. Consequently $\rho\to1$, $x_H\to x^s$, and $p_H\to0$ as $\mu\downarrow0$. Consumer surplus approaches $U$.
At pure price with the same temperature, $\rho\leq\mu\to0$ and $\theta_p\to\infty$; therefore $x_L\to x^s$, $p_L\to0$, and consumer surplus approaches $U-\Delta v$. The interior comparison system thus strictly outperforms pure price at $\sigma_\mu$ for all sufficiently small $\mu$.

\medskip\noindent
\textit{Step 3: Pure price eventually becomes the unique global optimum.}
At passive discovery, let $\mu\downarrow0$. Equilibrium thresholds and derivatives extend continuously to this limit, since the thresholds remain interior and the scalar search derivative remains strictly negative. Quality guidance has no first-order effect in the limiting all-low-quality market, so $u_{\theta_q}(0,0)\to0$. The homogeneous low-quality equilibrium has consumer surplus
\[
v_L+x^s-\frac1{\lambda(x^s)+\theta_p},
\]
and hence $u_{\theta_p}(0,0)\to1/\lambda(x^s)^2>0$. For each sufficiently small fixed $\mu$, Proposition~\ref{prop:buyer-weight-high-sigma} therefore provides a finite temperature $\sigma_1>\sigma_\mu$ at which pure price is uniquely optimal.

\medskip\noindent
\textit{Step 4: Global optimality reaches the corner through coexistence.}
Fix such a $\mu$. On the compact interval $[\sigma_\mu,\sigma_1]$, the derivative in \eqref{eq:rare-quality-local-zero} is continuous and strictly negative. Joint continuity therefore gives $\epsilon>0$ such that
$u_\sigma(\alpha)<u_\sigma(0)$ for every $0<\alpha<\epsilon$ throughout this interval. No such weight can be globally optimal.

The optimized value is continuous in $\sigma$. The set of temperatures in this interval at which pure price is globally optimal is consequently nonempty and closed. Let $\sigma^\dagger$ be its smallest element. Step 2 implies $\sigma^\dagger>\sigma_\mu$. For a sequence $\sigma_n\uparrow\sigma^\dagger$ from below, choose global maximizers $\alpha_n$. Each is at least $\epsilon$. A convergent subsequence has a limit in $[\epsilon,1]$, and continuity makes that limit globally optimal at $\sigma^\dagger$, alongside pure price. This proves coexistence with a strictly positive weight.

Every global optimum at $\sigma_\mu$ is at least $\epsilon$, while the unique optimum at $\sigma_1$ is zero. A continuous selection would have to pass through $(0,\epsilon)$, which has been excluded. No continuous selection exists on $[\sigma_\mu,\infty)$.
\end{proof}

\section{Distribution-specific boundary shapes}
\label{app:distribution-examples}

The following examples show how the match distribution changes the industry optimum, the Pareto frontier, and the relative positions of the limiting consumer payoffs.

\subsection{Uniform Matches: Industry Profit and the Pareto Frontier}
\label{sec:uniform-specialization}

Uniform matches provide examples of industry optima at $A$ and in the interior of $AB$.

\begin{corollary}[Industry choice and the frontier under uniform matches]
\label{cor:uniform-boundary}
Under uniform matches, the industry's unique optimum in the payoff closure lies on the pure-quality boundary at high-quality inspection share $\max\{\mu,1/2\}$. If $\mu<1/2$, it is implemented by
\[
\alpha=1,\qquad \sigma=\frac{\Delta v}{\log[(1-\mu)/\mu]}.
\]
If $\mu\geq1/2$, it is the passive point $A$, so the industry has no maximizer among finite active systems. The Pareto frontier of the payoff closure consists of $BC$ and the part of $AB$ with $\rho\geq\max\{\mu,1/2\}$.
\end{corollary}
\begin{proof}
Under uniform matches and pure quality, the pricing equation \eqref{eq:pricing} gives $p_j=1-x_j$. The threshold identities then imply $p_H-p_L=\Delta v/2$, while the reservation equation gives $\rho p_H^2+(1-\rho)p_L^2=2s$. Hence
\[
[\rho p_H+(1-\rho)p_L]^2
=2s-\rho(1-\rho)(\Delta v)^2/4.
\]
Since the acceptance probability of type $j$ equals $p_j$, the profit identity \eqref{eq:revenue} yields
\begin{equation}
\Pi
=\frac{\rho p_H^2+(1-\rho)p_L^2}{\rho p_H+(1-\rho)p_L}
=\frac{2s}{\sqrt{2s-\rho(1-\rho)(\Delta v)^2/4}}.
\label{eq:quality-payoffs}
\end{equation}
By Proposition~\ref{prop:objectives}, it suffices to maximize profit on the completed pure-quality path, where $\rho\in[\mu,1]$. Formula~\eqref{eq:quality-payoffs} is maximized exactly when $\rho(1-\rho)$ is maximized, at $\rho=\max\{\mu,1/2\}$. For $\mu\geq1/2$, this is the passive point $A$. For $\mu<1/2$, setting $\rho=1/2$ in \eqref{eq:logodds} gives $\theta_q\Delta v=\log[(1-\mu)/\mu]$, which yields the stated system. Consumer surplus strictly increases along $AB$, while profit strictly decreases after its maximum. The Pareto criterion in Section~\ref{sec:welfare-set} therefore gives the stated frontier.
\end{proof}

The equal-inspection optimum for $\mu<1/2$ reproduces the balanced-inspection benchmark in \citet{zhang2026consumer}. In both cases, the industry prefers an inspection share strictly below one, whereas welfare maximization requires inspections to concentrate on high quality. Profit maximization therefore conflicts with welfare maximization in this example. When $\mu<1/2$, the finite industry optimum also remains optimal under any floor no higher than its temperature, by Proposition~\ref{prop:floor-industry-motion}.

\subsection{What the Match Distribution Changes}
\label{sec:distribution-shape}

An admissible nonuniform distribution can instead make welfare-efficient search optimal for the industry. Consider
\begin{equation}
\barF(x)=\sqrt{\frac{1-x}{1+x}},\qquad
\frac1{\lambda(x)}=1-x^2,\qquad
x^s=\tfrac12,\quad \Delta v=\tfrac1{20},\quad
s=\frac\pi3-\frac{\sqrt3}{2}.
\label{eq:efficient-industry-example}
\end{equation}
Both assumptions hold. For every $\mu\in(0,1)$, the industry's unique optimum in the payoff closure is $B$, with profit $1/\lambda(x^s)=3/4$. Every point on $AB$ other than $B$ is dominated by $B$, so the Pareto frontier consists only of $BC$. Thus the conflict between industry profit and welfare under uniform matches need not persist under other admissible distributions.

\paragraph{Verification of the efficient industry optimum.}
For the distribution in \eqref{eq:efficient-industry-example},
\[
M(x)=\arccos x-\sqrt{1-x^2},\qquad
\lambda'(x)=\frac{2x}{(1-x^2)^2}\geq0,
\qquad (1/\lambda)''(x)=-2.
\]
The prescribed $s$ gives $x^s=1/2$, so both assumptions, including primitive interiority, hold. At $\theta_p=0$, $p_j=1-x_j^2$. All equilibrium thresholds lie in $[9/20,11/20]$.

Regard $\barF(x)[1-x^2-3/4]$ as a function of $M(x)$. Its second derivative with respect to that argument is
\[
\frac{2}{\barF(x)}\left[-1+\frac{(3/4)x}{(1-x^2)^2}\right]<0
\qquad (9/20\leq x\leq11/20).
\]
Indeed $x/(1-x^2)^2$ increases on this interval and its scaled value at the upper endpoint is $66000/77841<1$. Strict concavity, the search equation $\rho M(x_H)+(1-\rho)M(x_L)=s$, and $x_H<x_L$ imply
\[
\rho\barF(x_H)[1-x_H^2-3/4]
+(1-\rho)\barF(x_L)[1-x_L^2-3/4]<0,
\]
because the same expression evaluated at $M(x^s)=s$ equals zero. Dividing by $\varphi>0$ gives $\Pi(\theta_q,0)<3/4$ for every finite $\theta_q$. The upper boundary consists of this arc and $BC$, where $\Pi=U-u\leq3/4$ with equality only at $B$. Every finite system consequently yields strictly less than $3/4$. Point $B$ dominates every other point of the pure-quality arc, and $BC$ is the whole Pareto frontier.

\paragraph{The ordering of the limiting consumer payoffs.}
The distribution can also reverse the ordering of $u_B$ and $u_D$. Under uniform matches, the definitions of $B$ and $D$ give
\begin{align*}
u_D-u_B
&=2\sqrt{2s}-(1-\mu)\Delta v
-\sqrt{2s-\mu(1-\mu)(\Delta v)^2}\\
&\geq\sqrt{2s}-(1-\mu)\Delta v>0,
\end{align*}
where Assumption~\ref{ass:regularity} implies $\Delta v<\sqrt{2s}$. In contrast, take
\[
F(x)=1-(1-x)^{10},\quad x^s=\tfrac12,\quad \Delta v=\tfrac1{10},
\quad \mu=\tfrac1{10},\quad s=\frac{2^{-11}}{11},\quad v_L=0.
\]
The hazard is increasing, its inverse is linear, and the interiority condition holds. The definitions of $B$ and $D$ give $u_B=0.55$ and $u_D\simeq0.52391$. Here concentrating inspections on high-quality products while retaining positive markups benefits consumers more than eliminating markups while retaining population exposure. Theorem~\ref{thm:payoff-set} accommodates both endpoint orderings.

\end{document}